\pdfoutput=1
\documentclass[11pt,a4paper]{article}
\usepackage[margin=2cm]{geometry}
\usepackage[T1]{fontenc}
\usepackage{lmodern}
\usepackage{amsmath,amssymb,amsthm}
\usepackage{booktabs,graphicx}
\usepackage{xurl}
\usepackage[numbers,sort&compress]{natbib}
\usepackage[dvipsnames]{xcolor}
\usepackage[colorlinks=true,linkcolor=MidnightBlue,citecolor=OliveGreen,urlcolor=MidnightBlue]{hyperref}

\newtheorem{theorem}{Theorem}

\newtheorem{proposition}{Proposition}
\newtheorem{corollary}{Corollary}
\newcommand{\tblwidth}{\linewidth}

\newcommand{\E}{\mathbb{E}}
\newcommand{\Var}{\operatorname{Var}}
\newcommand{\Cov}{\operatorname{Cov}}

\newcommand{\tr}{\operatorname{tr}}
\newcommand{\F}{\mathcal{F}}

\newcommand{\dd}{\mathrm{d}}
\newcommand{\mV}{\mathbf{V}}
\newcommand{\mC}{\mathbf{C}}
\newcommand{\mQ}{\mathbf{Q}}
\newcommand{\mP}{\mathbf{P}}
\newcommand{\mA}{\mathbf{A}}
\newcommand{\mD}{\mathbf{D}}
\newcommand{\mJ}{\mathbf{J}}
\newcommand{\mB}{\mathbf{B}}
\newcommand{\mI}{\mathbf{I}}
\newcommand{\mK}{\mathbf{K}}
\newcommand{\mM}{\mathbf{M}}
\newcommand{\mN}{\mathbf{N}}
\newcommand{\mT}{\mathbf{T}}
\newcommand{\mR}{\mathbf{R}}
\newcommand{\mF}{\mathbf{F}}
\newcommand{\mPhi}{\boldsymbol{\Phi}}
\newcommand{\mGamma}{\boldsymbol{\Gamma}}
\newcommand{\tA}{\widetilde{\mathbf{A}}}

\newcommand{\SPYN}{483}
\newcommand{\SPYEvalN}{242}
\newcommand{\CSFunds}{153}
\newcommand{\CSKappaMin}{0.05}
\newcommand{\CSKappaMax}{1.19}
\newcommand{\CSKappaMed}{0.87}
\newcommand{\CSKPSSRej}{82}
\newcommand{\CSBothStat}{71}
\newcommand{\LBAllEqUSErr}{$+$0.008}
\newcommand{\LBAllFIErr}{$-$0.145}
\newcommand{\LBAllFIErrCI}{[$-$0.400, 0.007]}
\newcommand{\CSEqUSN}{70}
\newcommand{\CSEqUSSD}{3.1}
\newcommand{\CSEqUSKappa}{0.87 [0.75, 0.93]}
\newcommand{\CSEqUSBothN}{26}
\newcommand{\CSEqUSExN}{24}
\newcommand{\CSEqIntN}{21}
\newcommand{\CSEqIntSD}{59.0}
\newcommand{\CSEqIntKappa}{1.07 [0.97, 1.10]}
\newcommand{\CSEqIntBothN}{13}
\newcommand{\CSEqIntExN}{15}
\newcommand{\CSFIN}{50}
\newcommand{\CSFISD}{7.4}
\newcommand{\CSFIKappa}{0.80 [0.44, 0.90]}
\newcommand{\CSFIBothN}{28}
\newcommand{\CSFIExN}{29}
\newcommand{\CSAltN}{12}
\newcommand{\CSAltSD}{8.0}
\newcommand{\CSAltKappa}{0.97 [0.88, 1.01]}
\newcommand{\CSAltBothN}{4}
\newcommand{\CSAltExN}{6}
\newcommand{\CSAllN}{153}
\newcommand{\CSAllSD}{4.7}
\newcommand{\CSAllKappa}{0.87 [0.72, 0.95]}
\newcommand{\CSAllBothN}{71}
\newcommand{\CSAllExN}{74}
\newcommand{\LTBY}{122}
\newcommand{\LTFunds}{115}
\newcommand{\LTExFunds}{89}
\newcommand{\LTExOverlap}{84}
\newcommand{\LTLatentIQR}{[0.04, 0.11]}
\newcommand{\LTHalfLife}{10}
\newcommand{\LTOverid}{8\%}
\newcommand{\LTExcessModel}{2.7\%}
\newcommand{\LTAllN}{115}
\newcommand{\LTAllApparent}{0.84}
\newcommand{\LTAllLatent}{0.07}
\newcommand{\LTAllSignal}{19}
\newcommand{\LTAllTransient}{98}
\newcommand{\LTAllRatio}{11.2}
\newcommand{\LTStatN}{43}
\newcommand{\LTStatApparent}{0.84}
\newcommand{\LTStatLatent}{0.10}
\newcommand{\LTStatSignal}{19}
\newcommand{\LTStatTransient}{97}
\newcommand{\LTStatRatio}{7.0}
\newcommand{\LTNoEvN}{113}
\newcommand{\LTNoEvApparent}{0.84}
\newcommand{\LTNoEvLatent}{0.06}
\newcommand{\LTNoEvSignal}{20}
\newcommand{\LTNoEvTransient}{98}
\newcommand{\LTNoEvRatio}{13.2}
\newcommand{\LTEqUSN}{55}
\newcommand{\LTEqUSApparent}{0.84}
\newcommand{\LTEqUSLatent}{0.07}
\newcommand{\LTEqUSSignal}{15}
\newcommand{\LTEqUSTransient}{99}
\newcommand{\LTEqUSRatio}{11.9}
\newcommand{\LTEqIntN}{7}
\newcommand{\LTEqIntApparent}{0.94}
\newcommand{\LTEqIntLatent}{0.05}
\newcommand{\LTEqIntSignal}{13}
\newcommand{\LTEqIntTransient}{99}
\newcommand{\LTEqIntRatio}{18.6}
\newcommand{\LTFIN}{44}
\newcommand{\LTFIApparent}{0.76}
\newcommand{\LTFILatent}{0.08}
\newcommand{\LTFISignal}{27}
\newcommand{\LTFITransient}{96}
\newcommand{\LTFIRatio}{7.9}
\newcommand{\LTAltN}{9}
\newcommand{\LTAltApparent}{0.90}
\newcommand{\LTAltLatent}{0.04}
\newcommand{\LTAltSignal}{12}
\newcommand{\LTAltTransient}{100}
\newcommand{\LTAltRatio}{28.0}
\newcommand{\LXExGain}{$+$3.2}
\newcommand{\LXExGainCI}{[$+$1.7, $+$5.0]}
\newcommand{\LXRestGain}{$+$0.5}
\newcommand{\LXExFIGain}{$+$9.8}
\newcommand{\CRNPC}{5}
\newcommand{\CRMaxCirc}{0.4}
\newcommand{\CRSecD}{11}
\newcommand{\CRSecHalfSpeed}{46.6}
\newcommand{\CRSecHetero}{1.0}
\newcommand{\CRSecCirc}{0.4}
\newcommand{\CREqUSD}{5}
\newcommand{\CREqUSHalfSpeed}{40.7}
\newcommand{\CREqUSHetero}{5.0}
\newcommand{\CREqUSCirc}{0.1}
\newcommand{\CREqIntD}{5}
\newcommand{\CREqIntHalfSpeed}{35.1}
\newcommand{\CREqIntHetero}{8.4}
\newcommand{\CREqIntCirc}{0.4}
\newcommand{\CREqIntSpeedMin}{0.20}
\newcommand{\CREqIntSpeedMax}{1.16}
\newcommand{\CRFID}{5}
\newcommand{\CRFIHalfSpeed}{30.7}
\newcommand{\CRFIHetero}{11.3}
\newcommand{\CRFICirc}{0.4}
\newcommand{\CRFISpeedMin}{0.13}
\newcommand{\CRFISpeedMax}{1.03}
\newcommand{\CRAltD}{5}
\newcommand{\CRAltHalfSpeed}{47.3}
\newcommand{\CRAltHetero}{1.1}
\newcommand{\CRAltCirc}{0.3}
\newcommand{\FXN}{5{,}293}
\newcommand{\FXGaps}{17}
\newcommand{\FXHalf}{2{,}646}
\newcommand{\FXMedAbs}{0.5}
\newcommand{\FXKappaMin}{0.91}
\newcommand{\FXKappaMed}{0.97}
\newcommand{\FXKappaMax}{1.01}
\newcommand{\FXKPSS}{15}
\newcommand{\FXPred}{48.0}
\newcommand{\FXReal}{48.8}
\newcommand{\FXErrMin}{$-$0.027}
\newcommand{\FXErrMax}{$+$0.046}
\newcommand{\FXLRBY}{15}
\newcommand{\FXSet}{15}
\newcommand{\FXHalfSpeed}{48.8}
\newcommand{\FXHetero}{0.3}
\newcommand{\FXCirc}{0.13}
\newcommand{\RTDaily}{85}
\newcommand{\RCVariants}{8}
\newcommand{\RCSecPJoint}{0.96}
\newcommand{\RCEqUSPJoint}{0.98}
\newcommand{\RCEqIntPJoint}{0.030}
\newcommand{\RCFIPJoint}{0.013}
\newcommand{\RCAltPJoint}{0.13}
\newcommand{\RCFXPJoint}{0.088}
\newcommand{\RCFXClipPJoint}{0.083}
\newcommand{\CSFirstDate}{2 January 2025}
\newcommand{\CSLastDate}{4 December 2026}
\newcommand{\FXPhiEdge}{12}
\newcommand{\FXTransientLow}{99.9}
\newcommand{\RTQTransLo}{80}
\newcommand{\RTQTransHi}{91}
\newcommand{\RTQLatentLo}{0.09}
\newcommand{\RTQLatentHi}{0.23}
\newcommand{\THExSpeed}{0.07}
\newcommand{\THExShare}{20}
\newcommand{\THExShareHalf}{0.11}
\newcommand{\THExShareFifth}{0.007}
\newcommand{\THExFracOne}{4.4}
\newcommand{\THExFracHalf}{26.8}
\newcommand{\THExFracFifth}{40.7}
\newcommand{\SRLRBoot}{199}
\newcommand{\SRCoverReps}{150}
\newcommand{\SROneCRej}{4}
\newcommand{\SROneCShare}{0}
\newcommand{\SROneCTrue}{0}
\newcommand{\SROneERej}{7}
\newcommand{\SROneEShare}{12}
\newcommand{\SRTwoCRej}{98}
\newcommand{\SRTwoCShare}{98}
\newcommand{\SRTwoCTrue}{98}
\newcommand{\SRTwoCSpeed}{0.08}
\newcommand{\SRTwoCRMSE}{0.06}
\newcommand{\SRTwoCApp}{0.83}
\newcommand{\SRTwoCCover}{93}
\newcommand{\SRTwoERej}{100}
\newcommand{\SRTwoEShare}{98}
\newcommand{\SRTwoESpeed}{0.07}
\newcommand{\SRThreeCRej}{94}
\newcommand{\SRThreeCShare}{97}
\newcommand{\SRThreeCTrue}{94}
\newcommand{\SRThreeCSpeed}{0.11}
\newcommand{\SRThreeCRMSE}{0.13}
\newcommand{\SRThreeERej}{100}
\newcommand{\SRThreeEShare}{98}
\newcommand{\SRThreeESpeed}{0.10}
\newcommand{\SRFourCRej}{100}
\newcommand{\SRFourCShare}{99}
\newcommand{\SRFourCTrue}{99}
\newcommand{\SRFourCSpeed}{0.05}
\newcommand{\SRFourCRMSE}{0.04}
\newcommand{\SRFourERej}{100}
\newcommand{\SRFourEShare}{99}
\newcommand{\SRFourESpeed}{0.04}
\newcommand{\SRFiveCRej}{50}
\newcommand{\SRFiveCShare}{53}
\newcommand{\SRFiveCTrue}{98}
\newcommand{\SRFiveCSpeed}{0.32}
\newcommand{\SRFiveCRMSE}{0.25}
\newcommand{\SRFiveCApp}{0.59}
\newcommand{\SRFiveCCover}{0}
\newcommand{\SRFiveERej}{100}
\newcommand{\SRFiveEShare}{58}
\newcommand{\SRFiveESpeed}{0.38}
\newcommand{\SRSixCRej}{95}
\newcommand{\SRSixCShare}{98}
\newcommand{\SRSixCTrue}{98}
\newcommand{\SRSixCSpeed}{0.08}
\newcommand{\SRSixCRMSE}{0.08}
\newcommand{\SRSixCCover}{85}
\newcommand{\SRSixERej}{100}
\newcommand{\SRSixEShare}{98}
\newcommand{\SRSixESpeed}{0.07}
\newcommand{\SRSevenCRej}{12}
\newcommand{\SRSevenCShare}{0}
\newcommand{\SRSevenCTrue}{0}
\newcommand{\SRSevenERej}{15}
\newcommand{\SRSevenEShare}{10}
\newcommand{\SAKappa}{0.07}
\newcommand{\SATwentyZeroFrac}{40.7}
\newcommand{\SATwentyTwentyRejL}{10}
\newcommand{\SATwentyTwentyLatL}{23}
\newcommand{\SATwentyTwentyLatAdmS}{24}
\newcommand{\SAFiftyFiveLatL}{12}
\newcommand{\SAFiftyTwentyPop}{0.11}
\newcommand{\SAFiftyTwentyRejS}{6}
\newcommand{\SAFiftyTwentyRejL}{87}
\newcommand{\SAFiftyTwentyLatL}{21}
\newcommand{\SAEightyTwentyPop}{1.2}
\newcommand{\SAEightyTwentyRejS}{40}
\newcommand{\SAHundredZeroEstS}{6.8}
\newcommand{\SAHundredZeroFrac}{3.5}
\newcommand{\SAHundredTwentyEstS}{21}
\newcommand{\SAHundredTwentyRejS}{91}
\newcommand{\EIFunds}{115}
\newcommand{\EIOneBL}{0.079}
\newcommand{\EIOneBN}{0.066}
\newcommand{\EIOneTL}{7.51}
\newcommand{\EIOneTN}{4.46}
\newcommand{\EIOneTD}{0.66}
\newcommand{\EIOneObs}{55{,}315}
\newcommand{\EIFiveBL}{0.324}
\newcommand{\EIFiveBN}{0.072}
\newcommand{\EIFiveTL}{14.09}
\newcommand{\EIFiveTN}{2.34}
\newcommand{\EIFiveTD}{5.63}
\newcommand{\EIFiveObs}{54{,}855}
\newcommand{\EIFiveNoEvBL}{0.319}
\newcommand{\EIFiveNoEvBN}{0.074}
\newcommand{\EIFiveNoEvTL}{13.99}
\newcommand{\EIFiveNoEvTN}{2.27}
\newcommand{\EIFiveNoEvTD}{5.31}
\newcommand{\EIFiveNoEvObs}{54{,}625}
\newcommand{\EIEqUSBL}{0.230}
\newcommand{\EIEqUSTL}{6.34}
\newcommand{\EIEqUSBN}{0.109}
\newcommand{\EIEqUSTN}{2.70}
\newcommand{\EIEqUSN}{55}
\newcommand{\EIEqUSAsyN}{0.00}
\newcommand{\EIEqUSAsyL}{0.00}
\newcommand{\EIEqUSAsyNext}{0.00}
\newcommand{\EIEqUSAsyRtwo}{2}
\newcommand{\EIEqUSAsyFunds}{55}
\newcommand{\EIEqUSAsyRtwoL}{0}
\newcommand{\EIEqIntBL}{0.271}
\newcommand{\EIEqIntTL}{11.86}
\newcommand{\EIEqIntBN}{$-$0.028}
\newcommand{\EIEqIntTN}{$-$1.27}
\newcommand{\EIEqIntN}{7}
\newcommand{\EIEqIntAsyN}{0.26}
\newcommand{\EIEqIntAsyL}{0.01}
\newcommand{\EIEqIntAsyNext}{$-$0.03}
\newcommand{\EIEqIntAsyRtwo}{43}
\newcommand{\EIEqIntAsyFunds}{7}
\newcommand{\EIEqIntAsyRtwoL}{2}
\newcommand{\EIFIBL}{0.480}
\newcommand{\EIFITL}{11.38}
\newcommand{\EIFIBN}{0.051}
\newcommand{\EIFITN}{0.88}
\newcommand{\EIFIN}{44}
\newcommand{\EIFIAsyN}{0.02}
\newcommand{\EIFIAsyL}{0.00}
\newcommand{\EIFIAsyNext}{0.00}
\newcommand{\EIFIAsyRtwo}{12}
\newcommand{\EIFIAsyFunds}{44}
\newcommand{\EIFIAsyRtwoL}{0}
\newcommand{\EIAltBL}{0.110}
\newcommand{\EIAltTL}{2.73}
\newcommand{\EIAltBN}{0.023}
\newcommand{\EIAltTN}{0.85}
\newcommand{\EIAltN}{9}
\newcommand{\EIAltAsyN}{0.00}
\newcommand{\EIAltAsyL}{0.00}
\newcommand{\EIAltAsyNext}{0.00}
\newcommand{\EIAltAsyRtwo}{3}
\newcommand{\EIAltAsyFunds}{9}
\newcommand{\EIAltAsyRtwoL}{0}
\newcommand{\EIEqUSTD}{1.84}
\newcommand{\EIEqIntTD}{8.37}
\newcommand{\EIFITD}{5.24}
\newcommand{\EIAltTD}{1.56}
\newcommand{\EISdNEqInt}{2.40}
\newcommand{\EISdNEqIntT}{9.6}
\newcommand{\EISdNFI}{0.53}
\newcommand{\EISdNFIT}{2.8}
\newcommand{\EISdNAlt}{1.26}
\newcommand{\EISdNAltT}{3.8}
\newcommand{\EISdNLogTna}{$-$0.09}
\newcommand{\EISdNLogTnaT}{$-$3.0}
\newcommand{\EISdNLogHold}{0.16}
\newcommand{\EISdNLogHoldT}{3.2}
\newcommand{\EISdLEqInt}{1.88}
\newcommand{\EISdLEqIntT}{6.6}
\newcommand{\EISdLFI}{0.76}
\newcommand{\EISdLFIT}{3.5}
\newcommand{\EISdLAlt}{0.93}
\newcommand{\EISdLAltT}{3.0}
\newcommand{\EISdLLogTna}{$-$0.20}
\newcommand{\EISdLLogTnaT}{$-$5.8}
\newcommand{\EISdLLogHold}{0.18}
\newcommand{\EISdLLogHoldT}{3.0}
\newcommand{\HZBoot}{999}
\newcommand{\HZHalfAR}{0.4}
\newcommand{\HZHalfLat}{12}
\newcommand{\HZFunds}{89}
\newcommand{\HZExHOneReal}{0.15}
\newcommand{\HZExHOneSSM}{0.20}
\newcommand{\HZExHOneAR}{0.18}
\newcommand{\HZExHFiveReal}{0.13}
\newcommand{\HZExHFiveRealCI}{[0.08, 0.16]}
\newcommand{\HZExHFiveSSM}{0.14}
\newcommand{\HZExHFiveARWord}{less than 0.01}
\newcommand{\HZExHTenReal}{0.11}
\newcommand{\HZExHTenSSM}{0.11}
\newcommand{\HZExHTenARWord}{less than 0.01}
\newcommand{\HZExHTenCloser}{74}
\newcommand{\HZExHTenAbove}{97}
\newcommand{\HZExHTwentyReal}{0.03}
\newcommand{\HZExHSixtyReal}{$-$0.04}
\newcommand{\HZFIHFiveReal}{0.29}
\newcommand{\HZFIHFiveSSM}{0.22}
\newcommand{\HZFIHFiveARWord}{less than 0.01}
\newcommand{\HZFIN}{25}
\newcommand{\BMBoot}{999}
\newcommand{\BMExOneMean}{37.3}
\newcommand{\BMExOneMeanLS}{0.232}
\newcommand{\BMExOneARone}{38.2}
\newcommand{\BMExOneARoneLS}{0.246}
\newcommand{\BMExOneARp}{38.3}
\newcommand{\BMExOneARpLS}{0.249}
\newcommand{\BMExOneARMA}{41.2}
\newcommand{\BMExOneARMALS}{0.272}
\newcommand{\BMExOneLL}{41.1}
\newcommand{\BMExOneLLLS}{0.264}
\newcommand{\BMExOneSSM}{41.5}
\newcommand{\BMExOneSSMLS}{0.271}
\newcommand{\BMExOneGainARMA}{$-$0.01}
\newcommand{\BMExOneGainARMACI}{[$-$0.05, 0.00]}
\newcommand{\BMExOneGainARp}{1.99}
\newcommand{\BMExOneGainARpCI}{[1.38, 3.19]}
\newcommand{\BMExOneGainARpPos}{88}
\newcommand{\BMExOneGainARone}{3.22}
\newcommand{\BMExOneGainARoneCI}{[1.65, 5.01]}
\newcommand{\BMExOneGainARonePos}{88}
\newcommand{\BMExOneGainLL}{0.76}
\newcommand{\BMExOneGainLLCI}{[0.14, 1.37]}
\newcommand{\BMExFiveMean}{39.0}
\newcommand{\BMExFiveMeanLS}{0.247}
\newcommand{\BMExFiveARone}{39.0}
\newcommand{\BMExFiveARoneLS}{0.248}
\newcommand{\BMExFiveARp}{40.0}
\newcommand{\BMExFiveARpLS}{0.258}
\newcommand{\BMExFiveARMA}{41.5}
\newcommand{\BMExFiveARMALS}{0.269}
\newcommand{\BMExFiveLL}{41.8}
\newcommand{\BMExFiveLLLS}{0.270}
\newcommand{\BMExFiveSSM}{41.5}
\newcommand{\BMExFiveSSMLS}{0.270}
\newcommand{\BMExFiveGainARMA}{$-$0.03}
\newcommand{\BMExFiveGainARMACI}{[$-$0.09, 0.00]}
\newcommand{\BMExFiveGainARp}{1.50}
\newcommand{\BMExFiveGainARpCI}{[0.79, 2.55]}
\newcommand{\BMExFiveGainARone}{2.76}
\newcommand{\BMExFiveGainARoneCI}{[1.48, 4.44]}
\newcommand{\BMExFiveGainLL}{1.21}
\newcommand{\BMExFiveGainLLCI}{[0.23, 1.97]}
\newcommand{\BMExTwentyMean}{42.6}
\newcommand{\BMExTwentyMeanLS}{0.277}
\newcommand{\BMExTwentyARone}{42.5}
\newcommand{\BMExTwentyARoneLS}{0.275}
\newcommand{\BMExTwentyARp}{43.1}
\newcommand{\BMExTwentyARpLS}{0.282}
\newcommand{\BMExTwentyARMA}{43.7}
\newcommand{\BMExTwentyARMALS}{0.294}
\newcommand{\BMExTwentyLL}{41.2}
\newcommand{\BMExTwentyLLLS}{0.269}
\newcommand{\BMExTwentySSM}{43.8}
\newcommand{\BMExTwentySSMLS}{0.292}
\newcommand{\BMExTwentyGainARMA}{$-$0.09}
\newcommand{\BMExTwentyGainARMACI}{[$-$0.18, $-$0.01]}
\newcommand{\BMExTwentyGainARp}{0.57}
\newcommand{\BMExTwentyGainARpCI}{[0.07, 1.30]}
\newcommand{\BMExTwentyGainARone}{0.64}
\newcommand{\BMExTwentyGainARoneCI}{[0.09, 1.52]}
\newcommand{\BMExTwentyGainLL}{1.47}
\newcommand{\BMExTwentyGainLLCI}{[$-$0.33, 3.36]}
\newcommand{\BMAllOneMean}{40.3}
\newcommand{\BMAllOneMeanLS}{0.271}
\newcommand{\BMAllOneARone}{39.7}
\newcommand{\BMAllOneARoneLS}{0.275}
\newcommand{\BMAllOneARp}{40.2}
\newcommand{\BMAllOneARpLS}{0.272}
\newcommand{\BMAllOneARMA}{41.6}
\newcommand{\BMAllOneARMALS}{0.280}
\newcommand{\BMAllOneLL}{41.8}
\newcommand{\BMAllOneLLLS}{0.289}
\newcommand{\BMAllOneSSM}{41.9}
\newcommand{\BMAllOneSSMLS}{0.286}
\newcommand{\BMAllFiveMean}{40.2}
\newcommand{\BMAllFiveMeanLS}{0.273}
\newcommand{\BMAllFiveARone}{40.4}
\newcommand{\BMAllFiveARoneLS}{0.273}
\newcommand{\BMAllFiveARp}{40.7}
\newcommand{\BMAllFiveARpLS}{0.273}
\newcommand{\BMAllFiveARMA}{41.9}
\newcommand{\BMAllFiveARMALS}{0.286}
\newcommand{\BMAllFiveLL}{42.3}
\newcommand{\BMAllFiveLLLS}{0.283}
\newcommand{\BMAllFiveSSM}{41.8}
\newcommand{\BMAllFiveSSMLS}{0.285}
\newcommand{\BMAllTwentyMean}{43.9}
\newcommand{\BMAllTwentyMeanLS}{0.304}
\newcommand{\BMAllTwentyARone}{43.9}
\newcommand{\BMAllTwentyARoneLS}{0.305}
\newcommand{\BMAllTwentyARp}{44.4}
\newcommand{\BMAllTwentyARpLS}{0.306}
\newcommand{\BMAllTwentyARMA}{45.1}
\newcommand{\BMAllTwentyARMALS}{0.309}
\newcommand{\BMAllTwentyLL}{43.0}
\newcommand{\BMAllTwentyLLLS}{0.293}
\newcommand{\BMAllTwentySSM}{44.7}
\newcommand{\BMAllTwentySSMLS}{0.308}
\newcommand{\FBReps}{499}
\newcommand{\FBSizeCI}{[81, 115]}
\newcommand{\FBLatentCI}{[0.05, 0.11]}
\newcommand{\FBApparentCI}{[0.76, 0.85]}
\newcommand{\FBTransientCI}{[96, 99]}
\newcommand{\FBJaccard}{0.80}
\newcommand{\CDBoot}{999}
\newcommand{\CDLatBoot}{499}
\newcommand{\CDSecNormOne}{0.89}
\newcommand{\CDSecNormFive}{0.31}
\newcommand{\CDSecShare}{0.76}
\newcommand{\CDSecUpper}{2.54}
\newcommand{\CDSecLatAdm}{0}
\newcommand{\CDEqUSNormOne}{0.86}
\newcommand{\CDEqUSNormFive}{0.55}
\newcommand{\CDEqUSShare}{0.15}
\newcommand{\CDEqUSUpper}{0.92}
\newcommand{\CDEqUSLatAdm}{0}
\newcommand{\CDEqIntNormOne}{0.29}
\newcommand{\CDEqIntNormFive}{0.74}
\newcommand{\CDEqIntShare}{0.92}
\newcommand{\CDEqIntUpper}{2.62}
\newcommand{\CDEqIntLatAdm}{0}
\newcommand{\CDNoEvEqIntNormOne}{0.26}
\newcommand{\CDFINormOne}{0.20}
\newcommand{\CDFINormFive}{0.57}
\newcommand{\CDFIShare}{1.03}
\newcommand{\CDFIUpper}{2.57}
\newcommand{\CDFILatAdm}{15}
\newcommand{\CDNoEvFINormOne}{0.20}
\newcommand{\CDAltNormOne}{0.48}
\newcommand{\CDAltNormFive}{0.31}
\newcommand{\CDAltShare}{0.60}
\newcommand{\CDAltUpper}{2.22}
\newcommand{\CDAltLatAdm}{0}
\newcommand{\CDStatEqIntNormOne}{0.28}
\newcommand{\CDStatFINormOne}{0.18}
\newcommand{\CDFXNormOne}{0.23}
\newcommand{\CDFXNormFive}{0.17}
\newcommand{\CDFXShare}{0.26}
\newcommand{\CDFXUpper}{0.64}
\newcommand{\CDFXLatAdm}{0}
\newcommand{\CDFXClipNormOne}{0.31}
\newcommand{\CDFXClipNormFive}{0.096}
\newcommand{\CDFXClipShare}{0.18}
\newcommand{\CDFXClipUpper}{0.45}
\newcommand{\CDFXClipLatAdm}{0}
\newcommand{\CVFiveReal}{0.49}
\newcommand{\CVFiveSSM}{0.37}
\newcommand{\CVFiveAR}{0.01}
\newcommand{\CVFiveDiffSSMCI}{[$-$0.30, 0.48]}
\newcommand{\CVFiveDiffARCI}{[0.10, 0.72]}
\newcommand{\CVTwentyReal}{0.45}
\newcommand{\CVTwentySSM}{0.23}
\newcommand{\CVTwentyARWord}{practically zero}
\newcommand{\CVFITenReal}{0.87}
\newcommand{\CVFITenSSM}{0.50}
\newcommand{\CVMTenReal}{0.11}
\newcommand{\CVMTenSSM}{0.14}
\newcommand{\CVMFITenReal}{0.45}
\newcommand{\CVHalfAR}{0.4}
\newcommand{\CVHalfLatent}{12}
\newcommand{\CVHalfLatentIQR}{[7, 17]}
\newcommand{\SZNZeroHCRej}{15}
\newcommand{\SZNHalfHCRej}{11}
\newcommand{\SZNZeroHBRej}{7}
\newcommand{\SZNHalfHBRej}{7}
\newcommand{\SZRWBRej}{76}
\newcommand{\SZRWBEdgeHi}{36}
\newcommand{\SZRWBSpeed}{0.011}
\newcommand{\SZRWARBRej}{17}
\newcommand{\SZRWARBSpeed}{0.322}
\newcommand{\SZTwoBRej}{81}
\newcommand{\SZTwoBSpeed}{0.215}
\newcommand{\SZPanelMixedFDRFam}{1.5}
\newcommand{\SZPanelMixedFDRSub}{1.2}
\newcommand{\DMSetN}{115}
\newcommand{\DMSetLRRej}{28}
\newcommand{\DMSetBestConst}{91}
\newcommand{\DMSetBestDrift}{7}
\newcommand{\DMSetBestBreak}{17}
\newcommand{\DMSetZeroSpeed}{0.071}
\newcommand{\DMSetOneSpeed}{0.090}
\newcommand{\DMSetOneTrans}{97.3}
\newcommand{\DMSetTwoSpeed}{0.114}
\newcommand{\DMSetTwoTrans}{97.2}
\newcommand{\DMSetProfOneFlat}{0.32}
\newcommand{\CCSecPowAMax}{58}
\newcommand{\CCSecInvUB}{empty}
\newcommand{\CCEqUSSizeBNOne}{19}
\newcommand{\CCEqUSPowAMin}{10}
\newcommand{\CCEqUSPowCMin}{62}
\newcommand{\CCEqUSInvUB}{empty}
\newcommand{\CCEqIntSizeBNOne}{3}
\newcommand{\CCEqIntInvUB}{1.40}
\newcommand{\CCFIInvUB}{1.72}
\newcommand{\CCAltInvUB}{0.89}
\newcommand{\CCFXSizeBNOne}{5}
\newcommand{\CCFXInvUB}{0.23}
\newcommand{\CCEqUSNoEvSizeBNOne}{19}
\newcommand{\PCFXOneRatio}{0.98}
\newcommand{\PCFXOneRatioIQR}{[0.95, 1.01]}
\newcommand{\PCFundsOneRatio}{0.98}
\newcommand{\PCFundsOneRatioIQR}{[0.89, 1.06]}
\newcommand{\PCFundsOneDPhi}{0.021}
\newcommand{\SCFullAllRej}{122}
\newcommand{\SCFullAllNonPos}{7}
\newcommand{\SCFullAllSet}{115}
\newcommand{\SCFullEqUSRej}{55}
\newcommand{\SCFullEqUSSet}{55}
\newcommand{\SCFullEqIntRej}{13}
\newcommand{\SCFullEqIntNonPos}{6}
\newcommand{\SCFullEqIntSet}{7}
\newcommand{\SCFullFIRej}{44}
\newcommand{\SCFullFISet}{44}
\newcommand{\SCFullAltRej}{10}
\newcommand{\SCFullAltSet}{9}
\newcommand{\SCFullEdgePhi}{3}
\newcommand{\SCExAllRej}{100}
\newcommand{\SCExAllSet}{89}
\newcommand{\SCExEqUSRej}{55}
\newcommand{\SCExEqUSSet}{55}
\newcommand{\SCExEqIntRej}{14}
\newcommand{\SCExEqIntSet}{4}
\newcommand{\SCExFIRej}{26}
\newcommand{\SCExFISet}{25}
\newcommand{\SCExAltRej}{5}
\newcommand{\SCExAltSet}{5}
\newcommand{\WBNZeroHBRej}{5}
\newcommand{\WBNHalfHBRej}{4}
\newcommand{\WBSNineteenBRej}{98}
\newcommand{\WBFundsRej}{102}
\newcommand{\WBFundsOverlap}{101}
\newcommand{\WBFundsSpeed}{0.07}
\newcommand{\WBFundsTrans}{98}
\newcommand{\OFTicker}{MYCJ}
\newcommand{\OFGroup}{fixed income}
\newcommand{\OFClipped}{three}
\newcommand{\SPYKappaTrain}{0.854}
\newcommand{\SPYKappaTrainLo}{0.726}
\newcommand{\SPYKappaTrainHi}{1.020}
\newcommand{\SPYKappaFull}{0.919}
\newcommand{\SPYKappaFullLo}{0.805}
\newcommand{\SPYKappaFullHi}{1.004}
\newcommand{\SPYMAERW}{3.38}
\newcommand{\SPYRMSERW}{6.01}
\newcommand{\SPYLargestGap}{-46.94}
\newcommand{\TOKappaNoOut}{0.880}
\newcommand{\TOHalfKappaFull}{45.9\%}
\newcommand{\TOHalfKappaNoOut}{44.0\%}
\newcommand{\TOPredRtwo}{42.7\%}
\newcommand{\TORealRtwo}{46.7\%}
\newcommand{\TOOutShareParity}{48\%}
\newcommand{\TOADF}{-7.35}
\newcommand{\TORankRho}{0.117}
\newcommand{\TORankLo}{0.018}
\newcommand{\TORankHi}{0.210}
\newcommand{\TOLinRMSE}{4.38}
\newcommand{\TOLinMAE}{2.44}
\newcommand{\TOLinRtwo}{46.7}
\newcommand{\TOLinRtwoNoOut}{44.3}
\newcommand{\TOARtwoRMSE}{4.32}
\newcommand{\TOARtwoMAE}{2.38}
\newcommand{\TOARtwoRtwo}{48.2}
\newcommand{\TOARtwoRtwoNoOut}{47.2}
\newcommand{\TOARtwoExcess}{$+$1.5}
\newcommand{\TOARtwoP}{0.11}
\newcommand{\TOParRMSE}{4.37}
\newcommand{\TOParMAE}{2.44}
\newcommand{\TOParRtwo}{47.2}
\newcommand{\TOParRtwoNoOut}{44.3}
\newcommand{\TOParExcess}{$+$0.4}
\newcommand{\TOParP}{0.25}
\newcommand{\CSBoot}{1{,}999}
\newcommand{\CSExAnteN}{74}
\newcommand{\CSStableN}{130}
\newcommand{\CSShiftedN}{23}
\newcommand{\CSStableErr}{$-$0.005}
\newcommand{\CSShiftedErr}{$-$0.292}
\newcommand{\CSCWBY}{57}
\newcommand{\CSCWBYExAnte}{30}
\newcommand{\CSCWBYNoEvent}{62}
\newcommand{\CSPrevEventUSShare}{3\%}
\newcommand{\CSPrevEventSpy}{$-$1.3}
\newcommand{\CSEventN}{51}
\newcommand{\CSEventUSShare}{69\%}
\newcommand{\CSEventUSMed}{-14.5}
\newcommand{\CSEventFIShare}{4\%}
\newcommand{\CSEventIntShare}{0\%}
\newcommand{\LBAllN}{153}
\newcommand{\LBAllSpearman}{0.40}
\newcommand{\LBAllSpearmanCI}{[0.05, 0.71]}
\newcommand{\LBAllSpearmanBasic}{[0.09, 0.75]}
\newcommand{\LBAllSlope}{0.58}
\newcommand{\LBAllSlopeCI}{[0.12, 0.97]}
\newcommand{\LBAllSlopeBasic}{[0.19, 1.03]}
\newcommand{\LBAllSlopeBootMed}{0.56}
\newcommand{\LBAllErr}{$-$0.019}
\newcommand{\LBAllErrCI}{[$-$0.117, 0.031]}
\newcommand{\LBAllEqUSErrCI}{[$-$0.097, 0.055]}
\newcommand{\LBExN}{74}
\newcommand{\LBExSpearman}{0.35}
\newcommand{\LBExSpearmanBasic}{[$-$0.01, 0.80]}
\newcommand{\LBExSlope}{0.53}
\newcommand{\LBExSlopeBasic}{[0.05, 1.27]}
\newcommand{\LBExErr}{$-$0.078}
\newcommand{\LBExErrCI}{[$-$0.174, 0.022]}
\newcommand{\LBExEqUSErr}{$+$0.004}
\newcommand{\LBExEqUSErrCI}{[$-$0.101, 0.051]}
\newcommand{\LBExFIErr}{$-$0.187}
\newcommand{\LBExFIErrCI}{[$-$0.466, 0.015]}
\newcommand{\LBNoEvN}{153}
\newcommand{\LBNoEvSpearman}{0.40}
\newcommand{\LBNoEvSpearmanBasic}{[0.12, 0.75]}
\newcommand{\LBNoEvSlope}{0.59}
\newcommand{\LBNoEvSlopeBasic}{[0.22, 1.05]}
\newcommand{\LBNoEvErr}{$-$0.035}
\newcommand{\LBNoEvErrCI}{[$-$0.127, 0.014]}
\newcommand{\LBNoEvEqUSErr}{$-$0.019}
\newcommand{\LBNoEvEqUSErrCI}{[$-$0.098, 0.027]}
\newcommand{\LBNoEvFIErr}{$-$0.146}
\newcommand{\LBNoEvFIErrCI}{[$-$0.405, 0.004]}
\newcommand{\LBExNoEvN}{74}
\newcommand{\LBExNoEvSpearman}{0.34}
\newcommand{\LBExNoEvSpearmanBasic}{[0.00, 0.79]}
\newcommand{\LBExNoEvSlope}{0.55}
\newcommand{\LBExNoEvSlopeBasic}{[0.09, 1.31]}
\newcommand{\LBExNoEvErr}{$-$0.081}
\newcommand{\LBExNoEvErrCI}{[$-$0.179, 0.016]}
\newcommand{\LBExNoEvEqUSErr}{$-$0.021}
\newcommand{\LBExNoEvEqUSErrCI}{[$-$0.107, 0.022]}
\newcommand{\LBExNoEvFIErr}{$-$0.173}
\newcommand{\LBExNoEvFIErrCI}{[$-$0.461, 0.011]}
\newcommand{\CSFIBY}{36}
\newcommand{\LXExN}{89}
\newcommand{\LXExPos}{88}
\newcommand{\LXExPosCI}{[70, 91]}
\newcommand{\LXExCW}{84}
\newcommand{\LXExBY}{56}
\newcommand{\LXExVsARtwo}{87}
\newcommand{\LXExStatN}{22}
\newcommand{\LXExStatGain}{$+$5.0}
\newcommand{\LXExStatGainCI}{[$+$3.1, $+$7.1]}
\newcommand{\LXExStatPos}{91}
\newcommand{\LXExStatPosCI}{[77, 95]}
\newcommand{\LXExStatCW}{91}
\newcommand{\LXExStatBY}{15}
\newcommand{\LXExStatVsARtwo}{91}
\newcommand{\LXExNoEvN}{89}
\newcommand{\LXExNoEvGain}{$+$3.4}
\newcommand{\LXExNoEvGainCI}{[$+$2.0, $+$5.2]}
\newcommand{\LXExNoEvPos}{87}
\newcommand{\LXExNoEvPosCI}{[66, 91]}
\newcommand{\LXExNoEvCW}{85}
\newcommand{\LXExNoEvBY}{60}
\newcommand{\LXExNoEvVsARtwo}{84}
\newcommand{\LXRestN}{64}
\newcommand{\LXRestGainCI}{[$+$0.2, $+$0.8]}
\newcommand{\LXRestPos}{83}
\newcommand{\LXRestPosCI}{[66, 89]}
\newcommand{\LXRestCW}{59}
\newcommand{\LXRestBY}{29}
\newcommand{\LXRestVsARtwo}{66}
\newcommand{\LXEveryN}{153}
\newcommand{\LXEveryGain}{$+$1.5}
\newcommand{\LXEveryGainCI}{[$+$0.9, $+$2.7]}
\newcommand{\LXEveryPos}{86}
\newcommand{\LXEveryPosCI}{[71, 88]}
\newcommand{\LXEveryCW}{74}
\newcommand{\LXEveryBY}{83}
\newcommand{\LXEveryVsARtwo}{78}
\newcommand{\LXExEqUSN}{55}
\newcommand{\LXExEqUSGain}{$+$1.8}
\newcommand{\LXExEqUSGainCI}{[$+$0.4, $+$3.9]}
\newcommand{\LXExEqUSPos}{82}
\newcommand{\LXExEqUSPosCI}{[56, 89]}
\newcommand{\LXExEqUSCW}{78}
\newcommand{\LXExEqUSBY}{28}
\newcommand{\LXExEqUSVsARtwo}{84}
\newcommand{\LXExFIN}{25}
\newcommand{\LXExFIGainCI}{[$+$8.1, $+$13.8]}
\newcommand{\LXExFIPos}{100}
\newcommand{\LXExFIPosCI}{[92, 100]}
\newcommand{\LXExFICW}{100}
\newcommand{\LXExFIBY}{23}
\newcommand{\LXExFIVsARtwo}{92}
\newcommand{\LXExAltN}{5}
\newcommand{\LXExAltGain}{$+$3.0}
\newcommand{\LXExAltGainCI}{[$+$0.3, $+$6.9]}
\newcommand{\LXExAltPos}{80}
\newcommand{\LXExAltPosCI}{[60, 100]}
\newcommand{\LXExAltCW}{80}
\newcommand{\LXExAltBY}{3}
\newcommand{\LXExAltVsARtwo}{80}
\newcommand{\CRSecP}{0.97}
\newcommand{\CREqUSP}{0.99}
\newcommand{\CREqIntP}{0.18}
\newcommand{\CRFIP}{0.09}
\newcommand{\CRAltP}{0.24}
\newcommand{\PWMC}{300}
\newcommand{\PWBoot}{299}
\newcommand{\PWSizeLo}{3.0\%}
\newcommand{\PWSizeHi}{22.7\%}
\newcommand{\PWFiveFastZero}{5}
\newcommand{\PWFiveFastHalf}{31}
\newcommand{\PWFiveFastOne}{56}
\newcommand{\PWFiveFastTwo}{89}
\newcommand{\PWFiveFastFive}{100}
\newcommand{\PWFiveFastTen}{100}
\newcommand{\PWFiveSlowZero}{3}
\newcommand{\PWFiveSlowHalf}{8}
\newcommand{\PWFiveSlowOne}{10}
\newcommand{\PWFiveSlowTwo}{19}
\newcommand{\PWFiveSlowFive}{57}
\newcommand{\PWFiveSlowTen}{92}
\newcommand{\PWElevenFastZero}{9}
\newcommand{\PWElevenFastHalf}{32}
\newcommand{\PWElevenFastOne}{66}
\newcommand{\PWElevenFastTwo}{98}
\newcommand{\PWElevenFastFive}{100}
\newcommand{\PWElevenFastTen}{100}
\newcommand{\PWElevenSlowZero}{4}
\newcommand{\PWElevenSlowHalf}{6}
\newcommand{\PWElevenSlowOne}{6}
\newcommand{\PWElevenSlowTwo}{17}
\newcommand{\PWElevenSlowFive}{55}
\newcommand{\PWElevenSlowTen}{96}
\newcommand{\PWFiveFastLongZero}{4}
\newcommand{\PWFiveFastLongHalf}{91}
\newcommand{\PWFiveFastLongOne}{100}
\newcommand{\PWFiveFastLongTwo}{100}
\newcommand{\PWFiveFastLongFive}{100}
\newcommand{\PWFiveFastLongTen}{100}
\newcommand{\PWFiveSlowLongZero}{5}
\newcommand{\PWFiveSlowLongHalf}{23}
\newcommand{\PWFiveSlowLongOne}{49}
\newcommand{\PWFiveSlowLongTwo}{82}
\newcommand{\PWFiveSlowLongFive}{100}
\newcommand{\PWFiveSlowLongTen}{100}
\newcommand{\PWCalSecZero}{5}
\newcommand{\PWCalSecOne}{98}
\newcommand{\PWCalSecTwo}{100}
\newcommand{\PWCalSecFive}{100}
\newcommand{\PWCalSecTen}{100}
\newcommand{\PWCalEqUSZero}{23}
\newcommand{\PWCalEqUSOne}{47}
\newcommand{\PWCalEqUSTwo}{77}
\newcommand{\PWCalEqUSFive}{100}
\newcommand{\PWCalEqUSTen}{100}
\newcommand{\PWCalEqIntZero}{9}
\newcommand{\PWCalEqIntOne}{76}
\newcommand{\PWCalEqIntTwo}{97}
\newcommand{\PWCalEqIntFive}{100}
\newcommand{\PWCalEqIntTen}{100}
\newcommand{\PWCalFIZero}{9}
\newcommand{\PWCalFIOne}{67}
\newcommand{\PWCalFITwo}{97}
\newcommand{\PWCalFIFive}{100}
\newcommand{\PWCalFITen}{100}
\newcommand{\PWCalAltZero}{6}
\newcommand{\PWCalAltOne}{86}
\newcommand{\PWCalAltTwo}{100}
\newcommand{\PWCalAltFive}{100}
\newcommand{\PWCalAltTen}{100}
\newcommand{\FXKappaMedCI}{[0.96, 0.98]}
\newcommand{\FXExSet}{16}
\newcommand{\FXSignal}{3}
\newcommand{\FXOSGain}{$+$0.4}
\newcommand{\FXOSBY}{13}
\newcommand{\FXMC}{150}
\newcommand{\FXPBoot}{199}
\newcommand{\FXDiag}{48.5}
\newcommand{\FXSym}{47.7}
\newcommand{\FXFull}{46.9}
\newcommand{\FXShareMain}{0.26}
\newcommand{\FXNullShareMain}{0.20}
\newcommand{\FXPMain}{0.113}
\newcommand{\FXShareFirst}{0.84}
\newcommand{\FXPFirst}{0.007}
\newcommand{\FXShareSecond}{0.17}
\newcommand{\FXPSecond}{0.995}
\newcommand{\FXPClip}{0.218}
\newcommand{\FXPAll}{0.001}
\newcommand{\FXPowerZero}{17}
\newcommand{\FXPowerTenth}{55}
\newcommand{\FXPowerFifth}{89}
\newcommand{\FXPowerHalf}{100}
\newcommand{\RTFunds}{115}
\newcommand{\RTBIC}{11}
\newcommand{\RTAdm}{74}
\newcommand{\RTWhite}{82}
\newcommand{\RTOne}{98}
\newcommand{\RTSlow}{0.06}
\newcommand{\RTAboveHalf}{96}
\newcommand{\RTHalfN}{241}
\newcommand{\RTQuarterN}{120}
\newcommand{\RTHATrans}{98}
\newcommand{\RTHALatent}{0.07}
\newcommand{\RTHAAdm}{90}
\newcommand{\RTHAApparent}{0.85}
\newcommand{\RTHBTrans}{95}
\newcommand{\RTHBLatent}{0.11}
\newcommand{\RTHBAdm}{90}
\newcommand{\RTHBApparent}{0.82}
\newcommand{\RTQATrans}{91}
\newcommand{\RTQALatent}{0.09}
\newcommand{\RTQAAdm}{75}
\newcommand{\RTQAApparent}{0.90}
\newcommand{\RTQBTrans}{82}
\newcommand{\RTQBLatent}{0.12}
\newcommand{\RTQBAdm}{72}
\newcommand{\RTQBApparent}{0.82}
\newcommand{\RTQCTrans}{80}
\newcommand{\RTQCLatent}{0.23}
\newcommand{\RTQCAdm}{79}
\newcommand{\RTQCApparent}{0.84}
\newcommand{\RTQDTrans}{80}
\newcommand{\RTQDLatent}{0.16}
\newcommand{\RTQDAdm}{78}
\newcommand{\RTQDApparent}{0.82}
\newcommand{\RCBoot}{1{,}999}
\newcommand{\RCMC}{200}
\newcommand{\RCPBoot}{199}
\newcommand{\RCFXMC}{50}
\newcommand{\RCFXBoot}{999}
\newcommand{\RCOrdersAbove}{50}
\newcommand{\RCBYIndep}{3}
\newcommand{\RCPowTwoLo}{78}
\newcommand{\RCSizeBOldHi}{13}
\newcommand{\RCSizeBIndHi}{44}
\newcommand{\RCSizeBJointLo}{2}
\newcommand{\RCSizeBJointHi}{22}
\newcommand{\RCSecPInd}{0.96}
\newcommand{\RCSecPJointNoEv}{0.61}
\newcommand{\RCSecSizeOld}{5}
\newcommand{\RCSecSizeJoint}{8}
\newcommand{\RCSecPowTwo}{100}
\newcommand{\RCEqUSPInd}{0.94}
\newcommand{\RCEqUSPJointNoEv}{0.95}
\newcommand{\RCEqUSSizeOld}{13}
\newcommand{\RCEqUSSizeJoint}{22}
\newcommand{\RCEqUSPowTwo}{78}
\newcommand{\RCEqIntShare}{0.9}
\newcommand{\RCEqIntPInd}{0.013}
\newcommand{\RCEqIntPJointNoEv}{0.025}
\newcommand{\RCEqIntSizeOld}{0}
\newcommand{\RCEqIntSizeJoint}{4}
\newcommand{\RCEqIntPowTwo}{98}
\newcommand{\RCFIShare}{1.0}
\newcommand{\RCFIPInd}{0.011}
\newcommand{\RCFIPJointNoEv}{0.019}
\newcommand{\RCFISizeOld}{1}
\newcommand{\RCFISizeJoint}{3}
\newcommand{\RCFIPowTwo}{96}
\newcommand{\RCAltPInd}{0.100}
\newcommand{\RCAltPJointNoEv}{0.029}
\newcommand{\RCAltSizeOld}{2}
\newcommand{\RCAltSizeJoint}{3}
\newcommand{\RCAltPowTwo}{100}
\newcommand{\RCStatEqUSPJoint}{0.98}
\newcommand{\RCStatEqIntPJoint}{0.25}
\newcommand{\RCStatFIPJoint}{0.010}
\newcommand{\RCFXPInd}{0.001}
\newcommand{\RCFXSizeOld}{18}
\newcommand{\RCFXSizeJoint}{26}
\newcommand{\RCFXSizeInd}{52}
\newcommand{\RCFXPowHalf}{100}
\newcommand{\RCFXClipPInd}{0.066}
\newcommand{\RCFXClipSizeOld}{0}
\newcommand{\RCFXClipSizeJoint}{4}
\newcommand{\RCFXClipPowHalf}{100}
\newcommand{\RCStatSecPJoint}{--}
\newcommand{\RCStatAltPJoint}{--}
\newcommand{\MBReps}{1{,}999}
\newcommand{\MBFunds}{115}
\newcommand{\MBBlock}{20}
\newcommand{\MBLatentBootMed}{0.09}
\newcommand{\MBLatentCI}{[0.06, 0.12]}
\newcommand{\MBLatentBasic}{[0.01, 0.08]}
\newcommand{\MBApparentCI}{[0.80, 0.88]}
\newcommand{\MBTransientCI}{[96\%, 99\%]}
\newcommand{\MBRatioCI}{[5.5, 12.2]}
\newcommand{\MBSEMed}{0.12}
\newcommand{\MBBiasMed}{0.04}
\newcommand{\MBDiffExcl}{81\%}
\newcommand{\MBGaussLatentBootMed}{0.09}
\newcommand{\MBGaussLatentCI}{[0.07, 0.10]}
\newcommand{\MBGaussLatentBasic}{[0.03, 0.06]}
\newcommand{\MBGaussApparentCI}{[0.82, 0.86]}
\newcommand{\MBGaussTransientCI}{[97\%, 98\%]}
\newcommand{\MBGaussSEMed}{0.12}
\newcommand{\MBBlockLatentBootMed}{0.14}
\newcommand{\MBBlockLatentCI}{[0.09, 0.22]}
\newcommand{\MBBlockLatentBasic}{[$-$0.09, 0.04]}
\newcommand{\MBBlockApparentCI}{[0.75, 0.88]}
\newcommand{\MBBlockTransientCI}{[86\%, 97\%]}
\newcommand{\MBBlockSEMed}{0.21}
\newcommand{\MBFastN}{67}
\newcommand{\MBSlowN}{48}
\newcommand{\MBFastSE}{0.19}
\newcommand{\MBSlowSE}{0.03}
\newcommand{\FXOSGainMax}{3.2}
\newcommand{\FXTableRows}{AUD--CAD & 2.7 & 0.9 & 0.97 [0.95, 1.00] & 46.9 & 48.8 & 0.001 & 4 & 100.0 \\ AUD--JPY & 2.1 & 0.8 & 0.91 [0.87, 0.94] & 45.4 & 43.4 & 0.001 & 4 & 100.0 \\ AUD--NZD & 3.5 & 1.1 & 0.97 [0.94, 0.99] & 47.1 & 49.2 & 0.001 & 2 & 100.0 \\ CAD--CHF & 2.5 & 0.9 & 0.97 [0.95, 0.99] & 48.0 & 48.7 & 0.001 & 2 & 100.0 \\ CAD--JPY & 2.4 & 0.7 & 0.98 [0.94, 1.01] & 49.9 & 47.2 & 0.001 & 3 & 100.0 \\ CHF--JPY & 2.2 & 0.8 & 0.96 [0.93, 0.99] & 48.7 & 46.9 & 0.001 & 2 & 100.0 \\ EUR--AUD & 1.9 & 0.8 & 0.97 [0.95, 0.99] & 47.5 & 48.9 & 0.001 & 2 & 100.0 \\ EUR--CAD & 2.2 & 0.7 & 0.99 [0.88, 1.02] & 49.7 & 47.0 & 0.001 & 3 & 100.0 \\ EUR--CHF & 2.2 & 0.8 & 1.00 [0.96, 1.03] & 49.5 & 50.1 & 0.001 & 2 & 100.0 \\ EUR--GBP & 2.1 & 0.8 & 1.01 [0.97, 1.05] & 50.9 & 49.8 & 1.000 & -- & -- \\ EUR--JPY & 1.8 & 0.8 & 0.92 [0.89, 0.95] & 45.9 & 44.5 & 0.001 & 5 & 100.0 \\ EUR--NOK & 4.0 & 0.6 & 0.95 [0.87, 1.00] & 44.4 & 49.0 & 0.042 & -- & -- \\ EUR--PLN & 9.2 & 0.9 & 1.01 [0.92, 1.10] & 50.5 & 48.4 & 0.001 & 2 & 99.9 \\ EUR--SEK & 2.8 & 0.6 & 0.97 [0.94, 1.01] & 47.1 & 49.6 & 0.001 & 3 & 100.0 \\ GBP--AUD & 2.1 & 0.8 & 0.99 [0.96, 1.02] & 49.4 & 49.0 & 0.001 & 2 & 100.0 \\ GBP--CAD & 2.0 & 0.7 & 0.96 [0.92, 0.98] & 45.4 & 48.9 & 0.001 & 3 & 100.0 \\ NOK--SEK & 4.4 & 0.8 & 0.98 [0.95, 1.00] & 49.0 & 48.6 & 0.001 & 3 & 99.9 \\}
\newcommand{\FXLRReps}{999}
\newcommand{\RTAdmPct}{64}
\newcommand{\RTQAdmLo}{72}
\newcommand{\RTQAdmHi}{79}
\newcommand{\PWCalNullShareLo}{0.5\%}
\newcommand{\PWCalNullShareHi}{1.1\%}
\newcommand{\PWCalFiveMin}{1.00}
\newcommand{\PWCalTwoMin}{77\%}
\newcommand{\PWCalTwoMax}{100\%}
\newcommand{\PWCalOneMin}{47\%}
\newcommand{\PWCalOneMax}{98\%}
\newcommand{\SRCoverBoot}{199}
\newcommand{\SROneARej}{5}
\newcommand{\SROneAShare}{0}
\newcommand{\SROneBRej}{5}
\newcommand{\SROneBShare}{0}
\newcommand{\SROneDRej}{4}
\newcommand{\SROneDShare}{0}
\newcommand{\SRTwoARej}{54}
\newcommand{\SRTwoAShare}{97}
\newcommand{\SRTwoASpeed}{0.09}
\newcommand{\SRTwoARMSE}{0.07}
\newcommand{\SRTwoBRej}{85}
\newcommand{\SRTwoBShare}{98}
\newcommand{\SRTwoBSpeed}{0.09}
\newcommand{\SRTwoBRMSE}{0.08}
\newcommand{\SRTwoDRej}{100}
\newcommand{\SRTwoDShare}{98}
\newcommand{\SRTwoDSpeed}{0.08}
\newcommand{\SRTwoDRMSE}{0.03}
\newcommand{\SRTwoERMSE}{0.01}
\newcommand{\SRThreeARej}{34}
\newcommand{\SRThreeAShare}{91}
\newcommand{\SRThreeASpeed}{0.12}
\newcommand{\SRThreeARMSE}{0.13}
\newcommand{\SRThreeBRej}{75}
\newcommand{\SRThreeBShare}{95}
\newcommand{\SRThreeBSpeed}{0.12}
\newcommand{\SRThreeBRMSE}{0.16}
\newcommand{\SRThreeDRej}{100}
\newcommand{\SRThreeDShare}{97}
\newcommand{\SRThreeDSpeed}{0.11}
\newcommand{\SRThreeDRMSE}{0.12}
\newcommand{\SRThreeERMSE}{0.07}
\newcommand{\SRFourARej}{55}
\newcommand{\SRFourAShare}{97}
\newcommand{\SRFourASpeed}{0.06}
\newcommand{\SRFourARMSE}{0.07}
\newcommand{\SRFourBRej}{90}
\newcommand{\SRFourBShare}{99}
\newcommand{\SRFourBSpeed}{0.05}
\newcommand{\SRFourBRMSE}{0.06}
\newcommand{\SRFourDRej}{100}
\newcommand{\SRFourDShare}{99}
\newcommand{\SRFourDSpeed}{0.05}
\newcommand{\SRFourDRMSE}{0.02}
\newcommand{\SRFourERMSE}{0.01}
\newcommand{\SRFiveARej}{24}
\newcommand{\SRFiveAShare}{45}
\newcommand{\SRFiveASpeed}{0.21}
\newcommand{\SRFiveARMSE}{0.16}
\newcommand{\SRFiveBRej}{38}
\newcommand{\SRFiveBShare}{50}
\newcommand{\SRFiveBSpeed}{0.26}
\newcommand{\SRFiveBRMSE}{0.21}
\newcommand{\SRFiveDRej}{77}
\newcommand{\SRFiveDShare}{55}
\newcommand{\SRFiveDSpeed}{0.36}
\newcommand{\SRFiveDRMSE}{0.29}
\newcommand{\SRFiveERMSE}{0.31}
\newcommand{\SRSixARej}{47}
\newcommand{\SRSixAShare}{95}
\newcommand{\SRSixASpeed}{0.09}
\newcommand{\SRSixARMSE}{0.07}
\newcommand{\SRSixBRej}{81}
\newcommand{\SRSixBShare}{98}
\newcommand{\SRSixBSpeed}{0.08}
\newcommand{\SRSixBRMSE}{0.09}
\newcommand{\SRSixDRej}{100}
\newcommand{\SRSixDShare}{98}
\newcommand{\SRSixDSpeed}{0.08}
\newcommand{\SRSixDRMSE}{0.06}
\newcommand{\SRSixERMSE}{0.01}
\newcommand{\SRSevenARej}{6}
\newcommand{\SRSevenAShare}{0}
\newcommand{\SRSevenBRej}{6}
\newcommand{\SRSevenBShare}{0}
\newcommand{\SRSevenDRej}{12}
\newcommand{\SRSevenDShare}{0}
\newcommand{\SADTwoFiveZeroPop}{0}
\newcommand{\SADTwoFiveZeroEstS}{0.045}
\newcommand{\SADTwoFiveZeroEstL}{0.0057}
\newcommand{\SADTwoFiveZeroFrac}{47.7}
\newcommand{\SADTwoFiveZeroRejS}{6}
\newcommand{\SADTwoFiveZeroRejL}{7}
\newcommand{\SADTwoFiveOnePop}{0.000014}
\newcommand{\SADTwoFiveOneEstS}{0.048}
\newcommand{\SADTwoFiveOneEstL}{0.0042}
\newcommand{\SADTwoFiveOneFrac}{47.7}
\newcommand{\SADTwoFiveOneRejS}{6}
\newcommand{\SADTwoFiveOneRejL}{3}
\newcommand{\SADTwoFiveFivePop}{0.000071}
\newcommand{\SADTwoFiveFiveEstS}{0.050}
\newcommand{\SADTwoFiveFiveEstL}{0.0036}
\newcommand{\SADTwoFiveFiveFrac}{47.7}
\newcommand{\SADTwoFiveFiveRejS}{6}
\newcommand{\SADTwoFiveFiveRejL}{6}
\newcommand{\SADTwoFiveTenPop}{0.00015}
\newcommand{\SADTwoFiveTenEstS}{0.047}
\newcommand{\SADTwoFiveTenEstL}{0.0056}
\newcommand{\SADTwoFiveTenFrac}{47.7}
\newcommand{\SADTwoFiveTenRejS}{4}
\newcommand{\SADTwoFiveTenRejL}{3}
\newcommand{\SADTwoFiveTwentyPop}{0.00034}
\newcommand{\SADTwoFiveTwentyEstS}{0.052}
\newcommand{\SADTwoFiveTwentyEstL}{0.0048}
\newcommand{\SADTwoFiveTwentyFrac}{47.7}
\newcommand{\SADTwoFiveTwentyRejS}{7}
\newcommand{\SADTwoFiveTwentyRejL}{6}
\newcommand{\SADTwoTwentyZeroPop}{0}
\newcommand{\SADTwoTwentyZeroEstS}{0.051}
\newcommand{\SADTwoTwentyZeroEstL}{0.0041}
\newcommand{\SADTwoTwentyZeroFrac}{40.7}
\newcommand{\SADTwoTwentyZeroRejS}{4}
\newcommand{\SADTwoTwentyZeroRejL}{4}
\newcommand{\SADTwoTwentyOnePop}{0.00030}
\newcommand{\SADTwoTwentyOneEstS}{0.039}
\newcommand{\SADTwoTwentyOneEstL}{0.0034}
\newcommand{\SADTwoTwentyOneFrac}{40.7}
\newcommand{\SADTwoTwentyOneRejS}{4}
\newcommand{\SADTwoTwentyOneRejL}{2}
\newcommand{\SADTwoTwentyFivePop}{0.0016}
\newcommand{\SADTwoTwentyFiveEstS}{0.052}
\newcommand{\SADTwoTwentyFiveEstL}{0.0035}
\newcommand{\SADTwoTwentyFiveFrac}{40.7}
\newcommand{\SADTwoTwentyFiveRejS}{5}
\newcommand{\SADTwoTwentyFiveRejL}{2}
\newcommand{\SADTwoTwentyTenPop}{0.0033}
\newcommand{\SADTwoTwentyTenEstS}{0.048}
\newcommand{\SADTwoTwentyTenEstL}{0.0061}
\newcommand{\SADTwoTwentyTenFrac}{40.7}
\newcommand{\SADTwoTwentyTenRejS}{4}
\newcommand{\SADTwoTwentyTenRejL}{6}
\newcommand{\SADTwoTwentyTwentyPop}{0.0074}
\newcommand{\SADTwoTwentyTwentyEstS}{0.055}
\newcommand{\SADTwoTwentyTwentyEstL}{0.0097}
\newcommand{\SADTwoTwentyTwentyFrac}{40.7}
\newcommand{\SADTwoTwentyTwentyRejS}{5}
\newcommand{\SADTwoTwentyTwentyRejL}{9}
\newcommand{\SADTwoFiftyZeroPop}{0}
\newcommand{\SADTwoFiftyZeroEstS}{0.050}
\newcommand{\SADTwoFiftyZeroEstL}{0.0049}
\newcommand{\SADTwoFiftyZeroFrac}{26.8}
\newcommand{\SADTwoFiftyZeroRejS}{4}
\newcommand{\SADTwoFiftyZeroRejL}{3}
\newcommand{\SADTwoFiftyOnePop}{0.0043}
\newcommand{\SADTwoFiftyOneEstS}{0.062}
\newcommand{\SADTwoFiftyOneEstL}{0.0095}
\newcommand{\SADTwoFiftyOneFrac}{26.8}
\newcommand{\SADTwoFiftyOneRejS}{3}
\newcommand{\SADTwoFiftyOneRejL}{7}
\newcommand{\SADTwoFiftyFivePop}{0.023}
\newcommand{\SADTwoFiftyFiveEstS}{0.067}
\newcommand{\SADTwoFiftyFiveEstL}{0.024}
\newcommand{\SADTwoFiftyFiveFrac}{26.8}
\newcommand{\SADTwoFiftyFiveRejS}{7}
\newcommand{\SADTwoFiftyFiveRejL}{19}
\newcommand{\SADTwoFiftyTenPop}{0.048}
\newcommand{\SADTwoFiftyTenEstS}{0.083}
\newcommand{\SADTwoFiftyTenEstL}{0.044}
\newcommand{\SADTwoFiftyTenFrac}{26.8}
\newcommand{\SADTwoFiftyTenRejS}{8}
\newcommand{\SADTwoFiftyTenRejL}{43}
\newcommand{\SADTwoFiftyTwentyPop}{0.11}
\newcommand{\SADTwoFiftyTwentyEstS}{0.100}
\newcommand{\SADTwoFiftyTwentyEstL}{0.099}
\newcommand{\SADTwoFiftyTwentyFrac}{26.8}
\newcommand{\SADTwoFiftyTwentyRejS}{11}
\newcommand{\SADTwoFiftyTwentyRejL}{82}
\newcommand{\SADTwoEightyZeroPop}{0}
\newcommand{\SADTwoEightyZeroEstS}{0.095}
\newcommand{\SADTwoEightyZeroEstL}{0.015}
\newcommand{\SADTwoEightyZeroFrac}{12.8}
\newcommand{\SADTwoEightyZeroRejS}{1}
\newcommand{\SADTwoEightyZeroRejL}{2}
\newcommand{\SADTwoEightyOnePop}{0.048}
\newcommand{\SADTwoEightyOneEstS}{0.16}
\newcommand{\SADTwoEightyOneEstL}{0.047}
\newcommand{\SADTwoEightyOneFrac}{12.8}
\newcommand{\SADTwoEightyOneRejS}{4}
\newcommand{\SADTwoEightyOneRejL}{25}
\newcommand{\SADTwoEightyFivePop}{0.25}
\newcommand{\SADTwoEightyFiveEstS}{0.19}
\newcommand{\SADTwoEightyFiveEstL}{0.24}
\newcommand{\SADTwoEightyFiveFrac}{12.8}
\newcommand{\SADTwoEightyFiveRejS}{12}
\newcommand{\SADTwoEightyFiveRejL}{77}
\newcommand{\SADTwoEightyTenPop}{0.53}
\newcommand{\SADTwoEightyTenEstS}{0.64}
\newcommand{\SADTwoEightyTenEstL}{0.52}
\newcommand{\SADTwoEightyTenFrac}{12.9}
\newcommand{\SADTwoEightyTenRejS}{24}
\newcommand{\SADTwoEightyTenRejL}{97}
\newcommand{\SADTwoEightyTwentyPop}{1.2}
\newcommand{\SADTwoEightyTwentyEstS}{0.94}
\newcommand{\SADTwoEightyTwentyEstL}{1.2}
\newcommand{\SADTwoEightyTwentyFrac}{13.0}
\newcommand{\SADTwoEightyTwentyRejS}{41}
\newcommand{\SADTwoEightyTwentyRejL}{100}
\newcommand{\SADTwoHundredZeroPop}{0}
\newcommand{\SADTwoHundredZeroEstS}{0.79}
\newcommand{\SADTwoHundredZeroEstL}{0.13}
\newcommand{\SADTwoHundredZeroFrac}{3.5}
\newcommand{\SADTwoHundredZeroRejS}{5}
\newcommand{\SADTwoHundredZeroRejL}{6}
\newcommand{\SADTwoHundredOnePop}{1.00}
\newcommand{\SADTwoHundredOneEstS}{1.7}
\newcommand{\SADTwoHundredOneEstL}{0.80}
\newcommand{\SADTwoHundredOneFrac}{3.5}
\newcommand{\SADTwoHundredOneRejS}{12}
\newcommand{\SADTwoHundredOneRejL}{44}
\newcommand{\SADTwoHundredFivePop}{5.0}
\newcommand{\SADTwoHundredFiveEstS}{3.7}
\newcommand{\SADTwoHundredFiveEstL}{5.0}
\newcommand{\SADTwoHundredFiveFrac}{3.7}
\newcommand{\SADTwoHundredFiveRejS}{28}
\newcommand{\SADTwoHundredFiveRejL}{99}
\newcommand{\SADTwoHundredTenPop}{10.0}
\newcommand{\SADTwoHundredTenEstS}{10}
\newcommand{\SADTwoHundredTenEstL}{9.5}
\newcommand{\SADTwoHundredTenFrac}{3.9}
\newcommand{\SADTwoHundredTenRejS}{57}
\newcommand{\SADTwoHundredTenRejL}{100}
\newcommand{\SADTwoHundredTwentyPop}{20}
\newcommand{\SADTwoHundredTwentyEstS}{18}
\newcommand{\SADTwoHundredTwentyEstL}{20}
\newcommand{\SADTwoHundredTwentyFrac}{4.4}
\newcommand{\SADTwoHundredTwentyRejS}{84}
\newcommand{\SADTwoHundredTwentyRejL}{100}
\newcommand{\SAFiveZeroPop}{0}
\newcommand{\SAFiveZeroEstS}{0.39}
\newcommand{\SAFiveZeroEstL}{0.036}
\newcommand{\SAFiveZeroFrac}{47.7}
\newcommand{\SAFiveZeroRejS}{10}
\newcommand{\SAFiveZeroRejL}{3}
\newcommand{\SAFiveTwentyPop}{0.00034}
\newcommand{\SAFiveTwentyEstS}{0.40}
\newcommand{\SAFiveTwentyEstL}{0.038}
\newcommand{\SAFiveTwentyFrac}{47.7}
\newcommand{\SAFiveTwentyRejS}{11}
\newcommand{\SAFiveTwentyRejL}{7}
\newcommand{\SATwentyZeroPop}{0}
\newcommand{\SATwentyZeroEstS}{0.40}
\newcommand{\SATwentyZeroEstL}{0.037}
\newcommand{\SATwentyZeroRejS}{4}
\newcommand{\SATwentyZeroRejL}{2}
\newcommand{\SATwentyFivePop}{0.0016}
\newcommand{\SATwentyFiveEstS}{0.40}
\newcommand{\SATwentyFiveEstL}{0.043}
\newcommand{\SATwentyFiveFrac}{40.7}
\newcommand{\SATwentyFiveRejS}{9}
\newcommand{\SATwentyFiveRejL}{5}
\newcommand{\SATwentyFiveLatL}{22}
\newcommand{\SATwentyTwentyPop}{0.0074}
\newcommand{\SATwentyTwentyEstS}{0.41}
\newcommand{\SATwentyTwentyEstL}{0.045}
\newcommand{\SATwentyTwentyFrac}{40.7}
\newcommand{\SATwentyTwentyRejS}{8}
\newcommand{\SAFiftyZeroPop}{0}
\newcommand{\SAFiftyZeroEstS}{0.49}
\newcommand{\SAFiftyZeroEstL}{0.045}
\newcommand{\SAFiftyZeroFrac}{26.7}
\newcommand{\SAFiftyZeroRejS}{4}
\newcommand{\SAFiftyZeroRejL}{1}
\newcommand{\SAFiftyFivePop}{0.023}
\newcommand{\SAFiftyFiveEstS}{0.49}
\newcommand{\SAFiftyFiveEstL}{0.069}
\newcommand{\SAFiftyFiveFrac}{26.8}
\newcommand{\SAFiftyFiveRejS}{4}
\newcommand{\SAFiftyFiveRejL}{26}
\newcommand{\SAFiftyTwentyEstS}{0.56}
\newcommand{\SAFiftyTwentyEstL}{0.14}
\newcommand{\SAFiftyTwentyFrac}{26.8}
\newcommand{\SAEightyZeroPop}{0}
\newcommand{\SAEightyZeroEstS}{0.83}
\newcommand{\SAEightyZeroEstL}{0.089}
\newcommand{\SAEightyZeroFrac}{12.8}
\newcommand{\SAEightyZeroRejS}{2}
\newcommand{\SAEightyZeroRejL}{1}
\newcommand{\SAEightyFivePop}{0.25}
\newcommand{\SAEightyFiveEstS}{0.94}
\newcommand{\SAEightyFiveEstL}{0.35}
\newcommand{\SAEightyFiveFrac}{12.8}
\newcommand{\SAEightyFiveRejS}{8}
\newcommand{\SAEightyFiveRejL}{91}
\newcommand{\SAEightyTwentyEstS}{1.7}
\newcommand{\SAEightyTwentyEstL}{1.2}
\newcommand{\SAEightyTwentyFrac}{13.0}
\newcommand{\SAEightyTwentyRejL}{100}
\newcommand{\SAHundredZeroPop}{0}
\newcommand{\SAHundredZeroEstL}{0.93}
\newcommand{\SAHundredZeroRejS}{7}
\newcommand{\SAHundredZeroRejL}{5}
\newcommand{\SAHundredFivePop}{5.0}
\newcommand{\SAHundredFiveEstS}{11}
\newcommand{\SAHundredFiveEstL}{5.8}
\newcommand{\SAHundredFiveFrac}{3.7}
\newcommand{\SAHundredFiveRejS}{36}
\newcommand{\SAHundredFiveRejL}{100}
\newcommand{\SAHundredTwentyPop}{20}
\newcommand{\SAHundredTwentyEstL}{20}
\newcommand{\SAHundredTwentyFrac}{4.4}
\newcommand{\SAHundredTwentyRejL}{100}
\newcommand{\SADTenFiveZeroPop}{0}
\newcommand{\SADTenFiveZeroEstS}{0.90}
\newcommand{\SADTenFiveZeroEstL}{0.091}
\newcommand{\SADTenFiveZeroFrac}{47.7}
\newcommand{\SADTenFiveOnePop}{0.000014}
\newcommand{\SADTenFiveOneEstS}{0.89}
\newcommand{\SADTenFiveOneEstL}{0.092}
\newcommand{\SADTenFiveOneFrac}{47.7}
\newcommand{\SADTenFiveFivePop}{0.000071}
\newcommand{\SADTenFiveFiveEstS}{0.91}
\newcommand{\SADTenFiveFiveEstL}{0.085}
\newcommand{\SADTenFiveFiveFrac}{47.7}
\newcommand{\SADTenFiveTenPop}{0.00015}
\newcommand{\SADTenFiveTenEstS}{0.89}
\newcommand{\SADTenFiveTenEstL}{0.088}
\newcommand{\SADTenFiveTenFrac}{47.7}
\newcommand{\SADTenFiveTwentyPop}{0.00034}
\newcommand{\SADTenFiveTwentyEstS}{0.88}
\newcommand{\SADTenFiveTwentyEstL}{0.091}
\newcommand{\SADTenFiveTwentyFrac}{47.7}
\newcommand{\SADTenTwentyZeroPop}{0}
\newcommand{\SADTenTwentyZeroEstS}{0.90}
\newcommand{\SADTenTwentyZeroEstL}{0.095}
\newcommand{\SADTenTwentyZeroFrac}{40.7}
\newcommand{\SADTenTwentyOnePop}{0.00030}
\newcommand{\SADTenTwentyOneEstS}{0.91}
\newcommand{\SADTenTwentyOneEstL}{0.090}
\newcommand{\SADTenTwentyOneFrac}{40.7}
\newcommand{\SADTenTwentyFivePop}{0.0016}
\newcommand{\SADTenTwentyFiveEstS}{0.94}
\newcommand{\SADTenTwentyFiveEstL}{0.092}
\newcommand{\SADTenTwentyFiveFrac}{40.7}
\newcommand{\SADTenTwentyTenPop}{0.0033}
\newcommand{\SADTenTwentyTenEstS}{0.92}
\newcommand{\SADTenTwentyTenEstL}{0.093}
\newcommand{\SADTenTwentyTenFrac}{40.7}
\newcommand{\SADTenTwentyTwentyPop}{0.0074}
\newcommand{\SADTenTwentyTwentyEstS}{0.92}
\newcommand{\SADTenTwentyTwentyEstL}{0.099}
\newcommand{\SADTenTwentyTwentyFrac}{40.7}
\newcommand{\SADTenFiftyZeroPop}{0}
\newcommand{\SADTenFiftyZeroEstS}{1.0}
\newcommand{\SADTenFiftyZeroEstL}{0.11}
\newcommand{\SADTenFiftyZeroFrac}{26.8}
\newcommand{\SADTenFiftyOnePop}{0.0043}
\newcommand{\SADTenFiftyOneEstS}{1.0}
\newcommand{\SADTenFiftyOneEstL}{0.11}
\newcommand{\SADTenFiftyOneFrac}{26.8}
\newcommand{\SADTenFiftyFivePop}{0.023}
\newcommand{\SADTenFiftyFiveEstS}{1.0}
\newcommand{\SADTenFiftyFiveEstL}{0.13}
\newcommand{\SADTenFiftyFiveFrac}{26.8}
\newcommand{\SADTenFiftyTenPop}{0.048}
\newcommand{\SADTenFiftyTenEstS}{1.0}
\newcommand{\SADTenFiftyTenEstL}{0.16}
\newcommand{\SADTenFiftyTenFrac}{26.8}
\newcommand{\SADTenFiftyTwentyPop}{0.11}
\newcommand{\SADTenFiftyTwentyEstS}{1.1}
\newcommand{\SADTenFiftyTwentyEstL}{0.22}
\newcommand{\SADTenFiftyTwentyFrac}{26.8}
\newcommand{\SADTenEightyZeroPop}{0}
\newcommand{\SADTenEightyZeroEstS}{1.8}
\newcommand{\SADTenEightyZeroEstL}{0.23}
\newcommand{\SADTenEightyZeroFrac}{12.8}
\newcommand{\SADTenEightyOnePop}{0.048}
\newcommand{\SADTenEightyOneEstS}{1.7}
\newcommand{\SADTenEightyOneEstL}{0.27}
\newcommand{\SADTenEightyOneFrac}{12.8}
\newcommand{\SADTenEightyFivePop}{0.25}
\newcommand{\SADTenEightyFiveEstS}{1.9}
\newcommand{\SADTenEightyFiveEstL}{0.46}
\newcommand{\SADTenEightyFiveFrac}{12.8}
\newcommand{\SADTenEightyTenPop}{0.53}
\newcommand{\SADTenEightyTenEstS}{2.0}
\newcommand{\SADTenEightyTenEstL}{0.73}
\newcommand{\SADTenEightyTenFrac}{12.9}
\newcommand{\SADTenEightyTwentyPop}{1.2}
\newcommand{\SADTenEightyTwentyEstS}{2.5}
\newcommand{\SADTenEightyTwentyEstL}{1.3}
\newcommand{\SADTenEightyTwentyFrac}{13.0}
\newcommand{\SADTenHundredZeroPop}{0}
\newcommand{\SADTenHundredZeroEstS}{13}
\newcommand{\SADTenHundredZeroEstL}{2.3}
\newcommand{\SADTenHundredZeroFrac}{3.5}
\newcommand{\SADTenHundredOnePop}{1.00}
\newcommand{\SADTenHundredOneEstS}{13}
\newcommand{\SADTenHundredOneEstL}{3.1}
\newcommand{\SADTenHundredOneFrac}{3.5}
\newcommand{\SADTenHundredFivePop}{5.0}
\newcommand{\SADTenHundredFiveEstS}{14}
\newcommand{\SADTenHundredFiveEstL}{6.8}
\newcommand{\SADTenHundredFiveFrac}{3.7}
\newcommand{\SADTenHundredTenPop}{10.0}
\newcommand{\SADTenHundredTenEstS}{17}
\newcommand{\SADTenHundredTenEstL}{11}
\newcommand{\SADTenHundredTenFrac}{3.9}
\newcommand{\SADTenHundredTwentyPop}{20}
\newcommand{\SADTenHundredTwentyEstS}{21}
\newcommand{\SADTenHundredTwentyEstL}{20}
\newcommand{\SADTenHundredTwentyFrac}{4.4}
\newcommand{\CVN}{89}
\newcommand{\CVOneReal}{0.52}
\newcommand{\CVOneRealCI}{[0.14, 0.76]}
\newcommand{\CVOneSSM}{0.43}
\newcommand{\CVOneAR}{0.23}
\newcommand{\CVFiveRealCI}{[0.12, 0.74]}
\newcommand{\CVTenReal}{0.50}
\newcommand{\CVTenRealCI}{[0.12, 0.77]}
\newcommand{\CVTenSSM}{0.32}
\newcommand{\CVTenAR}{0.00}
\newcommand{\CVTwentyRealCI}{[0.06, 0.72]}
\newcommand{\CVTwentyAR}{0.00}
\newcommand{\CVFIN}{25}
\newcommand{\CVFIOneReal}{0.91}
\newcommand{\CVFIOneRealCI}{[0.47, 0.96]}
\newcommand{\CVFIOneSSM}{0.65}
\newcommand{\CVFIOneAR}{0.19}
\newcommand{\CVFIFiveReal}{0.87}
\newcommand{\CVFIFiveRealCI}{[0.39, 0.93]}
\newcommand{\CVFIFiveSSM}{0.57}
\newcommand{\CVFIFiveAR}{0.01}
\newcommand{\CVFITenRealCI}{[0.36, 0.94]}
\newcommand{\CVFITenAR}{0.00}
\newcommand{\CVFITwentyReal}{0.83}
\newcommand{\CVFITwentyRealCI}{[0.20, 0.91]}
\newcommand{\CVFITwentySSM}{0.38}
\newcommand{\CVFITwentyAR}{0.00}
\newcommand{\CVEqUSN}{55}
\newcommand{\CVEqUSOneReal}{0.12}
\newcommand{\CVEqUSOneRealCI}{[0.07, 0.21]}
\newcommand{\CVEqUSOneSSM}{0.22}
\newcommand{\CVEqUSOneAR}{0.30}
\newcommand{\CVEqUSFiveReal}{0.08}
\newcommand{\CVEqUSFiveRealCI}{[0.04, 0.15]}
\newcommand{\CVEqUSFiveSSM}{0.16}
\newcommand{\CVEqUSFiveAR}{0.02}
\newcommand{\CVEqUSTenReal}{0.10}
\newcommand{\CVEqUSTenRealCI}{[0.06, 0.18]}
\newcommand{\CVEqUSTenSSM}{0.12}
\newcommand{\CVEqUSTenAR}{0.00}
\newcommand{\CVEqUSTwentyReal}{0.05}
\newcommand{\CVEqUSTwentyRealCI}{[0.02, 0.10]}
\newcommand{\CVEqUSTwentySSM}{0.07}
\newcommand{\CVEqUSTwentyAR}{0.00}
\newcommand{\CVMOneReal}{0.15}
\newcommand{\CVMFiveReal}{0.11}
\newcommand{\CVMTwentyReal}{0.05}
\newcommand{\CVMFIOneReal}{0.54}
\newcommand{\CVMFIFiveReal}{0.47}
\newcommand{\CVMFITwentyReal}{0.34}
\newcommand{\CVMEqUSOneReal}{0.08}
\newcommand{\CVMEqUSFiveReal}{0.04}
\newcommand{\CVMEqUSTenReal}{0.05}
\newcommand{\CVMEqUSTwentyReal}{0.00}
\newcommand{\SZLRBoot}{199}
\newcommand{\SZPanelReps}{8}
\newcommand{\SZPanelBoot}{999}
\newcommand{\SZNZeroGCRej}{4}
\newcommand{\SZNZeroGCCI}{[2, 10]}
\newcommand{\SZNZeroGCSpeed}{0.264}
\newcommand{\SZNZeroTCRej}{4}
\newcommand{\SZNZeroTCCI}{[2, 10]}
\newcommand{\SZNZeroTCSpeed}{0.332}
\newcommand{\SZNZeroHCCI}{[9, 23]}
\newcommand{\SZNZeroHCSpeed}{0.299}
\newcommand{\SZNHalfGCRej}{7}
\newcommand{\SZNHalfGCCI}{[3, 14]}
\newcommand{\SZNHalfGCSpeed}{0.456}
\newcommand{\SZNHalfTCRej}{4}
\newcommand{\SZNHalfTCCI}{[2, 10]}
\newcommand{\SZNHalfTCSpeed}{0.458}
\newcommand{\SZNHalfHCCI}{[6, 19]}
\newcommand{\SZNHalfHCSpeed}{0.442}
\newcommand{\SZNHighGCRej}{0}
\newcommand{\SZNHighGCCI}{[0, 4]}
\newcommand{\SZNHighGCSpeed}{--}
\newcommand{\SZNHighTCRej}{0}
\newcommand{\SZNHighTCCI}{[0, 4]}
\newcommand{\SZNHighTCSpeed}{--}
\newcommand{\SZNHighHCRej}{0}
\newcommand{\SZNHighHCCI}{[0, 4]}
\newcommand{\SZNHighHCSpeed}{--}
\newcommand{\SZSFiveCRej}{100}
\newcommand{\SZSFiveCCI}{[93, 100]}
\newcommand{\SZSFiveCSpeed}{0.071}
\newcommand{\SZSNineteenCRej}{100}
\newcommand{\SZSNineteenCCI}{[93, 100]}
\newcommand{\SZSNineteenCSpeed}{0.069}
\newcommand{\SZRWCRej}{100}
\newcommand{\SZRWCCI}{[93, 100]}
\newcommand{\SZRWCSpeed}{0.005}
\newcommand{\SZRWARCRej}{100}
\newcommand{\SZRWARCCI}{[93, 100]}
\newcommand{\SZRWARCSpeed}{0.196}
\newcommand{\SZTwoCRej}{100}
\newcommand{\SZTwoCCI}{[93, 100]}
\newcommand{\SZTwoCSpeed}{0.186}
\newcommand{\SZNZeroGBRej}{4}
\newcommand{\SZNZeroGBCI}{[2, 7]}
\newcommand{\SZNZeroGBEdgeHi}{0}
\newcommand{\SZNZeroGBEdgeNeg}{36}
\newcommand{\SZNZeroGBEdgeA}{0}
\newcommand{\SZNZeroGBSpeed}{0.144}
\newcommand{\SZNZeroTBRej}{4}
\newcommand{\SZNZeroTBCI}{[2, 7]}
\newcommand{\SZNZeroTBEdgeHi}{0}
\newcommand{\SZNZeroTBEdgeNeg}{32}
\newcommand{\SZNZeroTBEdgeA}{0}
\newcommand{\SZNZeroTBSpeed}{0.054}
\newcommand{\SZNZeroHBCI}{[5, 11]}
\newcommand{\SZNZeroHBEdgeHi}{0}
\newcommand{\SZNZeroHBEdgeNeg}{42}
\newcommand{\SZNZeroHBEdgeA}{0}
\newcommand{\SZNZeroHBSpeed}{0.100}
\newcommand{\SZNHalfGBRej}{3}
\newcommand{\SZNHalfGBCI}{[2, 6]}
\newcommand{\SZNHalfGBEdgeHi}{0}
\newcommand{\SZNHalfGBEdgeNeg}{0}
\newcommand{\SZNHalfGBEdgeA}{0}
\newcommand{\SZNHalfGBSpeed}{0.394}
\newcommand{\SZNHalfTBRej}{4}
\newcommand{\SZNHalfTBCI}{[3, 7]}
\newcommand{\SZNHalfTBEdgeHi}{0}
\newcommand{\SZNHalfTBEdgeNeg}{0}
\newcommand{\SZNHalfTBEdgeA}{0}
\newcommand{\SZNHalfTBSpeed}{0.389}
\newcommand{\SZNHalfHBCI}{[5, 11]}
\newcommand{\SZNHalfHBEdgeHi}{0}
\newcommand{\SZNHalfHBEdgeNeg}{0}
\newcommand{\SZNHalfHBEdgeA}{0}
\newcommand{\SZNHalfHBSpeed}{0.360}
\newcommand{\SZNHighGBRej}{1}
\newcommand{\SZNHighGBCI}{[0, 2]}
\newcommand{\SZNHighGBEdgeHi}{0}
\newcommand{\SZNHighGBEdgeNeg}{0}
\newcommand{\SZNHighGBEdgeA}{0}
\newcommand{\SZNHighGBSpeed}{0.067}
\newcommand{\SZNHighTBRej}{1}
\newcommand{\SZNHighTBCI}{[0, 2]}
\newcommand{\SZNHighTBEdgeHi}{0}
\newcommand{\SZNHighTBEdgeNeg}{0}
\newcommand{\SZNHighTBEdgeA}{0}
\newcommand{\SZNHighTBSpeed}{0.054}
\newcommand{\SZNHighHBRej}{2}
\newcommand{\SZNHighHBCI}{[1, 4]}
\newcommand{\SZNHighHBEdgeHi}{0}
\newcommand{\SZNHighHBEdgeNeg}{0}
\newcommand{\SZNHighHBEdgeA}{0}
\newcommand{\SZNHighHBSpeed}{0.072}
\newcommand{\SZSFiveBRej}{43}
\newcommand{\SZSFiveBCI}{[37, 48]}
\newcommand{\SZSFiveBEdgeHi}{1}
\newcommand{\SZSFiveBEdgeNeg}{10}
\newcommand{\SZSFiveBEdgeA}{0}
\newcommand{\SZSFiveBSpeed}{0.064}
\newcommand{\SZSNineteenBRej}{98}
\newcommand{\SZSNineteenBCI}{[95, 99]}
\newcommand{\SZSNineteenBEdgeHi}{0}
\newcommand{\SZSNineteenBEdgeNeg}{0}
\newcommand{\SZSNineteenBEdgeA}{0}
\newcommand{\SZSNineteenBSpeed}{0.081}
\newcommand{\SZRWBCI}{[71, 80]}
\newcommand{\SZRWBEdgeNeg}{6}
\newcommand{\SZRWBEdgeA}{0}
\newcommand{\SZRWARBCI}{[13, 22]}
\newcommand{\SZRWARBEdgeHi}{0}
\newcommand{\SZRWARBEdgeNeg}{0}
\newcommand{\SZRWARBEdgeA}{0}
\newcommand{\SZTwoBCI}{[77, 85]}
\newcommand{\SZTwoBEdgeHi}{0}
\newcommand{\SZTwoBEdgeNeg}{0}
\newcommand{\SZTwoBEdgeA}{0}
\newcommand{\SZNZeroGARej}{4}
\newcommand{\SZNZeroGACI}{[2, 6]}
\newcommand{\SZNZeroTARej}{4}
\newcommand{\SZNZeroTACI}{[2, 6]}
\newcommand{\SZNZeroHARej}{7}
\newcommand{\SZNZeroHACI}{[5, 10]}
\newcommand{\SZNHalfGARej}{5}
\newcommand{\SZNHalfGACI}{[3, 8]}
\newcommand{\SZNHalfTARej}{6}
\newcommand{\SZNHalfTACI}{[4, 10]}
\newcommand{\SZNHalfHARej}{8}
\newcommand{\SZNHalfHACI}{[5, 12]}
\newcommand{\SZNHighGARej}{1}
\newcommand{\SZNHighGACI}{[1, 3]}
\newcommand{\SZNHighTARej}{2}
\newcommand{\SZNHighTACI}{[1, 5]}
\newcommand{\SZNHighHARej}{10}
\newcommand{\SZNHighHACI}{[7, 14]}
\newcommand{\SZSFiveARej}{26}
\newcommand{\SZSFiveACI}{[22, 32]}
\newcommand{\SZSNineteenARej}{85}
\newcommand{\SZSNineteenACI}{[81, 89]}
\newcommand{\SZRWARej}{31}
\newcommand{\SZRWACI}{[26, 37]}
\newcommand{\SZRWARARej}{10}
\newcommand{\SZRWARACI}{[7, 14]}
\newcommand{\SZTwoARej}{51}
\newcommand{\SZTwoACI}{[45, 57]}
\newcommand{\SZPanelMixedRej}{106.1}
\newcommand{\SZPanelMixedFalseFam}{1.6}
\newcommand{\SZPanelMixedFDPMaxFam}{3.7}
\newcommand{\SZPanelMixedFDPMaxSub}{3.6}
\newcommand{\SZPanelMixedTrueDet}{104.5}
\newcommand{\DMAllN}{153}
\newcommand{\DMAllLRRej}{38}
\newcommand{\DMAllDriftZero}{62}
\newcommand{\DMAllNegPhi}{28}
\newcommand{\DMAllBestConst}{126}
\newcommand{\DMAllBestDrift}{8}
\newcommand{\DMAllBestBreak}{19}
\newcommand{\DMAllZeroSpeed}{0.097}
\newcommand{\DMAllZeroTrans}{95.7}
\newcommand{\DMAllZeroHalf}{8.7}
\newcommand{\DMAllOneSpeed}{0.099}
\newcommand{\DMAllOneTrans}{97.3}
\newcommand{\DMAllOneHalf}{7.1}
\newcommand{\DMAllTwoSpeed}{0.139}
\newcommand{\DMAllTwoTrans}{94.9}
\newcommand{\DMAllOOSOneZero}{41.9}
\newcommand{\DMAllOOSOneOne}{42.5}
\newcommand{\DMAllOOSOneBetter}{48}
\newcommand{\DMAllOOSFiveZero}{43.0}
\newcommand{\DMAllOOSFiveOne}{42.8}
\newcommand{\DMAllOOSTwentyZero}{45.2}
\newcommand{\DMAllOOSTwentyOne}{44.8}
\newcommand{\DMSetDriftZero}{45}
\newcommand{\DMSetNegPhi}{17}
\newcommand{\DMSetZeroTrans}{97.9}
\newcommand{\DMSetZeroHalf}{9.9}
\newcommand{\DMSetOneHalf}{7.4}
\newcommand{\DMSetProfZeroPeak}{0.95}
\newcommand{\DMSetProfOnePeak}{0.90}
\newcommand{\DMSetOOSOneZero}{39.9}
\newcommand{\DMSetOOSOneOne}{40.3}
\newcommand{\DMSetOOSOneBetter}{54}
\newcommand{\DMSetOOSFiveZero}{41.3}
\newcommand{\DMSetOOSFiveOne}{41.3}
\newcommand{\DMSetOOSTwentyZero}{44.1}
\newcommand{\DMSetOOSTwentyOne}{43.8}
\newcommand{\DMExN}{89}
\newcommand{\DMExLRRej}{22}
\newcommand{\DMExDriftZero}{30}
\newcommand{\DMExNegPhi}{14}
\newcommand{\DMExBestConst}{72}
\newcommand{\DMExBestDrift}{6}
\newcommand{\DMExBestBreak}{11}
\newcommand{\DMExZeroSpeed}{0.071}
\newcommand{\DMExZeroTrans}{97.8}
\newcommand{\DMExZeroHalf}{9.9}
\newcommand{\DMExOneSpeed}{0.086}
\newcommand{\DMExOneTrans}{97.3}
\newcommand{\DMExOneHalf}{7.7}
\newcommand{\DMExTwoSpeed}{0.108}
\newcommand{\DMExTwoTrans}{97.2}
\newcommand{\DMExOOSOneZero}{41.7}
\newcommand{\DMExOOSOneOne}{41.1}
\newcommand{\DMExOOSOneBetter}{49}
\newcommand{\DMExOOSFiveZero}{42.5}
\newcommand{\DMExOOSFiveOne}{42.0}
\newcommand{\DMExOOSTwentyZero}{44.6}
\newcommand{\DMExOOSTwentyOne}{43.8}
\newcommand{\CCMcSize}{300}
\newcommand{\CCBoot}{199}
\newcommand{\CCMcPow}{100}
\newcommand{\CCOrient}{6}
\newcommand{\CCSecLamMin}{0.72}
\newcommand{\CCSecLamMax}{1.18}
\newcommand{\CCSecRho}{0.276}
\newcommand{\CCSecSigMin}{0.163}
\newcommand{\CCSecResErr}{0.7}
\newcommand{\CCSecSimErr}{3.0}
\newcommand{\CCSecSimErrC}{2.8}
\newcommand{\CCSecSizeANOne}{1}
\newcommand{\CCSecSizeANOneCI}{[0, 2]}
\newcommand{\CCSecSizeANFive}{1}
\newcommand{\CCSecSizeANFiveCI}{[0, 3]}
\newcommand{\CCSecSizeAWald}{--}
\newcommand{\CCSecSizeBNOne}{1}
\newcommand{\CCSecSizeBNOneCI}{[0, 3]}
\newcommand{\CCSecSizeBNFive}{2}
\newcommand{\CCSecSizeBNFiveCI}{[1, 4]}
\newcommand{\CCSecPowAMin}{49}
\newcommand{\CCSecPowBMin}{94}
\newcommand{\CCSecPowBMax}{98}
\newcommand{\CCSecPowCMin}{100}
\newcommand{\CCSecPowCMax}{100}
\newcommand{\CCSecPowDMin}{100}
\newcommand{\CCSecPowDMax}{100}
\newcommand{\CCSecInvObs}{0.76}
\newcommand{\CCEqUSLamMin}{0.32}
\newcommand{\CCEqUSLamMax}{1.17}
\newcommand{\CCEqUSRho}{0.676}
\newcommand{\CCEqUSSigMin}{0.109}
\newcommand{\CCEqUSResErr}{0.9}
\newcommand{\CCEqUSSimErr}{0.8}
\newcommand{\CCEqUSSimErrC}{2.4}
\newcommand{\CCEqUSSizeANOne}{2}
\newcommand{\CCEqUSSizeANOneCI}{[1, 4]}
\newcommand{\CCEqUSSizeANFive}{0}
\newcommand{\CCEqUSSizeANFiveCI}{[0, 2]}
\newcommand{\CCEqUSSizeAWald}{4}
\newcommand{\CCEqUSSizeBNOneCI}{[15, 24]}
\newcommand{\CCEqUSSizeBNFive}{2}
\newcommand{\CCEqUSSizeBNFiveCI}{[1, 4]}
\newcommand{\CCEqUSPowAMax}{39}
\newcommand{\CCEqUSPowBMin}{16}
\newcommand{\CCEqUSPowBMax}{50}
\newcommand{\CCEqUSPowCMax}{88}
\newcommand{\CCEqUSPowDMin}{99}
\newcommand{\CCEqUSPowDMax}{100}
\newcommand{\CCEqUSInvObs}{0.15}
\newcommand{\CCEqIntLamMin}{0.20}
\newcommand{\CCEqIntLamMax}{1.16}
\newcommand{\CCEqIntRho}{0.796}
\newcommand{\CCEqIntSigMin}{0.031}
\newcommand{\CCEqIntResErr}{2.0}
\newcommand{\CCEqIntSimErr}{3.2}
\newcommand{\CCEqIntSimErrC}{1.9}
\newcommand{\CCEqIntSizeANOne}{2}
\newcommand{\CCEqIntSizeANOneCI}{[1, 5]}
\newcommand{\CCEqIntSizeANFive}{3}
\newcommand{\CCEqIntSizeANFiveCI}{[1, 5]}
\newcommand{\CCEqIntSizeAWald}{3}
\newcommand{\CCEqIntSizeBNOneCI}{[1, 5]}
\newcommand{\CCEqIntSizeBNFive}{3}
\newcommand{\CCEqIntSizeBNFiveCI}{[1, 5]}
\newcommand{\CCEqIntPowAMin}{16}
\newcommand{\CCEqIntPowAMax}{32}
\newcommand{\CCEqIntPowBMin}{47}
\newcommand{\CCEqIntPowBMax}{70}
\newcommand{\CCEqIntPowCMin}{86}
\newcommand{\CCEqIntPowCMax}{98}
\newcommand{\CCEqIntPowDMin}{100}
\newcommand{\CCEqIntPowDMax}{100}
\newcommand{\CCEqIntInvObs}{0.92}
\newcommand{\CCFILamMin}{0.13}
\newcommand{\CCFILamMax}{1.03}
\newcommand{\CCFIRho}{0.873}
\newcommand{\CCFISigMin}{0.137}
\newcommand{\CCFIResErr}{7.7}
\newcommand{\CCFISimErr}{8.7}
\newcommand{\CCFISimErrC}{1.9}
\newcommand{\CCFISizeANOne}{0}
\newcommand{\CCFISizeANOneCI}{[0, 2]}
\newcommand{\CCFISizeANFive}{2}
\newcommand{\CCFISizeANFiveCI}{[1, 5]}
\newcommand{\CCFISizeAWald}{0}
\newcommand{\CCFISizeBNOne}{1}
\newcommand{\CCFISizeBNOneCI}{[1, 3]}
\newcommand{\CCFISizeBNFive}{5}
\newcommand{\CCFISizeBNFiveCI}{[3, 8]}
\newcommand{\CCFIPowAMin}{24}
\newcommand{\CCFIPowAMax}{43}
\newcommand{\CCFIPowBMin}{37}
\newcommand{\CCFIPowBMax}{81}
\newcommand{\CCFIPowCMin}{88}
\newcommand{\CCFIPowCMax}{100}
\newcommand{\CCFIPowDMin}{100}
\newcommand{\CCFIPowDMax}{100}
\newcommand{\CCFIInvObs}{1.03}
\newcommand{\CCAltLamMin}{0.73}
\newcommand{\CCAltLamMax}{1.15}
\newcommand{\CCAltRho}{0.274}
\newcommand{\CCAltSigMin}{0.407}
\newcommand{\CCAltResErr}{1.5}
\newcommand{\CCAltSimErr}{4.7}
\newcommand{\CCAltSimErrC}{2.3}
\newcommand{\CCAltSizeANOne}{4}
\newcommand{\CCAltSizeANOneCI}{[2, 6]}
\newcommand{\CCAltSizeANFive}{3}
\newcommand{\CCAltSizeANFiveCI}{[2, 6]}
\newcommand{\CCAltSizeAWald}{9}
\newcommand{\CCAltSizeBNOne}{3}
\newcommand{\CCAltSizeBNOneCI}{[1, 5]}
\newcommand{\CCAltSizeBNFive}{3}
\newcommand{\CCAltSizeBNFiveCI}{[2, 6]}
\newcommand{\CCAltPowAMin}{37}
\newcommand{\CCAltPowAMax}{48}
\newcommand{\CCAltPowBMin}{81}
\newcommand{\CCAltPowBMax}{92}
\newcommand{\CCAltPowCMin}{100}
\newcommand{\CCAltPowCMax}{100}
\newcommand{\CCAltPowDMin}{100}
\newcommand{\CCAltPowDMax}{100}
\newcommand{\CCAltInvObs}{0.60}
\newcommand{\CCFXLamMin}{0.81}
\newcommand{\CCFXLamMax}{1.13}
\newcommand{\CCFXRho}{0.185}
\newcommand{\CCFXSigMin}{0.171}
\newcommand{\CCFXResErr}{0.9}
\newcommand{\CCFXSimErr}{10.1}
\newcommand{\CCFXSimErrC}{9.1}
\newcommand{\CCFXSizeANOne}{1}
\newcommand{\CCFXSizeANOneCI}{[0, 5]}
\newcommand{\CCFXSizeANFive}{1}
\newcommand{\CCFXSizeANFiveCI}{[0, 5]}
\newcommand{\CCFXSizeAWald}{--}
\newcommand{\CCFXSizeBNOneCI}{[2, 11]}
\newcommand{\CCFXSizeBNFive}{0}
\newcommand{\CCFXSizeBNFiveCI}{[0, 4]}
\newcommand{\CCFXPowAMin}{42}
\newcommand{\CCFXPowAMax}{57}
\newcommand{\CCFXPowBMin}{100}
\newcommand{\CCFXPowBMax}{100}
\newcommand{\CCFXPowCMin}{100}
\newcommand{\CCFXPowCMax}{100}
\newcommand{\CCFXPowDMin}{100}
\newcommand{\CCFXPowDMax}{100}
\newcommand{\CCFXInvObs}{0.26}
\newcommand{\PCDraws}{20}
\newcommand{\SCPhiMax}{0.995}
\newcommand{\SCAMin}{0.01}
\newcommand{\BLBlock}{20}
\newcommand{\WBNZeroGBRej}{5}
\newcommand{\WBNZeroGBCI}{[3, 8]}
\newcommand{\WBNZeroHBCI}{[3, 8]}
\newcommand{\WBNHalfGBRej}{3}
\newcommand{\WBNHalfGBCI}{[2, 6]}
\newcommand{\WBNHalfHBCI}{[2, 6]}
\newcommand{\WBNHighHBRej}{1}
\newcommand{\WBNHighHBCI}{[1, 3]}
\newcommand{\WBSFiveBRej}{45}
\newcommand{\WBSFiveBCI}{[39, 51]}
\newcommand{\WBSNineteenBCI}{[96, 99]}
\newcommand{\WBNZeroHCRej}{2}
\newcommand{\WBNZeroHCCI}{[0, 9]}
\newcommand{\WBNHalfHCRej}{3}
\newcommand{\WBNHalfHCCI}{[1, 11]}
\newcommand{\WBSNineteenCRej}{100}
\newcommand{\WBSNineteenCCI}{[91, 100]}
\newcommand{\BLNHalfHBRej}{0}
\newcommand{\BLNHalfHBCI}{[0, 1]}
\newcommand{\BLSNineteenBRej}{4}
\newcommand{\BLSNineteenBCI}{[2, 7]}

\title{Apparent predictability and hidden dynamics of imperfectly observed valuation gaps}
\author{Alejandro Rodr\'iguez Dom\'inguez\thanks{Department of Quantitative Research, Miralta Finance Bank S.A., Madrid, Spain.}
\and Miquel Noguer i Alonso\thanks{Artificial Intelligence Finance Institute (AIFI).}}
\date{\today}

\begin{document}
\maketitle

\begin{abstract}
The predictability of a valuation gap is usually read as the speed at which the gap is corrected. We show that the reading fails when the gap is observed imperfectly, because the components that make a measured gap more predictable also conceal the dynamics of the persistent gap. A vector of gaps is treated as a stationary Langevin system. Its predictable energy separates into a part that stationarity requires, a part due to the dispersion of correction speeds, a part due to irreversible circulation between gaps, which for diffusions is carried by the probability current, and a residual. Additive transient components leave the antisymmetric lagged covariance unchanged. They raise the apparent correction speed and the predictable fraction, and they contract the normalized circulation with the square of the signal share when the noise is proportional to the latent covariance. Circulation sampled at a finite interval vanishes at multiples of half the rotation period. The profile of autocorrelations across horizons separates persistent from transient components where one lag cannot. Simulations of controlled systems delimit what realistic samples recover. In the daily premiums of exchange traded funds to net asset value, transient components account for nearly all of the daily variation, and the persistent gap corrects far more slowly than the measured gap suggests. The horizon profile follows the state space description out of sample, creations and redemptions respond to the persistent component only, and the transient component of international funds follows the asynchrony of net asset values. Observed circulation is small among funds and among currency parity deviations, and latent circulation is not determined.
\end{abstract}

\section{Introduction}\label{sec:intro}

The gap between the price of an asset and a valuation benchmark is the object through which empirical finance judges how well prices are corrected, and its predictability is routinely read as the speed of arbitrage. A gap whose changes are strongly predictable is taken to close quickly, and a gap that drifts without predictable structure is taken to persist \citep{Summers1986,PoterbaSummers1988,GatevGoetzmannRouwenhorst2006}. This paper shows that the reading can be wrong by an order of magnitude, and it explains why. Two facts are responsible. Stationarity alone makes the changes of any gap predictable, because a stationary gap must on average move back toward its mean, so part of the measured predictability says nothing about the mechanism at work \citep{Hamilton1994}. More importantly, the gap is rarely observed as it is. Prices and benchmarks are recorded at different instants, benchmarks rest on stale or indicative quotes, and closing values are rounded. What is measured is a persistent gap plus transient components that carry no information about its correction \citep{Roll1984,Hasbrouck1993,MadhavanSobczyk2016}.

\begin{figure}[t]
 \centering
 \includegraphics[width=.92\linewidth]{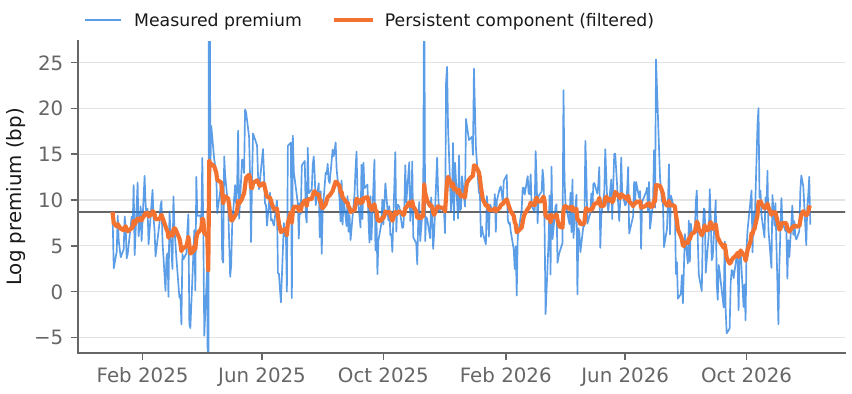}
 \caption{Measured premium and persistent component of one fund. Daily logarithmic premium to net asset value of the \OFGroup\ fund \OFTicker\ and the persistent component extracted from it by the Kalman filter of the state space model of Section~\ref{sec:statespace}, which uses the observations up to each date. The fund is the one closest to the medians of latent speed and signal share among the funds in which a transient component is detected (Section~\ref{sec:etf}). The horizontal line is the sample mean. The vertical range covers the central 99\% of the observations, and \OFClipped\ observations lie outside it.}\label{fig:opening}
\end{figure}

Figure~\ref{fig:opening} shows the consequence for one fund. The measured premium changes size from one day to the next and returns to its mean almost at once, and a reader of its first autocorrelation would conclude that a displacement is gone within a day. The persistent component extracted from the same series moves over weeks. This paper is about the distance between the two descriptions, where it comes from, how it can be measured and what it hides.

Our argument is that observed predictability can rise while the identifiability of the underlying dynamics falls. A transient component moves the dependence of the measured gap at one lag toward that of white noise. The predictable fraction of its changes then approaches one half, a level that is mechanical and unrelated to the speed at which the persistent part is corrected. The same component weakens every directional relation between several gaps as it appears in normalized statistics, because it leaves the antisymmetric part of their lagged covariance untouched while it inflates the variances by which that part is scaled. Statistical predictability is the share of the variance of the changes that a forecast removes. Dynamic identifiability is the possibility of recovering the speed of the persistent correction and the directional coupling between gaps. The two are distinct properties of a measured system, and the first can be large precisely where the second is poor.

We develop the argument in a framework taken from statistical physics. A vector of valuation gaps is a stationary system driven by a restoring drift and by noise, as in the overdamped Langevin equation \citep{UhlenbeckOrnstein1930,Risken1989}, and no functional form is imposed on the drift. The predictable energy of such a system, measured in the metric of its covariance, separates into four parts. A symmetric part is required by stationarity. A second part arises from the dispersion of correction speeds across directions. An antisymmetric part measures directional dependence between gaps, and a residual collects nonlinear correction and information beyond the current gaps. For diffusions the antisymmetric part is the sampled counterpart of the irreversible circulation of fluctuations \citep{TomitaTomita1974}, which bounds the energy of the probability current from below.

Three results describe how imperfect observation transforms this decomposition. The first concerns the sampling interval. Circulation measured at a finite interval depends on that interval and disappears when the interval is commensurate with the period of rotation, a form of the aliasing that affects the identification of continuous time models from discrete data \citep{Phillips1973,HansenSargent1983}. The second concerns noise. Additive transient components leave the antisymmetric lagged covariance unchanged and contract its normalized size, which falls with the square of the signal share when the noise is proportional to the latent covariance, while the predictable fraction moves toward one half. The third concerns the horizon. The transient component shifts the whole profile of dependence across horizons by a single affine map. The variation of that profile with the horizon therefore identifies the persistent dynamics that one lag cannot reveal, and a first order description fitted at one lag understates the persistence of a displacement at every longer horizon.

The results are confronted with controlled systems and with data. Simulations of systems with known mechanisms establish which quantities samples of realistic length allow one to recover and which they do not. The mechanisms include regimes in the level of the gap, two persistent components, autocorrelated noise and heavy tailed innovations with clustered volatility. The empirical analysis uses two markets in which the gap is observed without a valuation model. The first is the daily premiums of exchange traded funds (ETFs) to their net asset values. The second is the deviations from triangular parity among the closing midpoints of currency rates, in which discrepancies are likely to be short lived. A positive control adds noise of known variance to the observed gaps of both markets.

The design asks more of the decomposition than a good fit. It asks whether the decomposition is supported by observations that do not enter it. These are the creations and redemptions of fund shares that arbitrageurs undertake when a premium is worth correcting, the asynchrony between the closing price and the net asset value of funds that hold foreign securities, and the characteristics of the funds. It also calibrates the test for a transient component under heavy tails, clustered volatility and dependence across funds, and it confronts the state space description with descriptions in which the mean of the premium drifts or shifts. Forecasts are compared with competitive benchmarks at several horizons out of sample. Circulation is tested directly and bounded from above by test inversion. The last experiment examines what the distinction between apparent and latent correction implies for the persistence of large displacements.

The evidence supports the argument. Nearly all of the daily variation of the premiums is transient, and the persistent component corrects far more slowly than the measured gap suggests. The profile of dependence across horizons follows the state space description out of sample. Creations and redemptions respond to the persistent component and not to the transient one, and the transient component of funds that hold foreign securities moves with the return of the domestic market on the same day. Circulation is small in the observed gaps of both markets, whereas its latent size is not determined by these data. That is the outcome the theory leads one to expect for systems observed with a large transient component.

The scope of these statements is limited in three ways. The results concern the dispersion of a gap around its mean and are silent about a constant valuation bias. They describe second moments and linear predictors unless stated otherwise. They make no claim about the profitability of trading on a gap, whose costs and risks lie outside the analysis. Section~\ref{sec:literature} reviews the related literature, Section~\ref{sec:theory} presents the theoretical framework, Section~\ref{sec:design} describes the data and the experimental design, Section~\ref{sec:results} reports the numerical results, and Section~\ref{sec:conclusion} discusses them and concludes.

\section{Related literature}\label{sec:literature}

The relation between the predictability of prices and their correctness has been examined since the variance bounds of \citet{Shiller1981} and \citet{LeRoyPorter1981}. The interpretation of those bounds proved to depend strongly on the stationarity assumed for the underlying series \citep{MarshMerton1986,Kleidon1986}. Slowly decaying deviations from fundamental value were then shown to be almost invisible in the autocorrelations of returns over short horizons \citep{Summers1986,FamaFrench1988,PoterbaSummers1988}. The interpretation of predictability remains open. A conditional mean may represent compensation for risk, a temporary distortion or a misspecified benchmark \citep{Cochrane2011}, and relations found in sample often fail out of sample \citep{WelchGoyal2008,CampbellThompson2008}. Restrictions on predictability that follow from equilibrium have mostly been upper bounds, derived from the volatility of the stochastic discount factor \citep{HansenJagannathan1991,Ross2005,HuangZhou2017}. The restrictions studied here are lower bounds that follow from stationarity and involve no pricing kernel.

The correction of stationary deviations has been studied from three sides. The literature on limited arbitrage relates the speed of convergence to the capital and the funding of arbitrageurs \citep{ShleiferVishny1997,Duffie2010}. The econometrics of error correction supplies the statistical description \citep{EngleGranger1987}. Relative value trading commonly models the deviation as an Ornstein--Uhlenbeck process \citep{GatevGoetzmannRouwenhorst2006,AvellanedaLee2010}. Directional dependence between assets at one lag, which is the empirical counterpart of the antisymmetric part of the decomposition used below, was documented as the lead and lag relation among portfolios of different size \citep{LoMacKinlay1990}.

The separation of a persistent signal from transient components has a long history in time series analysis and in market microstructure. The sum of a first order autoregression and white noise has the second moments of an autoregressive moving average process of first order \citep{GrangerMorris1976}. Measurement error biases autoregressive estimates toward zero and calls for estimators that account for it \citep{StaudenmayerBuonaccorsi2005}. In samples of the size common in applications, an autoregression with a white noise term recovers the autoregressive parameter better than an unrestricted autoregressive moving average model \citep{SchuurmanHoutveenHamaker2015}. The estimation of such components rests on state space models and the Kalman filter \citep{Harvey1989,Hamilton1994,DurbinKoopman2012}. In market microstructure the same idea underlies the implicit spread of \citet{Roll1984}, the decomposition of prices into an efficient component and a pricing error \citep{Hasbrouck1991,Hasbrouck1993} and the treatment of microstructure noise in the estimation of volatility \citep{ZhangMyklandAitSahalia2005,HansenLunde2006}.

A related difficulty arises from the sampling interval. A continuous time model may not be identified from observations at discrete intervals when its dynamics oscillate, a phenomenon known as aliasing \citep{Phillips1973,HansenSargent1983}. These strands treat persistence and noise one series at a time, or they treat the identification of continuous time parameters in general. They do not address how imperfect observation affects the directional part of the joint dynamics of several gaps. That question has been studied in statistical physics. The stationary state of a system out of equilibrium carries a probability current, and the drift separates into a reversible part determined by the stationary density and an irreversible part carried by the current \citep{ZiaSchmittmann2007,Seifert2012}. For linear systems the current is characterized by the antisymmetric matrix known as the irreversible circulation of fluctuations \citep{TomitaTomita1974,Qian2001,Weiss2003}, and the nonequilibrium stationary states of Ornstein--Uhlenbeck processes have been characterized in detail through the antisymmetric part of their Onsager matrix \citep{GodrecheLuck2019}. The rate at which sample paths enclose area in the plane of two coordinates measures the same antisymmetry \citep{GhantaNeuTeitsworth2017}, and its use as a test statistic for nonequilibrium dynamics has been reviewed by \citet{Strang2024}.

The detection of broken detailed balance from observed trajectories has become a standard diagnostic in biological systems \citep{BattleEtAl2016,GnesottoEtAl2018}, and it is there that the effect of imperfect observation has received most attention. Coarse graining of states can only reduce the measured entropy production \citep{Esposito2012}. Irreversibility can be inferred when hidden states leave no observable current \citep{MartinezEtAl2019}, and partially observed Langevin dynamics require dedicated estimators \citep{GhosalBisker2022}. The measured irreversibility also depends on the resolution in time at which the system is observed, a dependence that has been used to locate the time scales of dissipation \citep{CisnerosFakhriHorowitz2023,TanEtAl2021,YuHarunari2024}. \citet{DieballGodec2024} discuss why the assumptions on the underlying dynamics and on the coarse graining determine what conclusions such measurements support. In the inference of stochastic dynamical models from trajectories, measurement noise biases the estimated drift, whereas antisymmetric coefficients estimated from lagged products are robust to additive noise \citep{FrishmanRonceray2020,Ronceray2024}. This paper transfers these questions to valuation gaps observed at a daily frequency. The relevant imperfections there are additive transient components and a fixed sampling interval, and their consequences for second moments and linear predictability are stated in closed form.

Within econophysics \citep{MantegnaStanley2000,BouchaudEtAl2018}, the coexistence of strongly persistent order flow with nearly unpredictable price changes has been explained through the decay of market impact \citep{LilloFarmer2004,BouchaudGefenPottersWyart2004,BouchaudFarmerLillo2009}. That line of work concerns prices in trade time and requires data on order flow, whereas the present paper concerns the gap between a price and a benchmark at a daily frequency. The premiums of ETFs to net asset value have been studied as a measure of the efficiency of the creation and redemption mechanism. They are small and short lived for funds that hold domestic equities, and larger and more persistent for funds whose holdings trade at other hours or in less liquid markets \citep{EngleSarkar2006,Petajisto2017}. Arbitrage activity transmits liquidity shocks to the underlying securities \citep{BenDavidFranzoniMoussawi2018}, and flows of creations and redemptions respond to premiums and predict returns \citep{BrownDaviesRinggenberg2021}. \citet{MadhavanSobczyk2016} decompose the premium with a state space model into a component due to stale valuation of the portfolio and a component due to transitory price pressure. Deviations from triangular parity in the currency market provide a second setting in which the gap is defined by an identity. Studies based on quotes at high frequency find that deviations beyond transaction costs are rare and disappear within seconds \citep{AibaEtAl2002,AkramRimeSarno2008,FennEtAl2009,FoucaultKozhanTham2017}.

The empirical part relies on established econometric tools. Nested forecasts are compared with the statistic of \citet{ClarkWest2007} and non nested ones with loss differentials in the spirit of \citet{DieboldMariano1995}, with the long run variance of \citet{NeweyWest1987}. The hypothesis that a variance component vanishes places the parameter on the boundary of its space, where the likelihood ratio statistic does not have its usual chi squared limit \citep{Chernoff1954,SelfLiang1987,Andrews2001}. This motivates resampling under the null hypothesis. Dependence in time is handled with block resampling \citep{Kunsch1989,PolitisRomano1994}, and conditional heteroskedasticity with a recursive design wild bootstrap \citep{GoncalvesKilian2004}. Dependence between series tested simultaneously is handled with control of the false discovery rate under arbitrary dependence \citep{BenjaminiYekutieli2001}. Stationarity is assessed with tests whose null hypotheses are a unit root \citep{DickeyFuller1979} and stationarity around a level \citep{KPSS1992}.

\section{Theoretical framework}\label{sec:theory}

This section proceeds in six steps. It states the predictability that stationarity requires, decomposes the predictable energy of several gaps, and relates the antisymmetric part of that energy to the probability current and to the sampling interval. It then derives how transient components change what is measured for one gap, for several gaps and across observation horizons. All statements concern a gap observed at a fixed interval, which is taken as the unit of time except in Section~\ref{sec:current}. Table~\ref{tab:notation} collects the notation, and the proofs are gathered in Appendix~\ref{app:proofs}.

\begin{table}[t]
\caption{Notation of the theoretical framework. The upper block refers to one gap, the middle block to a vector of $d$ gaps and the lower block to imperfect observation.}\label{tab:notation}
\footnotesize
\begin{tabular*}{\tblwidth}{@{\extracolsep{\fill}}lll@{}}
\toprule
Symbol & Definition & Meaning \\
\midrule
$V$, $Q$ & $\Var(x_t)$, $\E[(x_{t+1}-x_t)^2]$ & Variance of the gap and mean squared change \\
$P$, $R^2_\Delta$ & $\E[\mu_t^2]$, $P/Q$ & Energy of the drift and predictable fraction of the changes \\
$\kappa$ & $Q/(2V)=1-\rho(1)$ & Correction speed at one lag \\
$s^2$ & $P-\kappa^2V$ & Predictable energy beyond the linear forecast \\
\midrule
$\mV$, $\mQ$, $\mP$ & Matrix counterparts of $V$, $Q$, $P$ & Second moments of the vector of gaps \\
$\mC$, $\mA$ & $\E[\Delta X_{t+1}X_t^\top]$, $\tfrac12(\mC-\mC^\top)$ & Lagged cross moment and its antisymmetric part \\
$\mK$, $\tA$ & $\tfrac12\mV^{-1/2}\mQ\mV^{-1/2}$, $\mV^{-1/2}\mA\mV^{-1/2}$ & Whitened symmetric and antisymmetric parts \\
$\bar\kappa$, $v_\lambda$ & Mean and variance of the eigenvalues of $\mK$ & Mean speed and dispersion of speeds \\
$E_A$, $S$ & $\|\tA\|_F^2$, $E_A/[d(\bar\kappa^2+v_\lambda)+E_A]$ & Antisymmetric energy and circulation share \\
$\mB$ & $\E[uX^\top]$ & Irreversible circulation of a diffusion \\
\midrule
$a$ & $V/(V+\sigma_n^2)$ & Signal share of the variance of the measured gap \\
$\kappa_y$ & $a\kappa+1-a$ & Apparent correction speed \\
$\kappa_z(h)$ & $1-\rho_z(h)$ & Dependence of a series $z$ at horizon $h$ \\
\bottomrule
\end{tabular*}
\end{table}

\subsection{Stationarity alone makes a gap predictable}\label{sec:setting}

Let the logarithm of a price be written as $p_t=p_t^\star+x_t$, where $p_t^\star$ is the logarithm of an observable benchmark and $x_t$ is the gap, and let $\F_t$ denote the information available at time $t$. We assume that $x_t$ is adapted to $\F_t$, square integrable and covariance stationary, with mean $m$ and variance $V>0$, and we write its evolution as
\begin{equation}
 x_{t+1}=x_t+\mu_t+e_{t+1},\qquad \mu_t=\E[x_{t+1}\mid\F_t]-x_t,
 \label{eq:langevin}
\end{equation}
a Langevin equation in discrete time. The predictable change $\mu_t$ plays the role of the drift and the innovation $e_{t+1}$ that of the noise, and no functional form is imposed on the drift. Three second moments describe the size of these terms,
\[
 P=\E[\mu_t^2],\qquad \omega^2=\E[e_{t+1}^2],\qquad Q=\E[(x_{t+1}-x_t)^2]=P+\omega^2>0 .
\]
The predictable fraction of the changes of the gap is $R^2_\Delta=P/Q$, and the quantity
\begin{equation}
 \kappa=1-\frac{\Cov(x_{t+1},x_t)}{V}=\frac{Q}{2V},\qquad 0<\kappa\leq2,
 \label{eq:kappa}
\end{equation}
measures the dependence of the gap at one lag.

The quantity $\kappa$ must be read with care. It equals the rate at which a displacement decays in one period only when the gap is a first order autoregression. In general it is a property of the first autocorrelation and not of the speed at which a displacement decays over several periods, a distinction that becomes central in Section~\ref{sec:horizons}. We nevertheless call $\kappa$ the correction speed at one lag, or the apparent correction speed when the gap is measured with transient components.

Stationarity ties the drift to the displacement. Since $x_t-m$ is known at time $t$, the covariance between the two is $\E[(x_t-m)\mu_t]=\Cov(x_{t+1},x_t)-V=-\kappa V$, and the projection of the drift on the gap reads
\begin{equation}
 \mu_t=-\kappa\,(x_t-m)+g_t,\qquad \E[(x_t-m)\,g_t]=0,\qquad s^2=\E[g_t^2].
 \label{eq:projection}
\end{equation}
The drift is therefore negatively correlated with the displacement, which is the sense in which the gap is corrected on average. Stationarity does not require the drift to point toward the mean in every state, since the residual $g_t$ may dominate the linear term in some regions of the state space.

\begin{proposition}[Required predictability]\label{prop:scalar}
Under these assumptions
\begin{equation}
 R^2_\Delta=\frac{\kappa}{2}+\frac{s^2}{Q}\;\geq\;\frac{\kappa}{2} ,
 \label{eq:required}
\end{equation}
with equality if and only if $\mu_t=-\kappa(x_t-m)$ almost surely. Relative to the forecast of no change, the best linear predictor of $x_{t+1}-x_t$ based on $x_t$ has a population $R^2$ equal to $\kappa/2$.
\end{proposition}

The proposition expresses for the drift of a Langevin equation a standard result, the population $R^2$ of the regression of the change of a stationary series on its lagged level \citep{Hamilton1994}. Its content is that the quantity $\kappa/2$ is common to every mechanism that keeps the gap stationary. A gap that is white noise around its mean has $\kappa=1$ and yields one half. Such predictability is therefore no evidence that a deviation is corrected by a particular mechanism or that it could be exploited. Only the excess $s^2/Q$ is informative about nonlinear correction or about information beyond the current gap. A constant bias $m$ of any size has no consequence for these statements, since $\E[x_t^2]=V+m^2$. Stationarity enters them only through the equality of the variances at $t$ and $t+1$, and Appendix~\ref{app:proofs} gives the form that the bound takes when the variance changes over time.

\subsection{Several gaps add dispersion of speeds and circulation}\label{sec:several}

Autocorrelations computed gap by gap omit the dependence that may exist between different gaps at one lag. Let $X_t\in\mathbb{R}^d$ be a centered and covariance stationary vector of gaps adapted to $\F_t$, with change $\Delta X_{t+1}=X_{t+1}-X_t$ and drift $m_t=\E[\Delta X_{t+1}\mid\F_t]$. Its second moments are the matrices
\[
 \mV=\E[X_tX_t^\top]\succ0,\qquad \mQ=\E[\Delta X_{t+1}\Delta X_{t+1}^\top],\qquad \mP=\E[m_tm_t^\top],\qquad \mC=\E[\Delta X_{t+1}X_t^\top] ,
\]
which generalize the variance, the mean squared change and the energy of the drift of one gap, together with the cross moment $\mC$ between the change and the level. Expanding $\E[X_{t+1}X_{t+1}^\top]=\mV$ gives the identity
\begin{equation}
 \mC+\mC^\top=-\mQ ,\qquad\text{so that}\qquad \mC=-\tfrac12\mQ+\mA,\quad \mA=\tfrac12(\mC-\mC^\top) ,
 \label{eq:matrix-virial}
\end{equation}
which is the counterpart at a finite time step of the relation $\E[Xf^\top]+\E[fX^\top]=-2\mD$ between the position and the force of an overdamped Langevin system with noise intensity $\mD$ \citep{Risken1989}. The symmetric part of $\mC$ is thus fixed by stationarity, whereas its antisymmetric part $\mA$ is free. It is convenient to measure both in units of the covariance, through the whitened matrices
\[
 \mK=\tfrac12\mV^{-1/2}\mQ\mV^{-1/2},\qquad \tA=\mV^{-1/2}\mA\mV^{-1/2},\qquad E_A=\|\tA\|_F^2 ,
\]
where $\|\cdot\|_F$ is the Frobenius norm. The eigenvalues $\lambda_1,\dots,\lambda_d$ of $\mK$ are the correction speeds at one lag of $d$ uncorrelated combinations of the gaps, and $E_A$ is the antisymmetric energy.

\begin{theorem}[Matrix restriction and energy decomposition]\label{thm:matrix}
Under these assumptions, and with $h_t=m_t-\mC\mV^{-1}X_t$,
\begin{equation}
 \tr(\mV^{-1}\mP)=\underbrace{\|\mK\|_F^2}_{\text{required by stationarity}}+\underbrace{\|\tA\|_F^2}_{\text{circulation}}+\underbrace{\E\bigl\|\mV^{-1/2}h_t\bigr\|^2}_{\text{residual}} .
 \label{eq:energy}
\end{equation}
In matrix form $\mP\succeq\mC\mV^{-1}\mC^\top$, with equality if and only if $h_t=0$ almost surely.
\end{theorem}

The three terms of \eqref{eq:energy} are the symmetric correction required by stationarity, the directional dependence between gaps at one lag and the residual predictable component, which includes dependence on earlier states and nonlinearity. Each term is invariant under an invertible linear change of coordinates, because the whitened variables then differ by an orthogonal transformation. The matrix $\mA$ is the antisymmetric part of the cross covariance at one lag, which corresponds to the lead and lag asymmetry of \citet{LoMacKinlay1990}. It vanishes for a time reversible process. It may also vanish for an irreversible one, so that it is not a general test of reversibility. Dividing \eqref{eq:energy} by the total squared change expresses the same decomposition as a fraction.

\begin{corollary}[Predictable fraction of several gaps]\label{cor:fraction}
Let $\bar\kappa>0$ and $v_\lambda$ be the mean and the variance of the eigenvalues $\lambda_1,\dots,\lambda_d$ of $\mK$. Then
\begin{equation}
 \frac{\tr(\mV^{-1}\mP)}{\tr(\mV^{-1}\mQ)}
 =\underbrace{\frac{\bar\kappa}{2}}_{\text{stationarity}}+\underbrace{\frac{v_\lambda}{2\bar\kappa}}_{\text{dispersion}}
 +\underbrace{\frac{E_A}{2d\,\bar\kappa}}_{\text{circulation}}
 +\underbrace{\frac{\E\|\mV^{-1/2}h_t\|^2}{2d\,\bar\kappa}}_{\text{residual}} .
 \label{eq:fraction}
\end{equation}
\end{corollary}

The left side of \eqref{eq:fraction} is the predictable fraction of the changes of the gaps in the metric of their covariance. The first three terms on the right form the fraction attainable by the best linear predictor based on the current gaps, which we call the linear predictable fraction. Their numerator $d(\bar\kappa^2+v_\lambda)+E_A$ is the linear predictable energy, and the part of it that circulation contributes is the circulation share
\begin{equation}
 S=\frac{E_A}{d(\bar\kappa^2+v_\lambda)+E_A} .
 \label{eq:share}
\end{equation}

Dispersion of speeds raises predictability on its own. Because the term $v_\lambda/(2\bar\kappa)$ is nonnegative, gaps whose speeds differ across directions have a larger predictable fraction than the value implied by their mean speed. The directions that correct faster contribute both more predictable energy and more squared change. The comparison is with the benchmark of the mean speed and not with the most predictable direction, whose own fraction may be larger still. Two independent gaps with speeds $0.05$ and $1$, for instance, have no circulation and a mean speed of $0.525$. Their predictable fraction is $(0.05^2+1)/(2\times1.05)\approx0.48$ instead of the value $0.26$ implied by the mean speed, and the whole difference is due to the dispersion term.

The contribution of circulation is bounded, because the joint covariance matrix of $X_t$ and $X_{t+1}$ must be positive semidefinite. Appendix~\ref{app:proofs} shows that this requires
\begin{equation}
 E_A\leq\sum_{i=1}^d\lambda_i(2-\lambda_i) ,
 \label{eq:bound}
\end{equation}
so that the first three terms of \eqref{eq:fraction} sum to at most one. The bound is attained by two gaps with equal speeds $\kappa$ whose whitened coordinates are coupled by a rotation of intensity $[\kappa(2-\kappa)]^{1/2}$. For $d=1$ the antisymmetric term vanishes and \eqref{eq:fraction} reduces to Proposition~\ref{prop:scalar}.

\subsection{Circulation is a probability current that sampling can hide}\label{sec:current}

For diffusions the antisymmetric term has a physical meaning. Consider a stationary diffusion
\[
 \dd X=f(X)\,\dd t+\sqrt{2\mD}\,\dd W ,
\]
with a constant symmetric matrix $\mD\succ0$, a centered invariant density $\rho$ with covariance $\mV\succ0$, and sufficient integrability and decay for the integrations by parts used in the proofs. The drift of such a process separates into a reversible and an irreversible part \citep{ZiaSchmittmann2007,Seifert2012},
\[
 f=\mD\psi+u,\qquad \psi=\nabla\log\rho,\qquad \nabla\cdot(\rho u)=0 ,
\]
where $\psi$ is the score of the invariant density and $u$ is the velocity of the probability current. Two matrices summarize these fields, the Fisher information $\mJ=\E[\psi\psi^\top]$ of the invariant density and the circulation $\mB=\E[uX^\top]$.

\begin{theorem}[Current energy]\label{thm:current}
The matrix $\mB$ is antisymmetric, and with $r_\psi=\psi+\mV^{-1}X$ and $r_u=u-\mB\mV^{-1}X$,
\begin{equation}
 \E\bigl[f^\top\mD^{-1}f\bigr]=\underbrace{\tr(\mD\mV^{-1})}_{\text{covariance}}+\underbrace{\tr\bigl(\mD^{-1}\mB\mV^{-1}\mB^\top\bigr)}_{\text{linear circulation}}+\underbrace{\E\bigl[r_\psi^\top\mD\,r_\psi\bigr]}_{\text{non Gaussian density}}+\underbrace{\E\bigl[r_u^\top\mD^{-1}r_u\bigr]}_{\text{nonlinear current}} .
 \label{eq:current}
\end{equation}
In particular $\E[f^\top\mD^{-1}f]\geq\tr(\mD\mV^{-1})+\tr(\mD^{-1}\mB\mV^{-1}\mB^\top)$, with equality if and only if $\psi=-\mV^{-1}X$ and $u=\mB\mV^{-1}X$ almost surely. For every $\mV,\mD\succ0$ and antisymmetric $\mB$, the Ornstein--Uhlenbeck drift $f(x)=(-\mD+\mB)\mV^{-1}x$ has invariant covariance $\mV$ and attains the bound.
\end{theorem}

The identity \eqref{eq:current} separates the energy of the drift into four parts. They are the part fixed by the covariance, the part carried by the linear circulation $\mB$, the departure of the stationary density from a Gaussian with the same covariance and the departure of the current from a linear field. In stochastic thermodynamics $\E[u^\top\mD^{-1}u]$ is the rate of entropy production for variables that are even under time reversal \citep{Seifert2012}, and for the linear process $\mB=\tfrac12(\mF\mV-\mV\mF^\top)$ is the irreversible circulation of fluctuations of \citet{TomitaTomita1974}. The last term of \eqref{eq:current} shows that a small linear circulation statistic leaves room for irreversible dynamics that are nonlinear in the state. It is the continuous time counterpart of the lower bounds on entropy production obtained when the currents used to estimate it are restricted to a class of observables \citep{OtsuboEtAl2020}. The weighted rate at which sample paths enclose area, used as a test statistic for nonequilibrium dynamics of Ornstein--Uhlenbeck processes \citep{Strang2024}, is a function of the same matrix $\mB$, which in the linear case carries the whole current.

Sampled data see the circulation through the antisymmetric lagged covariance, and what they see depends on the sampling interval. For an interval $h>0$ we write
\[
 \mGamma(h)=\E[X_{t+h}X_t^\top],\qquad \mA_h=\tfrac12\bigl[\mGamma(h)-\mGamma(h)^\top\bigr],\qquad \mQ_h=\E\bigl[(X_{t+h}-X_t)(X_{t+h}-X_t)^\top\bigr] ,
\]
with whitened counterparts $\mK_h=\tfrac12\mV^{-1/2}\mQ_h\mV^{-1/2}$ and $\tA_h=\mV^{-1/2}\mA_h\mV^{-1/2}$. In continuous time the energy of the drift has no upper bound at a fixed stationary density, whereas by \eqref{eq:bound} the normalized circulation measured at a finite interval is bounded (Appendix~\ref{app:proofs}). The next proposition reconciles the two statements.

\begin{proposition}[Circulation at a finite sampling interval]\label{prop:resolution}
(a) Under the assumptions of Theorem~\ref{thm:current}, if the drift $f$ is Lipschitz continuous, then
\[
 \lim_{h\downarrow0}\,h^{-1}\,\E\bigl[(X_{t+h}-X_t)X_t^\top\bigr]=-\mD+\mB ,
\]
so that $\mA_h=h\mB+o(h)$ and $\mK_h=h\,\mV^{-1/2}\mD\mV^{-1/2}+o(h)$.

(b) Let $d=2$, $\mD=\delta\mI$ and $f(x)=\mF x$ with $\mF=-\gamma\mI+\omega\mR$, where $\gamma,\delta>0$, $\omega\geq0$ and $\mR$ is the generator of rotations, with entries $R_{12}=-1$, $R_{21}=1$ and zero diagonal. Then $\mV=(\delta/\gamma)\mI$, $\mB=(\delta\omega/\gamma)\mR$, and
\begin{equation}
 \mK_h=\bigl(1-e^{-\gamma h}\cos\omega h\bigr)\mI,\qquad \tA_h=e^{-\gamma h}\sin(\omega h)\,\mR ,
 \label{eq:ou-sampled}
\end{equation}
so that the circulation share of the linear predictable energy at interval $h$ is
\begin{equation}
 S(h)=\frac{e^{-2\gamma h}\sin^2\omega h}{\bigl(1-e^{-\gamma h}\cos\omega h\bigr)^2+e^{-2\gamma h}\sin^2\omega h} ,
 \label{eq:ou-share}
\end{equation}
which tends to $\omega^2/(\gamma^2+\omega^2)$ as $h\downarrow0$ and vanishes if and only if $\omega h$ is a multiple of $\pi$.
\end{proposition}

Part (a) identifies $\mB$ with the limit of $\mA_h/h$. The antisymmetric lagged covariance of sampled data is therefore the discrete counterpart of the circulation of Theorem~\ref{thm:current}. Part (b) shows that the correspondence holds only at fine resolution. Circulation that completes a rotation within the sampling interval leaves no trace in the antisymmetric lagged covariance at that interval. In general the measured share falls as the interval grows, oscillates with the rotation and vanishes at multiples of half its period. This is the aliasing that prevents the identification of oscillatory continuous time models from discrete observations \citep{Phillips1973,HansenSargent1983}, and the same dependence on resolution underlies the use of temporal coarse graining to locate dissipative time scales \citep{CisnerosFakhriHorowitz2023,TanEtAl2021,YuHarunari2024}. For valuation gaps observed at a daily close the implication is direct. Directional dependence that is resolved within the day is not measurable at the daily interval, whatever its size.

\subsection{A transient component makes correction look fast}\label{sec:statespace}

Suppose that the measured gap is the sum of a persistent gap and of a component without memory,
\[
 y_t=x_t+n_t ,
\]
where $n_t$ is white noise with variance $\sigma_n^2\geq0$, uncorrelated with the gap at all leads and lags. Within the model this component may be read as measurement noise, which arises when price and benchmark are not sampled at the same instant or when the benchmark is built from indicative quotes. The results do not depend on that reading, and we use the neutral term transient component. Its size is measured by the signal share $a=V/(V+\sigma_n^2)\in(0,1]$, the fraction of the variance of the measured gap that belongs to the persistent gap.

\begin{proposition}[Apparent speed, transient share and identification]\label{prop:noise}
Let $y_t=x_t+n_t$ with signal share $a$ as above.

(a) The apparent correction speed is
\begin{equation}
 \kappa_y=a\,\kappa+(1-a) ,
 \label{eq:apparent}
\end{equation}
so that $\kappa\leq\kappa_y\leq1$ whenever $\kappa\leq1$.

(b) The white component accounts for the share $(1-a)/\kappa_y$ of the mean squared change of $y_t$.

(c) If the gap is a first order autoregression, $x_{t+1}=\phi\,x_t+\eta_{t+1}$ with $\phi=1-\kappa\in(0,1)$ and white noise $\eta_t$ uncorrelated with past gaps, then
\begin{equation}
 \rho_y(k)=a\,\phi^k\qquad\text{for }k\geq1 ,
 \label{eq:acf}
\end{equation}
and $y_t$ has the second moments of an autoregressive moving average process of first order with autoregressive coefficient $\phi$ and invertible moving average coefficient $\theta\in(-\phi,0]$, where $\theta=0$ if and only if $\sigma_n^2=0$.
\end{proposition}

A white component moves the apparent speed toward one and the predictable fraction at one lag toward one half. A fast apparent correction is therefore the outcome expected both from efficient arbitrage and from a noisy benchmark, and second moments at one lag cannot distinguish the two. Part (c), whose equivalence with an autoregressive moving average process goes back to \citet{GrangerMorris1976}, supplies what one lag cannot, a state space model whose parameters are identified from the whole autocorrelation function and which carries restrictions that data can reject. Part (b) converts its estimates into the transient share of the squared daily changes. The case $\theta=0$ is the boundary on which the test of Section~\ref{sec:estimation} places its null hypothesis. Appendix~\ref{app:proofs} adds that the measured gap is then predicted better from its history than from its current value alone.

The identification in part (c) is explicit, since two autocorrelations determine the two parameters,
\[
 \phi=\frac{\rho_y(2)}{\rho_y(1)},\qquad a=\frac{\rho_y(1)^2}{\rho_y(2)} ,
\]
and it is weak when $\phi$ or $a$ is small. At $\phi=0$ all autocorrelations at positive lags vanish for every $a$. The signal share is then not identified at all, and no estimator can recover information that the population model does not contain. The label transient also covers more than white noise. Any component that decays within the sampling interval is white at that interval whatever its origin. A second persistent component with a small coefficient is close to a white one, because a gap whose autocorrelations are $a\phi_1^k+(1-a)\phi_2^k$ differs from the model of part (c) by at most $(1-a)\phi_2$ at every positive lag. What the model calls transient therefore includes any component that loses most of its size within a few periods, while the economic reading of such a component may differ. Other mechanisms, among them several persistent components and shifts in the level of the gap, can produce autocorrelation functions close to the one of part (c), which is why the controlled systems of Section~\ref{sec:controlled} include them.

\subsection{Noise leaves circulation intact and shrinks its visible share}\label{sec:imperfect}

The transient component does not add a further orthogonal term to the decomposition of Section~\ref{sec:several}. It transforms every term of it, and the observed decomposition is the latent one seen through a contraction. To state this, the quantities of Section~\ref{sec:several} carry the name of the vector to which they refer. For a stationary vector $Z_t$ we write $\mV_Z$, $\mC_Z$, $\mQ_Z$, $\mA_Z$, $\mK_Z$, $\tA_Z$ and $E_A(Z)$, with $\bar\kappa_Z$ and $v_{\lambda,Z}$ for the mean and the variance of the eigenvalues of $\mK_Z$, and $\mGamma_Z(k)=\E[Z_{t+k}Z_t^\top]$ for the lagged covariances.

\begin{proposition}[Imperfect observation of several gaps]\label{prop:imperfect}
Let $X_t$ be a centered covariance stationary vector with $\mV_X\succ0$, and let $Y_t=X_t+\varepsilon_t$, where $\varepsilon_t$ is white noise with covariance $\mN\succeq0$, uncorrelated with $X_s$ for all $s$ and $t$.

(a) The second moments of the observed vector are
\[
 \mV_Y=\mV_X+\mN,\qquad \mQ_Y=\mQ_X+2\mN,\qquad \mC_Y=\mC_X-\mN,\qquad \mA_Y=\mA_X .
\]

(b) $\tA_Y=\mT\tA_X\mT^\top$ with $\mT=\mV_Y^{-1/2}\mV_X^{1/2}$ and $\|\mT\|_2\leq1$, so that $E_A(Y)\leq\|\mT\|_2^4\,E_A(X)\leq E_A(X)$.

(c) If $\mN=\nu\mV_X$ with $\nu\geq0$ and $a=1/(1+\nu)$, then $\mK_Y=a\mK_X+(1-a)\mI$ and $\tA_Y=a\tA_X$, so that
\[
 \bar\kappa_Y=a\bar\kappa_X+1-a,\qquad v_{\lambda,Y}=a^2v_{\lambda,X},\qquad E_A(Y)=a^2E_A(X) .
\]

(d) In case (c), the circulation share of the observed system is
\begin{equation}
 S_Y=\frac{E_A(X)}{d\bigl[(\bar\kappa_X+(1-a)/a)^2+v_{\lambda,X}\bigr]+E_A(X)}\leq\frac{a^2E_A(X)}{d\,(1-a)^2},
 \label{eq:attenuation}
\end{equation}
which is strictly increasing in $a$ when $E_A(X)>0$, while the linear predictable fraction of the observed system tends to one half as $a\to0$.

(e) If $X_{t+1}=\mPhi X_t+\eta_{t+1}$ with $\mPhi$ invertible and white noise $\eta_{t+1}$ uncorrelated with past values of $X$ and $\varepsilon$, then $\mGamma_Y(k)=\mPhi^k\mV_X$ for $k\geq1$, and
\[
 \mV_X=\mGamma_Y(1)\mGamma_Y(2)^{-1}\mGamma_Y(1),\qquad \mPhi=\mGamma_Y(2)\mGamma_Y(1)^{-1},\qquad \mN=\mGamma_Y(0)-\mV_X .
\]
\end{proposition}

The proposition contains the argument of the paper in its simplest form. Part (a) shows that additive noise leaves the antisymmetric lagged covariance unchanged. This is the second moment counterpart of the robustness of antisymmetric coefficients to measurement noise observed in the inference of stochastic dynamics \citep{FrishmanRonceray2020,Ronceray2024}, and it implies that a test of $\mA=0$ keeps its null hypothesis under such noise. What noise changes is the scale against which the antisymmetric part is measured. In the proportional case of part (c) the observed mean speed moves toward one, and the dispersion of speeds and the antisymmetric energy shrink by the factor $a^2$. By part (d) the observed circulation share falls monotonically with the transient share, and at least quadratically in $a$ when $a$ is small. At the same time the linear predictable fraction approaches one half. The observed system becomes more predictable in the statistical sense while the dynamics that distinguish one mechanism of correction from another become harder to see.

Two qualifications apply. When the noise is not proportional to the latent covariance the contraction is direction dependent, and part (b) bounds it. Part (e) is the multivariate counterpart of the identification of $\phi$ and $a$ in Proposition~\ref{prop:noise}(c). It holds only when the latent system is a first order vector autoregression with an invertible coefficient matrix. Its sample counterpart may therefore yield matrices that are not admissible covariances when that description fails or when the sample is short.

\subsection{The horizon profile reveals what one lag hides}\label{sec:horizons}

The last step extends the comparison from one lag to every horizon. For a scalar stationary series $z_t$ let $\rho_z(h)$ denote its autocorrelation at lag $h$ and $\kappa_z(h)=1-\rho_z(h)$ the dependence at horizon $h$, which reduces to \eqref{eq:kappa} for $h=1$.

\begin{proposition}[Horizon profile]\label{prop:horizon}
Let $y_t=x_t+n_t$ be as in Proposition~\ref{prop:noise}, with $x_t$ any covariance stationary gap.

(a) For every $h\geq1$,
\begin{equation}
 \kappa_y(h)=a\,\kappa_x(h)+1-a .
 \label{eq:profile}
\end{equation}
The best linear predictor of $y_{t+h}-y_t$ based on $y_t$ has a population $R^2$ equal to $\kappa_y(h)/2$ relative to the forecast of no change, and the transient component accounts for the share $(1-a)/\kappa_y(h)$ of $\E[(y_{t+h}-y_t)^2]$.

(b) If $x_t$ is a first order autoregression with coefficient $\phi\in(0,1)$, then $\rho_y(h)=a\phi^h$ and $\rho_y(h+1)/\rho_y(h)=\phi$ for every $h\geq1$, and $a\phi^h$ is the coefficient of the linear projection of $y_{t+h}-m$ on $y_t-m$, that is, the expected fraction of an observed displacement that remains after $h$ periods. A first order autoregression fitted to $y_t$ at one lag implies $(a\phi)^h$ for that fraction, which falls short of $a\phi^h$ by the factor $a^{h-1}$ for every $h\geq2$.
\end{proposition}

The transient component thus acts on the whole profile of dependence across horizons through the single affine map \eqref{eq:profile}. The increments $\kappa_y(h)-\kappa_y(1)=a[\kappa_x(h)-\kappa_x(1)]$ carry no contribution from it, so the shape of the profile identifies the persistent dynamics up to the scale $a$ even when the level at one lag is dominated by noise. The linear predictable fraction at every horizon approaches one half as the transient share grows, and a description fitted at one lag attributes to the whole displacement the speed that belongs to the transient part. For vectors, Proposition~\ref{prop:imperfect}(a) extends to every lag, since $\mA_{Y,h}=\mA_{X,h}$ for $h\geq1$.

\begin{figure}[t]
 \centering
 \includegraphics[width=\linewidth]{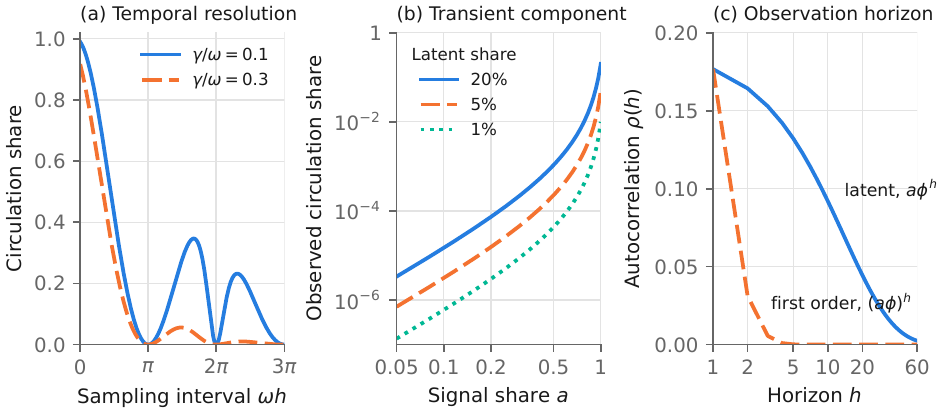}
 \caption{Three mechanisms that separate observed from latent dynamics, computed from closed forms. (a) Share of circulation in the linear predictable energy of the two dimensional Ornstein--Uhlenbeck process of Proposition~\ref{prop:resolution}(b) sampled at interval $h$, Eq.~\eqref{eq:ou-share}. (b) Observed circulation share of a latent system with equal latent speeds \THExSpeed\ and latent circulation shares of 20\%, 5\% and 1\%, observed with noise proportional to the latent covariance and signal share $a$, Eq.~\eqref{eq:attenuation}. (c) Autocorrelation at horizon $h$ of a first order persistent component with coefficient 0.93 observed with signal share 0.19, against the extrapolation of a first order autoregression fitted at one lag (Proposition~\ref{prop:horizon}). The figure contains no data.}\label{fig:theory}
\end{figure}

Figure~\ref{fig:theory} illustrates the three mechanisms. In panel (a) the measured circulation share equals its continuous time value only at fine resolution. It collapses at intervals of half a period and recovers only partly at longer intervals, because the correction erodes the correlation that the rotation would otherwise carry. In panel (b) a latent system with speed \THExSpeed\ and a circulation share of \THExShare\% is observed with a signal share of one half, which leaves an observed share of \THExShareHalf\%, and with a signal share of one fifth, which leaves \THExShareFifth\%. Its linear predictable fraction meanwhile rises from \THExFracOne\% to \THExFracHalf\% and \THExFracFifth\%. In panel (c) the observed autocorrelation is far below one at every horizon because most of the variance is transient, but it decays slowly. The first order description fitted at one lag predicts instead that almost nothing of a displacement survives the second period.

\section{Data and experimental design}\label{sec:design}

The design has two parts. Controlled systems with known mechanisms establish what the procedures recover from samples of the length available. The procedures are then applied to two markets in which a gap is observed without a valuation model, together with observations that do not enter the estimation of the components and that allow the decomposition to be checked against economic mechanisms. Supplementary Section~S10 gives the complete specification of every procedure and experiment summarized in this section.

\subsection{Data}\label{sec:data}

The first data set consists of the daily premiums and discounts of the ETFs of one provider. State Street defines the premium or discount of each of its funds listed in the United States from the midpoint of the bid and ask quotes at 4\,p.m.\ and the indicative net asset value at the same hour \citep{StateStreetSPY2026}. With the closing midpoint $P_t^{\mathrm{mid}}$ and the indicative value $I_t$, we define
\begin{equation}
 \pi_t=100\,\frac{P_t^{\mathrm{mid}}-I_t}{I_t},\qquad
 x_t=10^4\log\Bigl(1+\frac{\pi_t}{100}\Bigr),
 \label{eq:spy-gap}
\end{equation}
so that $x_t$ is the logarithmic premium in basis points (bp). The data are the daily histories of premiums and discounts that State Street Global Advisors publishes for its funds listed in the United States \citep{StateStreetSPY2026}, in the machine readable form of a public archive \citep{DaggerokSPDR2026}. The sample covers the \SPYN\ trading days from \CSFirstDate\ to \CSLastDate\ and contains the \CSFunds\ funds whose histories are complete over that period, of which \CSEqUSN\ are United States equity funds, \CSEqIntN\ international equity funds, \CSFIN\ fixed income funds and \CSAltN\ alternative and multi-asset funds, according to the asset classes of the provider and to a rule on the name of each fund that separates domestic from international equity. For the international equity and fixed income funds the net asset value is struck at a different hour from the closing price or computed from indicative bond prices \citep{EngleSarkar2006,Petajisto2017}. The same archive provides, for every fund and day, the number of shares outstanding and the net asset value per share, and, for every fund, the total net assets and the number of holdings, which are used as observations that do not enter the estimation of the components of the premium.

The second data set consists of deviations from triangular parity among currency rates. For a pair of currencies A and B that is quoted directly and also through the dollar, we define
\begin{equation}
 g_t=10^4\bigl[\log X^{\mathrm{AB}}_t-\bigl(\log S^{\mathrm{A}}_t-\log S^{\mathrm{B}}_t\bigr)\bigr],
 \label{eq:fx-gap}
\end{equation}
where $X^{\mathrm{AB}}$ is the quoted cross rate and $S$ denotes the dollar price of each currency. Triangular no arbitrage restricts the executable bid and ask quotes of the three rates, and deviations beyond transaction costs disappear within seconds \citep{AkramRimeSarno2008,FoucaultKozhanTham2017}. The gaps defined here use closing midpoints, which can deviate from parity within the spreads without offering any arbitrage. They are further affected by the rounding of quotes, by quoting conventions and by closing values recorded at different instants or from different sources. The currency gaps are therefore a second market in which discrepancies are likely to be short lived, and not a control whose transient component is known. A positive control with known ground truth is obtained instead by adding white noise of known variance to the observed gaps of both markets and verifying that the procedure attributes the added variance to the transient component (Section~\ref{sec:observed}). The data are daily closing values from Bloomberg of ten rates against the dollar and of \FXGaps\ cross rates from 2001 to July 2023. Discrepancies above 20\,bp occur on most days of 2001 and 2002, far more often than in any later year, which points to stale quotes. The main sample therefore starts in 2003 and contains \FXN\ days, of which the first \FXHalf\ form the estimation block.

\subsection{Estimation, selection and inference}\label{sec:estimation}

Each sample is divided into an estimation block formed by its first half and an evaluation block formed by its second half. Every forecast is fitted on the estimation block and then held fixed, and forecasts are compared with the forecast of no change through
\begin{equation}
 R^2_{\mathrm{OS}}=1-
 \frac{\sum_t(x_{t+h}-\widehat x_{t+h|t})^2}
 {\sum_t(x_{t+h}-x_t)^2},
 \label{eq:oos-r2}
\end{equation}
where the sums run over the evaluation block and $h$ is the horizon. The state space model of Proposition~\ref{prop:noise}(c) is estimated by Gaussian maximum likelihood, with the likelihood evaluated exactly by the Kalman filter \citep{Hamilton1994,DurbinKoopman2012}. The hypothesis that a series has no transient component corresponds to $a=1$, a point on the boundary of the parameter space. The likelihood ratio statistic of each series is therefore referred to its distribution under the fitted first order autoregression, obtained by resampling the residuals of that model and estimating both models again in every replication. When the test is applied to every series of a panel, the false discovery rate is controlled at 10\% with the procedure of \citet{BenjaminiYekutieli2001}, which is valid under arbitrary dependence between the series.

A series belongs to the set with a transient component when the hypothesis is rejected and the estimated autoregressive coefficient satisfies $0<\widehat\phi<1$. The restriction removes rejections in which the latent reading does not apply. The guarantee of the Benjamini--Yekutieli procedure covers the family of rejections and not this subset, so the sets are descriptive subsets of the rejection family, and Section~\ref{sec:recovery} reports the false discovery proportion of both in simulated panels. The set is determined twice. The full sample defines the full sample set, which is used for estimates of parameters. The estimation block alone defines the ex ante set, the only one on which forecasts are evaluated out of sample. Stationarity is assessed with the augmented Dickey--Fuller test and the KPSS test. A series is called compatible with stationarity when the first rejects and the second does not, both at 5\%, with the understanding that neither test establishes covariance stationarity. All results for the funds are also reported with 26 June 2026 treated as missing, a date on which the premiums of many United States equity funds moved together without an identified cause (Supplementary Section~S1).

Two schemes quantify the uncertainty of statistics computed across funds. The first resamples the standardized prediction errors of each fitted model on common dates, which preserves the dependence between funds and the persistence of each, and it estimates every model again with the set of funds held fixed. The second repeats the complete procedure in every one of \FBReps\ replications, selection included, so that its intervals carry the uncertainty of the selection. The agreement between the selected and the original sets is measured by the Jaccard index.

\subsection{Controlled systems}\label{sec:controlled}

Three simulation experiments apply the procedures to systems with known mechanisms. The first applies the procedure of Section~\ref{sec:estimation} without change to seven data generating processes whose parameters are set near the values estimated for the funds. The first three are a first order autoregression without transient component (D1), a persistent first order component plus white noise, which is the model of Proposition~\ref{prop:noise}(c) (D2), and two persistent components plus white noise (D3). The next two replace the persistent component by a level that switches between two values (D4) and the white noise by autocorrelated noise (D5). The last two are the second and the first process with innovations that follow a GARCH(1,1) process with Student $t$ shocks (D6 and D7). The samples have between 120 and 5000 observations.

The second experiment examines the attenuation of circulation described by Proposition~\ref{prop:imperfect}. The latent system is a first order vector autoregression with identity covariance, a common correction speed of \SAKappa, which is close to the median latent speed of the funds, and an antisymmetric coupling scaled to a prescribed latent circulation share between zero and 20\%. It is observed with white noise proportional to its covariance and signal shares between 5\% and 100\%, in dimensions 2, 5 and 10 and with 241 to 5000 observations.

The third experiment calibrates the test for a transient component on its own. Its null hypotheses are first order autoregressions with coefficients 0.02, 0.5 and 0.95, driven by Gaussian innovations, by Student $t$ innovations or by GARCH(1,1) innovations, in samples of 241, 483 and 5293 observations, the last being the length of the currency sample. Its alternatives contain a white component, a random walk mean or a second persistent component. Panels of 153 series with common shocks measure the false discovery proportion of the Benjamini--Yekutieli rejections and of their subset with $0<\widehat\phi<1$. Because resampling residuals independently does not reproduce conditional heteroskedasticity, the main designs are also tested with a recursive design wild bootstrap under the null, in which every residual of the fitted autoregression keeps its date and receives an independent random sign \citep{GoncalvesKilian2004}, and the funds are tested again with this version.

\subsection{Experiments on observed gaps}\label{sec:observed}

Six experiments use the fund premiums, and the procedures that apply are repeated on the currency gaps. The first examines identification across horizons. For every fund of the ex ante set, the state space model and the first autocorrelation are estimated on the estimation block alone. The autocorrelations that each description predicts at horizons of 1 to 60 trading days by Proposition~\ref{prop:horizon}(b) are then compared with those realized in the evaluation block, with intervals for the cross sectional median from a synchronized block bootstrap of the evaluation block.

The second experiment confronts the decomposition with observations that do not enter it. The Kalman filter of the fitted model separates the gap of each fund of the full sample set into a filtered persistent component and a transient remainder, and three tests follow. Creations and redemptions change the number of shares outstanding. An arbitrageur creates shares when the premium is positive and redeems them when it is negative, but only if the premium is expected to last long enough to cover the costs of the operation \citep{Petajisto2017,BrownDaviesRinggenberg2021}. The change in shares outstanding over the next one and five days is therefore regressed on both components, and a persistent component that reflects deviations worth arbitraging should attract the larger response. The net asset value of a fund that holds foreign equities is struck at the close of foreign markets, whereas its price reflects information available at the close in New York. The premium of such a fund should therefore move with the return of the domestic market on the same day, and the movement should be transient \citep{EngleSarkar2006}. Each component is regressed, fund by fund, on the daily return of the net asset value of SPY. The third test regresses the standard deviations of the two components across funds on the asset class, the total net assets and the number of holdings.

The third experiment compares out of sample forecasts with competitive benchmarks at horizons of 1, 5 and 20 days. The rivals are the mean of the estimation block, the first order autoregression, an autoregression with order chosen by the Bayesian information criterion, an unrestricted autoregressive moving average model of first order and the local level model. Losses are the squared error, the absolute error and the Gaussian logarithmic score. The fourth experiment concerns circulation in families of gaps fixed in advance. These are the eleven Select Sector funds, the first \CRNPC\ principal components of the standardized gaps of each group of funds, with loadings from the estimation block, and the \FXGaps\ currency gaps. Circulation is tested directly as the hypothesis $\mA_h=0$ at $h=1$ and $h=5$, without a model for the dynamics, with a statistic referred to a stationary block bootstrap. The size and the power of this test are calibrated under reversible models fitted to each family. A power calculation does not bound the circulation that the data allow, and the circulation share is therefore accompanied by a one sided 95\% upper confidence bound obtained by test inversion, with the orientation of the coupling treated as a nuisance parameter.

The fifth experiment examines the persistence of large displacements, which is the quantity that matters for the risk of a position that bets on convergence. A large displacement is a date of the evaluation block on which the absolute deviation of the premium from the mean of the estimation block exceeds the 90th percentile of the estimation block. The deviation that remains after 1 to 20 days is compared with the deviation that each description expects to remain. The sixth experiment asks whether the persistent component is a slow correction or a drifting mean. Two competing descriptions are estimated for every fund, one in which the mean follows a random walk and one in which the mean shifts once at a date chosen by likelihood. The evaluation block has already been used for the other experiments, so this comparison is a disclosed sensitivity analysis and not a confirmatory test. The positive control, finally, adds independent Gaussian white noise to the currency gaps and to the premiums of the funds of the full sample set, with variance equal to one quarter of and to the whole variance of each series. The estimated increase in transient variance is then compared with the variance added.

\section{Numerical results}\label{sec:results}

\subsection{The procedure recovers the components when its model holds}\label{sec:recovery}

\begin{table}[t]
\caption{Recovery of persistent and transient components in controlled systems. For each data generating process, the population transient share of the mean squared change and the speed of the slowest persistent component, and, in samples of $T$ observations, the rejection rate of the hypothesis of no transient component at the nominal 5\% level (\SRLRBoot\ bootstrap replications per test), the median estimated transient share, set to zero where the state space model is not admissible, the median estimated latent speed and its root mean squared error over the samples in which the test rejects, and the coverage of the 95\% model based bootstrap interval of the latent speed. Shares and rates in percent. 200 samples per cell, 100 with $T=5000$, and \SRCoverReps\ samples for the coverage. Other sample sizes are reported in Supplementary Section~S5.}\label{tab:recovery}
\setlength{\tabcolsep}{1.5pt}\small
\footnotesize
\begin{tabular*}{\tblwidth}{@{\extracolsep{\fill}}lcccccccccc@{}}
\toprule
Process & \multicolumn{2}{c}{Population} & \multicolumn{5}{c}{$T=483$} & \multicolumn{3}{c}{$T=5000$} \\
 & Transient & Speed & Rejection & Transient & Speed & RMSE & Coverage & Rejection & Transient & Speed \\
\midrule
D1 First order & \SROneCTrue & -- & \SROneCRej & \SROneCShare & -- & -- & -- & \SROneERej & \SROneEShare & -- \\
D2 Persistent, white & \SRTwoCTrue & 0.07 & \SRTwoCRej & \SRTwoCShare & \SRTwoCSpeed & \SRTwoCRMSE & \SRTwoCCover & \SRTwoERej & \SRTwoEShare & \SRTwoESpeed \\
D3 Two persistent, white & \SRThreeCTrue & 0.03 & \SRThreeCRej & \SRThreeCShare & \SRThreeCSpeed & \SRThreeCRMSE & -- & \SRThreeERej & \SRThreeEShare & \SRThreeESpeed \\
D4 Markov level, white & \SRFourCTrue & 0.04 & \SRFourCRej & \SRFourCShare & \SRFourCSpeed & \SRFourCRMSE & -- & \SRFourERej & \SRFourEShare & \SRFourESpeed \\
D5 Autocorrelated noise & \SRFiveCTrue & 0.07 & \SRFiveCRej & \SRFiveCShare & \SRFiveCSpeed & \SRFiveCRMSE & \SRFiveCCover & \SRFiveERej & \SRFiveEShare & \SRFiveESpeed \\
D6 As D2, GARCH $t$ & \SRSixCTrue & 0.07 & \SRSixCRej & \SRSixCShare & \SRSixCSpeed & \SRSixCRMSE & \SRSixCCover & \SRSixERej & \SRSixEShare & \SRSixESpeed \\
D7 As D1, GARCH $t$ & \SRSevenCTrue & -- & \SRSevenCRej & \SRSevenCShare & -- & -- & -- & \SRSevenERej & \SRSevenEShare & -- \\
\bottomrule
\end{tabular*}
\end{table}

Table~\ref{tab:recovery} shows that the procedure recovers the persistent and transient components when the data follow the model it assumes, also with heavy tailed innovations and clustered volatility. With a persistent component and white noise (D2) the test rejects in \SRTwoCRej\% of the samples of 483 observations. The median transient share of \SRTwoCShare\% matches its population value of \SRTwoCTrue\%. The median latent speed is \SRTwoCSpeed\ against 0.07, with a root mean squared error of \SRTwoCRMSE\ and an upward bias that vanishes as the sample grows, and the bootstrap interval covers the true speed in \SRTwoCCover\% of the samples. Clustered volatility leaves these results almost unchanged, although the coverage falls to \SRSixCCover\%.

The procedure has three limits, and each is recognizable. With two persistent components it blends them. The median latent speed of \SRThreeCSpeed\ lies between the speeds 0.03 and 0.30 of the two components, and the transient share of \SRThreeCShare\% absorbs part of the faster component, which loses most of its size within a few days. A level that switches between two values is recovered as a persistent component with speed \SRFourCSpeed, close to the value 0.04 implied by the switching probability. Its second moments are those of a first order autoregression, so the procedure cannot distinguish regimes from slow correction. When the transient component is itself a first order autoregression with coefficient 0.30, the procedure fails. It absorbs part of that component into the persistent one, estimates a median latent speed of \SRFiveCSpeed\ against 0.07 and a transient share of \SRFiveCShare\% against \SRFiveCTrue\%, and its interval never covers the true speed. The failure has a signature. The apparent speed of such series is \SRFiveCApp\ against \SRTwoCApp\ for the second process, and the estimated latent speed is high. The funds of Section~\ref{sec:etf} combine high apparent speeds with low latent speeds, which is the pattern of the second and sixth processes.

The test is oversized under clustered volatility, and a wild bootstrap corrects it (Supplementary Section~S8). With Gaussian or Student $t$ innovations the rejection rate under the null hypothesis stays at or below the nominal level. With GARCH innovations it does not, because independent resampling of the residuals does not reproduce conditional heteroskedasticity. The test then rejects in \SRSevenCRej\% and \SRSevenERej\% of the samples of 483 and 5000 observations of the seventh process. In the third experiment, with null coefficients of 0.02 and 0.5, it rejects in \SZNZeroHBRej\% and \SZNHalfHBRej\% of the samples of 483 observations and in \SZNZeroHCRej\% and \SZNHalfHCRej\% of the samples of 5293. The recursive design wild bootstrap brings these rates to \WBNZeroHBRej\% and \WBNHalfHBRej\% with 483 observations and keeps the power of the test, which rejects in \WBSNineteenBRej\% of the samples with a signal share of 0.19.

The conclusions for the funds survive the correction. The wild version rejects the absence of a transient component for \WBFundsRej\ funds after control of the false discovery rate, \WBFundsOverlap\ of them in the full sample set, with a median latent speed of \WBFundsSpeed\ and a median transient share of \WBFundsTrans\%. The conclusions on the medians therefore do not depend on the version of the test. The funds that drop out include the international equity funds with negative autoregressive estimates, whose rejections under independent resampling are therefore likely to reflect heteroskedasticity. In simulated panels of 153 series with common shocks and GARCH innovations, the Benjamini--Yekutieli procedure makes no rejection when every series satisfies the null hypothesis. When 115 series carry a transient component, its false discovery proportion averages \SZPanelMixedFDRFam\% in the rejection family and \SZPanelMixedFDRSub\% in its subset with $0<\widehat\phi<1$, against a nominal rate of 10\%. Under the null hypothesis the estimated transient share is erratic, which is why estimates of the share are interpreted only for series in which the test rejects.

The test detects any component that loses most of its size within a few periods, and not only white noise. It rejects in \SZRWBRej\% of the samples of 483 observations when the mean follows a random walk, with the latent coefficient at the upper edge of its range in \SZRWBEdgeHi\% of them. It rejects in \SZTwoBRej\% when two persistent components are present without white noise, and in \SZRWARBRej\% when a random walk mean is added to a first order autoregression without white noise. The median latent speeds among the selected series are \SZRWBSpeed, \SZTwoBSpeed\ and \SZRWARBSpeed. A drifting mean alone is recognizable by estimates at the edge of the range, which occur for only \SCFullEdgePhi\ funds of the full sample set, and the other two cases produce latent speeds several times higher than those of the funds. None of these signatures excludes such mechanisms for an individual fund. The competing models of Section~\ref{sec:etf} and the external observations of Section~\ref{sec:econ} therefore carry part of the identification.

\subsection{Noise hides circulation in controlled systems}\label{sec:attenuation}

\begin{figure}[t]
 \centering
 \includegraphics[width=.92\linewidth]{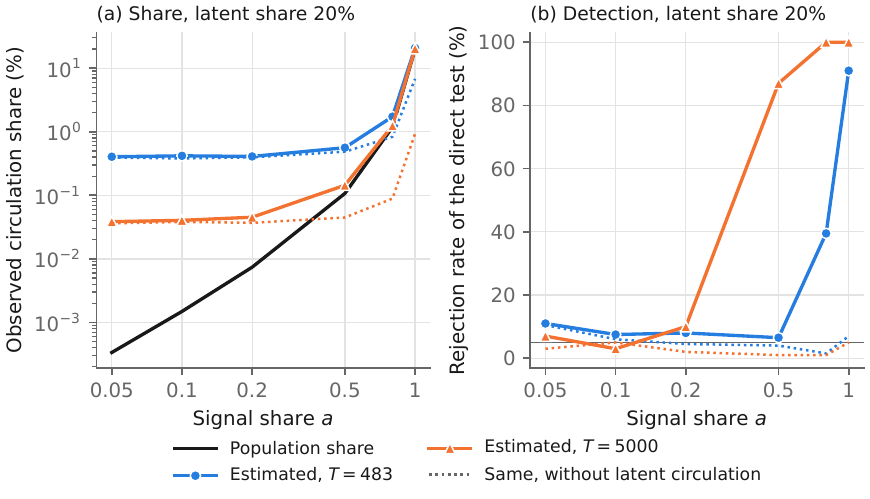}
 \caption{Attenuation of circulation in controlled systems of dimension five (Proposition~\ref{prop:imperfect}). The latent system is a first order vector autoregression with identity covariance, common speed \SAKappa\ and an antisymmetric coupling that gives a latent circulation share of 20\%, observed with white noise proportional to the latent covariance and signal share $a$. (a) Population circulation share of the observed system and median estimated share in samples of $T$ observations. (b) Rejection rate of the Wald test of $\mA=0$ with a Newey--West covariance at the nominal 5\% level, which the horizontal line marks. Dotted lines give the same quantities for a latent system without circulation. 200 samples per cell, 100 with $T=5000$. The values, other latent shares and the moment estimator of the latent share are reported in Supplementary Section~S11, and dimensions 2 and 10 in Supplementary Section~S5.}\label{fig:attenuation}
\end{figure}

Figure~\ref{fig:attenuation} reproduces the attenuation of Proposition~\ref{prop:imperfect} and shows how it interacts with sampling variability. When the system is observed without noise, a latent share of 20\% is estimated at \SAHundredTwentyEstS\% in samples of 483 observations, and the direct test detects it in \SAHundredTwentyRejS\% of them. The estimate is biased upward when there is no circulation, at \SAHundredZeroEstS\%, because with a latent speed as slow as \SAKappa\ the linear predictable energy against which the share is measured is small. A signal share of 0.8 already reduces the population share of the same system to \SAEightyTwentyPop\% and the rejection rate to \SAEightyTwentyRejS\%. With a signal share of one half the population share is \SAFiftyTwentyPop\%, below the upward bias of the estimate, and the test rejects in \SAFiftyTwentyRejS\% of the samples of 483 observations, close to its size. Power returns with 5000 observations, at \SAFiftyTwentyRejL\%, because the antisymmetric lagged covariance itself is unchanged by the noise, which only inflates its sampling variability.

The case that matters for the funds is a signal share of one fifth, which is close to their median. The test then rejects in at most \SATwentyTwentyRejL\% of the samples at either sample size, while the observed linear predictable fraction rises from \SAHundredZeroFrac\% without noise to \SATwentyZeroFrac\%. The observed system is thus more than ten times as predictable at one lag, and it shows no trace of a coupling that accounts for one fifth of its latent linear predictable energy. The moment estimator of the latent share is informative only in favourable designs. With a signal share of one half and 5000 observations it recovers a latent share of 20\% as \SAFiftyTwentyLatL\%, but it returns \SAFiftyFiveLatL\% for a latent share of 5\%. With a signal share of one fifth it returns about \SATwentyTwentyLatL\% whatever the latent share, and in samples of 483 observations it is admissible in only \SATwentyTwentyLatAdmS\% of the samples. The same pattern holds in dimensions two and ten (Supplementary Section~S5).

\subsection{Observed circulation is small and its latent size is not determined}\label{sec:circulation}

\begin{table}[t]
\caption{Circulation in families of observed gaps. Dimension $d$, the three terms of Eq.~\eqref{eq:fraction} that make up the linear predictable fraction, in percent: half the mean speed, dispersion of speeds and circulation, circulation share of the linear predictable energy, its one sided 95\% upper confidence bound by test inversion over the share with the orientation of the coupling treated as a nuisance parameter and the percentile bound from a synchronized stationary bootstrap (\CDBoot\ replications), $p$ values of the direct test of $\mA_h=0$ with the block bootstrap norm statistic at $h=1$ and $h=5$, $p$ value of the bootstrap test under the reversible null model of higher order with jointly resampled innovations (Supplementary Section~S4), and share of block bootstrap replications in which the moment estimator of the latent system is admissible (\CDLatBoot\ replications). The limited currency gaps are clipped at ten robust standard deviations around their medians, and the inversion is computed for the main currency sample only.}\label{tab:circulation}
\setlength{\tabcolsep}{2pt}
\footnotesize
\begin{tabular*}{\tblwidth}{@{\extracolsep{\fill}}lccccccccccc@{}}
\toprule
Family & $d$ & \multicolumn{3}{c}{Terms of Eq.~\eqref{eq:fraction} (\%)} & Share & \multicolumn{2}{c}{Upper bound (\%)} & \multicolumn{2}{c}{Direct test, $p$} & Higher & Latent \\
 & & $\bar\kappa/2$ & Disp. & Circ. & (\%) & Inversion & Percentile & $h=1$ & $h=5$ & order, $p$ & adm. (\%) \\
\midrule
Select Sector funds & \CRSecD & \CRSecHalfSpeed & \CRSecHetero & \CRSecCirc & \CDSecShare & \CCSecInvUB & \CDSecUpper & \CDSecNormOne & \CDSecNormFive & \RCSecPJoint & \CDSecLatAdm \\
US equity, PCs & \CREqUSD & \CREqUSHalfSpeed & \CREqUSHetero & \CREqUSCirc & \CDEqUSShare & \CCEqUSInvUB & \CDEqUSUpper & \CDEqUSNormOne & \CDEqUSNormFive & \RCEqUSPJoint & \CDEqUSLatAdm \\
International equity, PCs & \CREqIntD & \CREqIntHalfSpeed & \CREqIntHetero & \CREqIntCirc & \CDEqIntShare & \CCEqIntInvUB & \CDEqIntUpper & \CDEqIntNormOne & \CDEqIntNormFive & \RCEqIntPJoint & \CDEqIntLatAdm \\
Fixed income, PCs & \CRFID & \CRFIHalfSpeed & \CRFIHetero & \CRFICirc & \CDFIShare & \CCFIInvUB & \CDFIUpper & \CDFINormOne & \CDFINormFive & \RCFIPJoint & \CDFILatAdm \\
Alternative, multi-asset, PCs & \CRAltD & \CRAltHalfSpeed & \CRAltHetero & \CRAltCirc & \CDAltShare & \CCAltInvUB & \CDAltUpper & \CDAltNormOne & \CDAltNormFive & \RCAltPJoint & \CDAltLatAdm \\
Currency gaps & \FXGaps & \FXHalfSpeed & \FXHetero & \FXCirc & \CDFXShare & \CCFXInvUB & \CDFXUpper & \CDFXNormOne & \CDFXNormFive & \RCFXPJoint & \CDFXLatAdm \\
Currency gaps, limited & \FXGaps & -- & -- & -- & \CDFXClipShare & -- & \CDFXClipUpper & \CDFXClipNormOne & \CDFXClipNormFive & \RCFXClipPJoint & \CDFXClipLatAdm \\
\bottomrule
\end{tabular*}
\end{table}

The families of observed gaps behave as the attenuated systems of Fig.~\ref{fig:attenuation} (Table~\ref{tab:circulation}). One half of the mean speed accounts for most of the linear predictable fraction. The dispersion of speeds adds \CRFIHetero\ and \CREqIntHetero\ percentage points for the fixed income and international equity components, whose speeds range from \CRFISpeedMin\ to \CRFISpeedMax\ and from \CREqIntSpeedMin\ to \CREqIntSpeedMax, and circulation adds at most \CRMaxCirc\ points. No direct test rejects the hypothesis $\mA_h=0$ at either horizon. The smallest $p$ value among the fund families is \CDFINormOne, for the fixed income components at one lag. The same holds for the funds compatible with stationarity, with $p$ values of \CDStatFINormOne\ and \CDStatEqIntNormOne\ for the fixed income and international equity components, and without 26 June 2026, with \CDNoEvFINormOne\ and \CDNoEvEqIntNormOne. The reversible null model of higher order, which allows for the dynamics beyond the first lag that these gaps display, gives smaller $p$ values for the fixed income and international equity components, \RCFIPJoint\ and \RCEqIntPJoint. None survives the control of the false discovery rate across the \RCVariants\ tests of Supplementary Section~S4, and the share involved is of the order of one percent.

The latent circulation of these families is not determined by the data. The moment estimator of the latent system is not admissible for any family at the point estimate, and it is admissible in at most \CDFILatAdm\% of the bootstrap replications, for the fixed income components. Given a median signal share of about one fifth and two years of daily observations, Fig.~\ref{fig:attenuation} implies that this indeterminacy is expected whatever the latent circulation. The small observed shares are therefore not evidence that the latent gaps lack directional coupling. What the data do provide is an upper bound on the observed share. The bounds obtained by inverting tests over the share are \CCEqIntInvUB\% for the international equity components, \CCFIInvUB\% for the fixed income components, \CCAltInvUB\% for the alternative components and \CCFXInvUB\% for the currency gaps. They lie below the percentile bounds of Table~\ref{tab:circulation} because they correct for the upward bias of the estimated share, and they are conditional on the fitted symmetric dynamics.

These conclusions depend on the calibration of the tests, which Supplementary Section~S9 examines. Under reversible models of higher order fitted to each family, the direct test at one lag is conservative in most families, with rejection rates of at most \CCEqIntSizeBNOne\% for four of the five fund families and \CCFXSizeBNOne\% for the currency gaps when the innovations are resampled jointly. For the United States equity components the same design gives \CCEqUSSizeBNOne\%. It still gives \CCEqUSNoEvSizeBNOne\% when the observation of 26 June 2026 is replaced by the average of the adjacent days, so the distortion does not come from that single common shock. Since the test rejects in no family the distortion does not create a finding, although it weakens the meaning of the absence of rejection for that family. The size adjusted power is at least \CCEqUSPowCMin\% at a share of 2\% in every fund family and orientation, but at a share of 0.5\% it ranges from \CCEqUSPowAMin\% to \CCSecPowAMax\%, so couplings of that size are not reliably detected. For the Select Sector funds and the United States equity components the inversion excludes every share including zero. The empty confidence set indicates that the first order model used for the inversion does not reproduce the sampling distribution of the estimated share in these families, for which no bound by inversion is given.

\subsection{The persistent premium closes far more slowly than the measured premium}\label{sec:etf}

\begin{figure}[t]
 \centering
 \includegraphics[width=.80\linewidth]{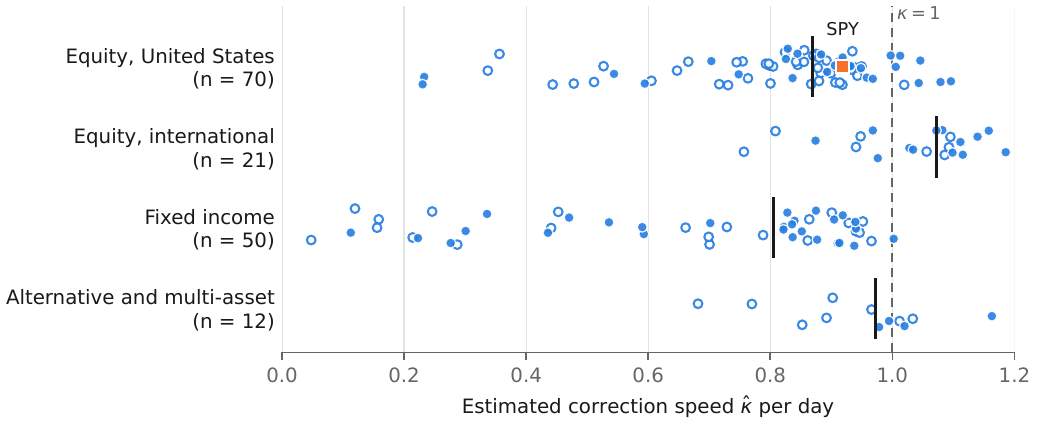}
 \caption{Apparent correction speed $\widehat\kappa=1-\widehat\rho_1$ of the daily log premium to net asset value for \CSFunds\ funds, \CSFirstDate\ to \CSLastDate. Each dot is a fund, with vertical jitter for legibility. Filled dots are the \CSBothStat\ funds compatible with stationarity in the full sample and open dots the others. Bars mark group medians over all funds and the square marks SPY. The dashed line is $\kappa=1$.}\label{fig:kappa}
\end{figure}

\begin{table}[t]
\caption{Apparent and persistent correction of the premiums. Panel A, all funds by group: number of funds, median standard deviation of the log premium, median and interquartile range of the apparent speed $\widehat\kappa$, number of funds compatible with stationarity under the full sample screen and under the estimation block screen, and, with the full sample and with the estimation block, the number of rejections of the hypothesis of no transient component after control of the false discovery rate at 10\% over all \CSFunds\ funds and the number of those rejections with $0<\widehat\phi<1$, which form the full sample set and the ex ante set. Panel B, funds of the full sample set: medians of the apparent speed, the latent speed $1-\widehat\phi$, their fund level ratio, the signal share $a$ of the variance and the transient share $(1-a)/\kappa_y$ of the mean squared daily change. The last row gives 95\% percentile intervals of the medians from \FBReps\ replications of the complete procedure, selection included, and of the size of the selected set.}\label{tab:etf}
\setlength{\tabcolsep}{2.5pt}
\footnotesize
\begin{tabular*}{\tblwidth}{@{\extracolsep{\fill}}lcccccc@{}}
\toprule
\multicolumn{7}{@{}l}{\textit{Panel A: all funds}}\\
Group & Funds & s.d. & $\widehat\kappa$, median & Compatible, & Full sample, & Estimation, \\
 & & (bp) & [IQR] & full / estim. & rej. / set & rej. / set \\
\midrule
US equity & \CSEqUSN & \CSEqUSSD & \CSEqUSKappa & \CSEqUSBothN\ / \CSEqUSExN & \SCFullEqUSRej\ / \SCFullEqUSSet & \SCExEqUSRej\ / \SCExEqUSSet \\
International equity & \CSEqIntN & \CSEqIntSD & \CSEqIntKappa & \CSEqIntBothN\ / \CSEqIntExN & \SCFullEqIntRej\ / \SCFullEqIntSet & \SCExEqIntRej\ / \SCExEqIntSet \\
Fixed income & \CSFIN & \CSFISD & \CSFIKappa & \CSFIBothN\ / \CSFIExN & \SCFullFIRej\ / \SCFullFISet & \SCExFIRej\ / \SCExFISet \\
Alternative, multi-asset & \CSAltN & \CSAltSD & \CSAltKappa & \CSAltBothN\ / \CSAltExN & \SCFullAltRej\ / \SCFullAltSet & \SCExAltRej\ / \SCExAltSet \\
All funds & \CSAllN & \CSAllSD & \CSAllKappa & \CSAllBothN\ / \CSAllExN & \SCFullAllRej\ / \SCFullAllSet & \SCExAllRej\ / \SCExAllSet \\
\midrule
\multicolumn{7}{@{}l}{\textit{Panel B: full sample set (medians)}}\\
Set & Funds & Apparent & Latent & Ratio & Signal (\%) & Transient (\%) \\
\midrule
Full sample set & \LTAllN & \LTAllApparent & \LTAllLatent & \LTAllRatio & \LTAllSignal & \LTAllTransient \\
\quad US equity & \LTEqUSN & \LTEqUSApparent & \LTEqUSLatent & \LTEqUSRatio & \LTEqUSSignal & \LTEqUSTransient \\
\quad International equity & \LTEqIntN & \LTEqIntApparent & \LTEqIntLatent & \LTEqIntRatio & \LTEqIntSignal & \LTEqIntTransient \\
\quad Fixed income & \LTFIN & \LTFIApparent & \LTFILatent & \LTFIRatio & \LTFISignal & \LTFITransient \\
\quad Alternative, multi-asset & \LTAltN & \LTAltApparent & \LTAltLatent & \LTAltRatio & \LTAltSignal & \LTAltTransient \\
\quad Compatible with stationarity & \LTStatN & \LTStatApparent & \LTStatLatent & \LTStatRatio & \LTStatSignal & \LTStatTransient \\
Set without 26 June & \LTNoEvN & \LTNoEvApparent & \LTNoEvLatent & \LTNoEvRatio & \LTNoEvSignal & \LTNoEvTransient \\
Selection included, 95\% & \FBSizeCI & \FBApparentCI & \FBLatentCI & -- & -- & \FBTransientCI \\
\bottomrule
\end{tabular*}
\end{table}

Read at one lag, the premiums appear to be corrected within a day. The apparent speeds of the \CSFunds\ funds range from \CSKappaMin\ to \CSKappaMax\ per day, with a median of \CSKappaMed\ (Fig.~\ref{fig:kappa}, Table~\ref{tab:etf}, Panel A). United States equity funds cluster just below one, international equity funds lie at or slightly above one, and fixed income funds are widely dispersed, with the slowest at \CSKappaMin\ per day. Stationarity, on which every result of Section~\ref{sec:theory} rests, is supported for fewer than half of the funds. The KPSS test rejects stationarity around a level for \CSKPSSRej\ funds, and only \CSBothStat\ are compatible with stationarity in the full sample. The KPSS test is known to reject too often for stationary series that are strongly autocorrelated, so part of these rejections may reflect the persistent components documented below rather than a drifting level. Two years of daily data cannot settle the matter, and every conclusion is therefore also checked on the compatible funds.

The hypothesis of no transient component is rejected for \LTBY\ of the \CSFunds\ funds after the control of the false discovery rate. Of these rejections \LTFunds\ have $0<\widehat\phi<1$ and form the full sample set. The \SCFullAllNonPos\ excluded rejections have negative autoregressive estimates, \SCFullEqIntNonPos\ of them in international equity funds, whose premiums have negative first autocorrelations, as the asynchrony of their net asset values leads one to expect. Only \SCFullEdgePhi\ funds of the set have $\widehat\phi\geq0.99$, and none has a signal share at the lower end of its range. The same test applied to the estimation block alone selects \LTExFunds\ funds, the ex ante set, \LTExOverlap\ of which also belong to the full sample set.

\begin{figure}[t]
 \centering
 \includegraphics[width=.60\linewidth]{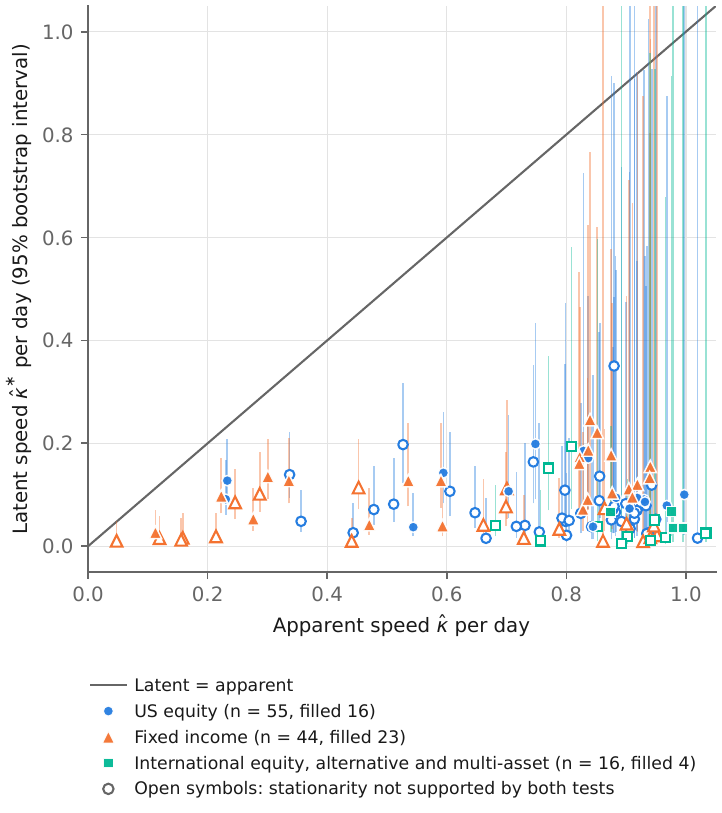}
 \caption{Apparent correction speed $\widehat\kappa=1-\widehat\rho_1$ and latent correction speed $\widehat\kappa^\ast=1-\widehat\phi$ from the state space model of Proposition~\ref{prop:noise}(c), for the \LTFunds\ funds of the full sample set. Vertical bars are 95\% percentile intervals from the model based bootstrap. Filled symbols are funds compatible with stationarity in the full sample.}\label{fig:latent}
\end{figure}

In the full sample set the latent gap closes far more slowly than the measured one (Table~\ref{tab:etf}, Panel B, and Fig.~\ref{fig:latent}). The median apparent speed is \LTAllApparent\ per day. The median latent speed is \LTAllLatent, with interquartile range \LTLatentIQR, and the median ratio of the two at the level of the fund is \LTAllRatio. The persistent component carries a median \LTAllSignal\% of the variance of the measured gap, and by Proposition~\ref{prop:noise}(b) the transient component accounts for a median \LTAllTransient\% of the mean squared daily change. The persistent component therefore corrects with a median half life of about \LTHalfLife\ trading days, whereas the measured gap, read at one lag, appears to lose most of a displacement overnight.

The result does not depend on the set of funds or on the selection. The funds compatible with stationarity give a median latent speed of \LTStatLatent\ and a transient share of \LTStatTransient\%, and the set obtained without 26 June gives \LTNoEvLatent\ and \LTNoEvTransient\%. When the complete procedure is repeated with the selection included, the size of the selected set has the interval \FBSizeCI, its median Jaccard index with the original set is \FBJaccard, and the median latent speed lies in \FBLatentCI. Individual funds are measured much less precisely than the medians. The restriction on the autocorrelations implied by Proposition~\ref{prop:noise}(c) is rejected at the nominal 5\% level for \LTOverid\ of the funds of the set, which indicates that one persistent component with a white component is an approximation. With two persistent components the transient share at the daily frequency is a median \RTDaily\% in the funds for which that specification is admissible. Estimation within halves and quarters of the sample, each window with its own mean, leaves the transient share between \RTQTransLo\% and \RTQTransHi\% and the latent speed between \RTQLatentLo\ and \RTQLatentHi\ (Supplementary Section~S3).

A mean that drifts or shifts is the most direct alternative to slow correction, and the persistent component does not disappear when the mean is allowed to move (Supplementary Section~S7). In the full sample set the likelihood ratio favours a random walk mean at the 5\% level for \DMSetLRRej\ of the \DMSetN\ funds. The Bayesian information criterion prefers the constant mean for \DMSetBestConst\ funds, the random walk mean for \DMSetBestDrift\ and a single break in the mean for \DMSetBestBreak. Allowing the mean to drift raises the median latent speed from \DMSetZeroSpeed\ to \DMSetOneSpeed, and a single break raises it to \DMSetTwoSpeed, while the median transient share remains at \DMSetOneTrans\% and \DMSetTwoTrans\%. The latent speed is weakly identified once the mean may drift. Under the random walk mean the summed profile of the likelihood varies by at most \DMSetProfOneFlat\ units of log likelihood per fund on average over latent speeds between 0.07 and 0.20 (Supplementary Fig.~S3), and out of sample the frozen forecasts of the two descriptions are indistinguishable. Part of the persistence is therefore compatible with a moving mean, and two years of daily data separate a slowly correcting gap from a gap around a slowly moving mean less sharply than either description alone suggests. Under every description, however, the persistent component corrects nearly an order of magnitude more slowly than the measured gap appears to.

\subsection{Creations and redemptions follow the persistent component}\label{sec:econ}

\begin{table}[t]
\caption{Economic identification of the persistent and transient components for the \EIFunds\ funds of the full sample set. Panel A: coefficients of the percentage change of shares outstanding over the next $k$ days on the filtered persistent component and on the transient remainder, both standardized within fund, with fund fixed effects and the lagged change as a control, $t$ statistics with standard errors clustered by date in parentheses, and $t$ statistic of the difference between the two coefficients. Panel B: median across funds of the coefficients of each component, in basis points, on the daily return of the net asset value of SPY, in basis points, of the coefficient of the transient component on the return of the previous day, and of the corresponding $R^2$. Panel C: coefficients of the logarithm of the standard deviation of each component across funds on asset class indicators, relative to United States equity funds, and on the logarithms of total net assets and of the number of holdings, with heteroskedasticity robust $t$ statistics in parentheses.}\label{tab:econ}
\setlength{\tabcolsep}{2.5pt}
\footnotesize
\begin{tabular*}{\tblwidth}{@{\extracolsep{\fill}}lcccccc@{}}
\toprule
\multicolumn{7}{@{}l}{\textit{Panel A: creations and redemptions}}\\
Sample & Horizon $k$ & Funds & Persistent & Transient & Difference, $t$ & Observations \\
\midrule
All funds & 1 & \EIFunds & \EIOneBL\ (\EIOneTL) & \EIOneBN\ (\EIOneTN) & \EIOneTD & \EIOneObs \\
All funds & 5 & \EIFunds & \EIFiveBL\ (\EIFiveTL) & \EIFiveBN\ (\EIFiveTN) & \EIFiveTD & \EIFiveObs \\
All funds, without 26 June & 5 & \EIFunds & \EIFiveNoEvBL\ (\EIFiveNoEvTL) & \EIFiveNoEvBN\ (\EIFiveNoEvTN) & \EIFiveNoEvTD & \EIFiveNoEvObs \\
US equity & 5 & \EIEqUSN & \EIEqUSBL\ (\EIEqUSTL) & \EIEqUSBN\ (\EIEqUSTN) & \EIEqUSTD & \\
International equity & 5 & \EIEqIntN & \EIEqIntBL\ (\EIEqIntTL) & \EIEqIntBN\ (\EIEqIntTN) & \EIEqIntTD & \\
Fixed income & 5 & \EIFIN & \EIFIBL\ (\EIFITL) & \EIFIBN\ (\EIFITN) & \EIFITD & \\
Alternative, multi-asset & 5 & \EIAltN & \EIAltBL\ (\EIAltTL) & \EIAltBN\ (\EIAltTN) & \EIAltTD & \\
\midrule
\multicolumn{7}{@{}l}{\textit{Panel B: asynchrony with the domestic market}}\\
Group & Funds & \multicolumn{3}{c}{Transient component} & \multicolumn{2}{c}{Persistent component} \\
 & & Same day & $R^2$ (\%) & Next day & Same day & $R^2$ (\%) \\
\midrule
US equity & \EIEqUSAsyFunds & \EIEqUSAsyN & \EIEqUSAsyRtwo & \EIEqUSAsyNext & \EIEqUSAsyL & \EIEqUSAsyRtwoL \\
International equity & \EIEqIntAsyFunds & \EIEqIntAsyN & \EIEqIntAsyRtwo & \EIEqIntAsyNext & \EIEqIntAsyL & \EIEqIntAsyRtwoL \\
Fixed income & \EIFIAsyFunds & \EIFIAsyN & \EIFIAsyRtwo & \EIFIAsyNext & \EIFIAsyL & \EIFIAsyRtwoL \\
Alternative, multi-asset & \EIAltAsyFunds & \EIAltAsyN & \EIAltAsyRtwo & \EIAltAsyNext & \EIAltAsyL & \EIAltAsyRtwoL \\
\midrule
\multicolumn{7}{@{}l}{\textit{Panel C: dispersion of the components across funds}}\\
Component & International & Fixed income & Alternative & Log total & Log number & \\
 & equity & & & net assets & of holdings & \\
\midrule
Transient & \EISdNEqInt\ (\EISdNEqIntT) & \EISdNFI\ (\EISdNFIT) & \EISdNAlt\ (\EISdNAltT) & \EISdNLogTna\ (\EISdNLogTnaT) & \EISdNLogHold\ (\EISdNLogHoldT) & \\
Persistent & \EISdLEqInt\ (\EISdLEqIntT) & \EISdLFI\ (\EISdLFIT) & \EISdLAlt\ (\EISdLAltT) & \EISdLLogTna\ (\EISdLLogTnaT) & \EISdLLogHold\ (\EISdLLogHoldT) & \\
\bottomrule
\end{tabular*}
\end{table}

The decomposition is supported by observations that do not enter it (Table~\ref{tab:econ}). Over the five days that follow an observation, a premium in the persistent component of one standard deviation is followed by an increase of \EIFiveBL\% in shares outstanding, against \EIFiveBN\% for a transient premium of the same size. The difference between the two responses has a $t$ statistic of \EIFiveTD. Creations and redemptions thus respond to the part of the premium that lasts and largely ignore the part that disappears, as they should if arbitrageurs act on deviations that are worth correcting after costs. The contrast is strongest for international equity and fixed income funds, with $t$ statistics of \EIEqIntTD\ and \EIFITD\ for the difference, and it is weaker for United States equity funds, at \EIEqUSTD. It is absent at a horizon of one day, at which both components attract similar responses. This is consistent with the settlement cycle of creations and redemptions, although the data do not allow us to establish it.

The asynchrony of net asset values appears where it should. The transient component of international equity funds moves with the return of the domestic market on the same day, with a median coefficient of \EIEqIntAsyN\ and a median $R^2$ of \EIEqIntAsyRtwo\%. The persistent component of the same funds does not, with an $R^2$ of \EIEqIntAsyRtwoL\%. The coefficient of the transient component on the return of the previous day is \EIEqIntAsyNext, so the movement is not carried into the next day. This is the signature of a net asset value struck at the foreign close and of a price that reflects the domestic close, and the state space model attributes it to the transient component without having been told about it. For fixed income funds the same regression gives an $R^2$ of \EIFIAsyRtwo\%, in line with indicative bond prices that respond only partly to the market of the day, and for United States equity funds it gives \EIEqUSAsyRtwo\%.

The dispersion of the two components across funds agrees with the costs of arbitrage. Both components are larger for international equity and fixed income funds. The persistent component is smaller in larger funds, with a coefficient on the logarithm of total net assets of \EISdLLogTna\ and a $t$ statistic of \EISdLLogTnaT, as expected if arbitrage capital is more readily available for large funds. Both components are larger for funds with more holdings, whose baskets are more costly to replicate. The three tests thus tie the statistical decomposition to mechanisms that were not used to obtain it.

\subsection{The horizon profile follows the state space description out of sample}\label{sec:horizonresults}

\begin{figure}[t]
 \centering
 \includegraphics[width=.92\linewidth]{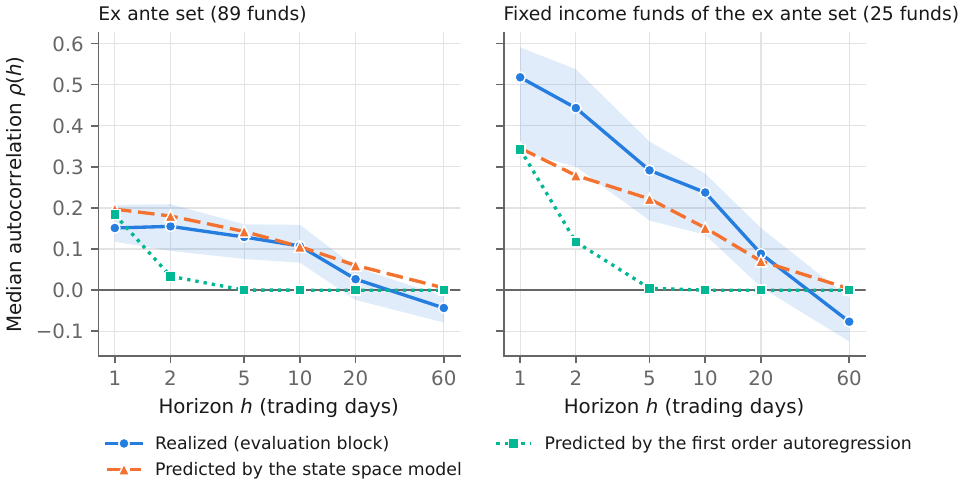}
 \caption{Median autocorrelation of the premium at horizons of 1 to 60 trading days in the evaluation block, with 95\% intervals from a synchronized block bootstrap of the evaluation block (\HZBoot\ replications, band), against the medians predicted from the estimation block by the state space model, $\widehat a\widehat\phi^{\,h}$, and by the first order autoregression, $\widehat\rho_1^{\,h}$ (Proposition~\ref{prop:horizon}). Left: the \HZFunds\ funds of the ex ante set. Right: its \HZFIN\ fixed income funds.}\label{fig:horizons}
\end{figure}

Proposition~\ref{prop:horizon} predicts that the two descriptions agree at one lag and diverge at every longer horizon, and the evaluation block confirms the prediction of the state space model (Fig.~\ref{fig:horizons}). For the ex ante set the median realized autocorrelation is \HZExHOneReal\ at one day, against \HZExHOneSSM\ predicted by the state space model and \HZExHOneAR\ by the first order autoregression, and both descriptions are equally close at that horizon. At five days the realized median is \HZExHFiveReal, with interval \HZExHFiveRealCI. The state space model predicts \HZExHFiveSSM\ and the autoregression \HZExHFiveARWord. At ten days the figures are \HZExHTenReal, \HZExHTenSSM\ and \HZExHTenARWord. The state space prediction is closer to the realized value in \HZExHTenCloser\% of the funds, and the realized value lies above the autoregressive prediction in \HZExHTenAbove\%. The fixed income funds show the same pattern at a higher level, with a realized median of \HZFIHFiveReal\ at five days against \HZFIHFiveSSM\ and \HZFIHFiveARWord.

The agreement weakens at the longest horizons. The realized medians are \HZExHTwentyReal\ at 20 days and \HZExHSixtyReal\ at 60 days, against small positive predictions. The shortfall is consistent with the downward bias of sample autocorrelations at long lags in a block of \SPYEvalN\ observations and with shifts in the level of the premium between blocks. The median half life implied by the first order autoregression is \HZHalfAR\ days and that of the persistent component is \HZHalfLat\ days, and only the second agrees with the realized decay over the first two weeks.

\subsection{Forecasts match the best rivals and beat those that ignore the transient component}\label{sec:oos}

\begin{table}[t]
\caption{Frozen forecasts against competitive benchmarks. Panel A: median across funds of the out of sample $R^2$ of Eq.~\eqref{eq:oos-r2} relative to the forecast of no change, in percent, at horizons of 1, 5 and 20 days, for the \HZFunds\ funds of the ex ante set and for all \CSFunds\ funds. Panel B: median gain in the Gaussian logarithmic score per forecast relative to the forecast of no change, in nats. Panel C, ex ante set: median across funds of the mean squared error of each rival minus that of the state space model, as a percentage of the mean squared change over the horizon, with 95\% intervals from a synchronized block bootstrap of the evaluation dates (\BMBoot\ replications).}\label{tab:benchmarks}
\setlength{\tabcolsep}{2.5pt}
\footnotesize
\begin{tabular*}{\tblwidth}{@{\extracolsep{\fill}}lcccccc@{}}
\toprule
 & \multicolumn{3}{c}{Ex ante set} & \multicolumn{3}{c}{All funds} \\
Model & $h=1$ & $h=5$ & $h=20$ & $h=1$ & $h=5$ & $h=20$ \\
\midrule
\multicolumn{7}{@{}l}{\textit{Panel A: out of sample $R^2$ (\%)}}\\
Mean of estimation block & \BMExOneMean & \BMExFiveMean & \BMExTwentyMean & \BMAllOneMean & \BMAllFiveMean & \BMAllTwentyMean \\
First order autoregression & \BMExOneARone & \BMExFiveARone & \BMExTwentyARone & \BMAllOneARone & \BMAllFiveARone & \BMAllTwentyARone \\
Autoregression, order by BIC & \BMExOneARp & \BMExFiveARp & \BMExTwentyARp & \BMAllOneARp & \BMAllFiveARp & \BMAllTwentyARp \\
ARMA(1,1), unrestricted & \BMExOneARMA & \BMExFiveARMA & \BMExTwentyARMA & \BMAllOneARMA & \BMAllFiveARMA & \BMAllTwentyARMA \\
Local level & \BMExOneLL & \BMExFiveLL & \BMExTwentyLL & \BMAllOneLL & \BMAllFiveLL & \BMAllTwentyLL \\
State space model & \BMExOneSSM & \BMExFiveSSM & \BMExTwentySSM & \BMAllOneSSM & \BMAllFiveSSM & \BMAllTwentySSM \\
\midrule
\multicolumn{7}{@{}l}{\textit{Panel B: logarithmic score gain (nats)}}\\
Mean of estimation block & \BMExOneMeanLS & \BMExFiveMeanLS & \BMExTwentyMeanLS & \BMAllOneMeanLS & \BMAllFiveMeanLS & \BMAllTwentyMeanLS \\
First order autoregression & \BMExOneARoneLS & \BMExFiveARoneLS & \BMExTwentyARoneLS & \BMAllOneARoneLS & \BMAllFiveARoneLS & \BMAllTwentyARoneLS \\
Autoregression, order by BIC & \BMExOneARpLS & \BMExFiveARpLS & \BMExTwentyARpLS & \BMAllOneARpLS & \BMAllFiveARpLS & \BMAllTwentyARpLS \\
ARMA(1,1), unrestricted & \BMExOneARMALS & \BMExFiveARMALS & \BMExTwentyARMALS & \BMAllOneARMALS & \BMAllFiveARMALS & \BMAllTwentyARMALS \\
Local level & \BMExOneLLLS & \BMExFiveLLLS & \BMExTwentyLLLS & \BMAllOneLLLS & \BMAllFiveLLLS & \BMAllTwentyLLLS \\
State space model & \BMExOneSSMLS & \BMExFiveSSMLS & \BMExTwentySSMLS & \BMAllOneSSMLS & \BMAllFiveSSMLS & \BMAllTwentySSMLS \\
\midrule
\multicolumn{7}{@{}l}{\textit{Panel C: loss of each rival relative to the state space model, ex ante set (\% of $Q$)}}\\
Rival & \multicolumn{2}{c}{$h=1$} & \multicolumn{2}{c}{$h=5$} & \multicolumn{2}{c}{$h=20$} \\
\midrule
First order autoregression & \multicolumn{2}{c}{\BMExOneGainARone\ \BMExOneGainARoneCI} & \multicolumn{2}{c}{\BMExFiveGainARone\ \BMExFiveGainARoneCI} & \multicolumn{2}{c}{\BMExTwentyGainARone\ \BMExTwentyGainARoneCI} \\
Autoregression, order by BIC & \multicolumn{2}{c}{\BMExOneGainARp\ \BMExOneGainARpCI} & \multicolumn{2}{c}{\BMExFiveGainARp\ \BMExFiveGainARpCI} & \multicolumn{2}{c}{\BMExTwentyGainARp\ \BMExTwentyGainARpCI} \\
ARMA(1,1), unrestricted & \multicolumn{2}{c}{\BMExOneGainARMA\ \BMExOneGainARMACI} & \multicolumn{2}{c}{\BMExFiveGainARMA\ \BMExFiveGainARMACI} & \multicolumn{2}{c}{\BMExTwentyGainARMA\ \BMExTwentyGainARMACI} \\
Local level & \multicolumn{2}{c}{\BMExOneGainLL\ \BMExOneGainLLCI} & \multicolumn{2}{c}{\BMExFiveGainLL\ \BMExFiveGainLLCI} & \multicolumn{2}{c}{\BMExTwentyGainLL\ \BMExTwentyGainLLCI} \\
\bottomrule
\end{tabular*}
\end{table}

Proposition~\ref{prop:scalar} predicts that a frozen linear forecast removes the share $\widehat\kappa/2$ of the squared changes when the second moments are stable across blocks, and Supplementary Section~S2 compares predicted and realized fractions out of sample. United States equity funds attain the benchmark, with a median difference of \LBAllEqUSErr\ between realized and predicted fractions. Fixed income funds fall short by \LBAllFIErr, with an interval \LBAllFIErrCI\ that reaches zero. The shortfall is associated with shifts in the level of the premium between blocks, which a screen for stationarity on the estimation block does not anticipate.

The competitive comparison in Table~\ref{tab:benchmarks} places the state space model at the level of the best rivals and above the descriptions that ignore the transient component. In the ex ante set its median out of sample $R^2$ is \BMExOneSSM\% at one day, against \BMExOneARone\% for the first order autoregression and \BMExOneARp\% for the autoregression of higher order. Its loss is smaller than theirs by \BMExOneGainARone\% and \BMExOneGainARp\% of the mean squared change, with intervals that exclude zero and positive differences in \BMExOneGainARonePos\% and \BMExOneGainARpPos\% of the funds. The advantage persists at five days and narrows at twenty, and the logarithmic score orders the models in the same way. The unrestricted ARMA(1,1) model forecasts as well as the state space model at every horizon, with differences in its favour below one tenth of a percentage point of the mean squared change. This is expected, since the state space model is that ARMA model with its moving average coefficient restricted to $(-\phi,0]$ by Proposition~\ref{prop:noise}(c). The restriction costs nothing in forecasting and supplies the decomposition into persistent and transient components, which the unrestricted model does not provide. The local level model, which treats the persistent component as a random walk, is close at short horizons and falls behind at twenty days, where the correction of the persistent component matters, although that difference is not significant.

These gains measure the improvement of particular frozen forecasts over particular rivals in samples of \SPYEvalN\ observations. They are not estimates of the population excess $s^2/Q$ of Proposition~\ref{prop:scalar}, which bounds the improvement of the conditional mean over the linear forecast and which the model implies to be a median \LTExcessModel\ of the mean squared change in the full sample set. In the comparison with the frozen linear forecast reported in Supplementary Section~S2, the gain of the state space forecast in the ex ante set is a median \LXExGain\% with interval \LXExGainCI. It is concentrated in fixed income funds, at \LXExFIGain\%, and it is \LXRestGain\% in the funds outside the set. The selection on the estimation block therefore identifies where the transient component matters for forecasting.

\subsection{Currency parity deviations are almost entirely transient}\label{sec:fx}

The currency gaps are small, with a median absolute value of \FXMedAbs\,bp, and close to white noise at one lag. Their apparent speeds lie between \FXKappaMin\ and \FXKappaMax, with a median of \FXKappaMed, so Proposition~\ref{prop:scalar} predicts that about one half of their daily changes is predictable. With blocks of a decade the frozen linear forecast removes a median \FXReal\% of the squared changes against a predicted \FXPred\%, and realized and predicted fractions differ by between \FXErrMin\ and \FXErrMax\ across the \FXGaps\ gaps (Supplementary Section~S6). These differences are small, but no margin of equivalence was fixed before the comparison. A realized fraction close to one half is therefore consistent with the benchmark without establishing that the two coincide for every cross.

The test for a transient component rejects its absence for \FXLRBY\ gaps after control of the false discovery rate, and in the \FXSet\ gaps with an admissible persistent component the transient component accounts for at least \FXTransientLow\% of the mean squared daily change. The persistent component found in addition is small and very slow, with $\widehat\phi\geq0.99$ in \FXPhiEdge\ of the \FXSet\ gaps, at the edge of the range of the estimator. The KPSS test rejects stationarity around a level for \FXKPSS\ of the \FXGaps\ gaps. This component is therefore better read as a slowly drifting level, for instance a change in quoting conventions or in the source of a rate, than as a correction. The direct tests of $\mA_h=0$ do not reject at one or five days, with $p$ values of \CDFXNormOne\ and \CDFXNormFive. The circulation share of the linear predictable energy is \CDFXShare\%, and the upper confidence bound obtained by test inversion is \CCFXInvUB\% (Table~\ref{tab:circulation}). The currency gaps thus reproduce the pattern of the funds with a transient share close to one.

The positive control confirms that the procedure assigns known transient variance correctly. When white noise with the variance of each gap is added to the currency gaps, the procedure attributes a median of \PCFXOneRatio\ of the added variance to the transient component, with interquartile range \PCFXOneRatioIQR. For the funds of the full sample set the same experiment returns \PCFundsOneRatio, with \PCFundsOneRatioIQR, while the median latent coefficient of the funds changes by \PCFundsOneDPhi. The transient share therefore responds to known transient variance as it should. No such experiment can show, however, that the transient variance of the observed gaps has the origin that the model assigns to it.

\subsection{Large displacements last far longer than one lag implies}\label{sec:convergence}

\begin{figure}[t]
 \centering
 \includegraphics[width=\linewidth]{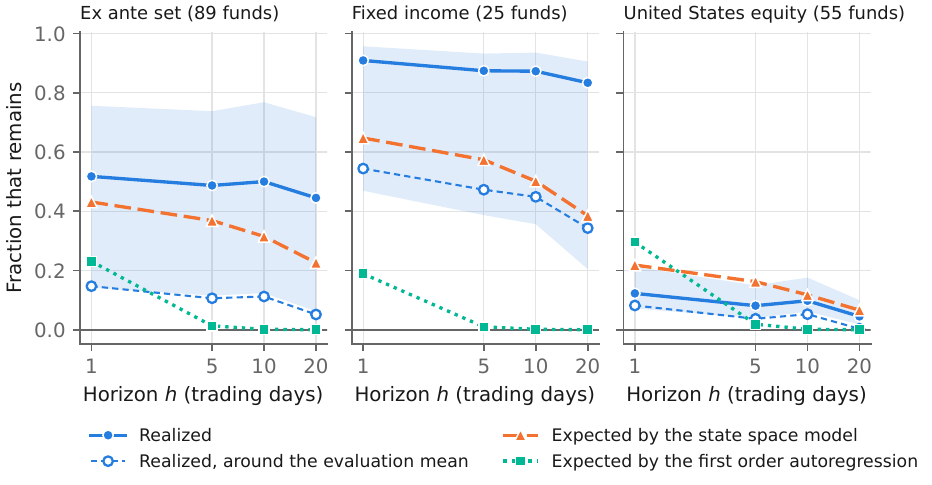}
 \caption{Persistence of large displacements in the evaluation block. A large displacement is a date on which the absolute deviation of the premium from the mean of the estimation block exceeds the 90th percentile of the estimation block. Fraction of the displacement that remains after $h$ days, measured as the ratio of the sum of products of remaining and initial deviations to the sum of squared initial deviations over all large displacements of the set. Realized fractions with 95\% intervals from resampling funds (band), and fractions expected by the state space model and by the first order autoregression with parameters from the estimation block. Open circles measure deviations from the mean of the evaluation block, a diagnostic that uses the evaluation block. The values are reported in Supplementary Section~S11.}\label{fig:convergence}
\end{figure}

A position that bets on the convergence of a gap is exposed to the persistence of the displacement it bets on, and the distinction between apparent and latent correction changes the assessment of that exposure by more than an order of magnitude. The first order autoregression fitted to the premiums implies a median half life of \CVHalfAR\ days for the ex ante set, so that a large displacement would be expected to have disappeared within a few days. The persistent component has a median half life of \CVHalfLatent\ days, with interquartile range \CVHalfLatentIQR. Figure~\ref{fig:convergence} shows which of the two is closer to what happened in the evaluation block. After five days a fraction of \CVFiveReal\ of a large displacement remained in the ex ante set, against \CVFiveSSM\ expected by the state space model and \CVFiveAR\ by the autoregression. The difference between the realized fraction and the autoregressive expectation has the interval \CVFiveDiffARCI, which excludes zero, and the difference with the state space expectation has the interval \CVFiveDiffSSMCI, which does not. After twenty days the realized and the state space fractions are \CVTwentyReal\ and \CVTwentySSM, whereas the autoregressive expectation is \CVTwentyARWord.

The realized persistence exceeds even the state space expectation, most clearly in fixed income funds, where \CVFITenReal\ of a large displacement remained after ten days against \CVFITenSSM\ expected. The diagnostic that measures deviations from the mean of the evaluation block locates the source of the excess. The realized fraction then falls to \CVMFITenReal\ for these funds and to \CVMTenReal\ for the ex ante set, close to the state space expectation of \CVMTenSSM. Part of what a convergence position would have experienced is therefore a shift in the level of the premium between the two blocks, which neither description anticipates. The remainder is the slow correction of the persistent component, which the state space description anticipates and the first order description misses entirely. In United States equity funds, whose persistent component is small, the realized fractions are low and both descriptions overstate them at one day.

\section{Discussion and conclusions}\label{sec:conclusion}

The predictability of a measured valuation gap mixes what stationarity requires, what the dynamics of the persistent gap add and what imperfect observation adds. The last of these acts on the other two instead of adding to them. For a single gap, stationarity requires that the linear forecast remove one half of the dependence at one lag from the squared changes, whatever the mechanism that keeps the gap stationary. For several gaps the predictable energy separates into this required part, a part due to the dispersion of correction speeds across directions and a part due to circulation. For diffusions the circulation is the sampled counterpart of the probability current, and a finite sampling interval may conceal it entirely. A transient component of the measured gap raises the apparent speed, raises the predictable fraction toward one half and contracts the dispersion and the circulation that remain visible, in the proportional case by the square of the signal share. It leaves unchanged the antisymmetric lagged covariance itself and the shape of the profile of dependence across horizons. The measured system can therefore become more predictable at the moment at which its dynamics become harder to identify. What remains informative is the profile across horizons, the absolute antisymmetric covariance and observations external to the gap.

The daily premiums of ETFs display this situation clearly. Read at one lag, they appear to be corrected within a day. Almost all of their daily variation is transient, however, and the persistent component corrects with a half life of about two weeks. The decay of dependence across horizons out of sample follows the state space description and not the first order one, and large displacements persist far longer than the first order description implies. Observations that do not enter the estimation support the decomposition. Creations and redemptions respond to the persistent component and not to the transient one, and the transient component of funds that hold foreign securities moves with the domestic market on the same day, as the asynchrony of their net asset values requires. The currency parity deviations, whose daily discrepancies are likely to be short lived, are assigned almost entirely to the transient component, and noise of known variance added to either market is attributed to the transient component almost in full. In both markets the observed circulation is small and bounded from above by a few percent of the linear predictable energy, whereas its latent size is not determined. The controlled systems show that this indeterminacy is what samples of this length and signal shares of this size produce whatever the latent coupling.

Several limitations qualify these conclusions. The transient component is identified as the part of the gap that is white at the daily interval, and the data do not reveal whether it is an error in the indicative value, an effect of asynchronous sampling or a correction within the day. The identification relies on a single persistent component of first order. Such a model blends several persistent components into one speed, cannot distinguish a level that switches between regimes from slow correction, and fails when the transient component is itself autocorrelated. The conclusions therefore rest on the absence of the signature of that failure in the fund estimates and on their agreement with the external observations. The latent speed is also weakly identified when the mean of the premium is allowed to drift.

The data and the tests impose limits of their own. Stationarity is supported for fewer than half of the funds, and the persistence measured over two years includes shifts in the level of the premium that neither description anticipates. The test for a transient component is moderately oversized under heavy tailed innovations with clustered volatility, and the direct test of circulation is oversized for the United States equity components when their innovations are resampled jointly. The fund panel covers one provider and two years, the currency panel consists of related series from one vendor, and the cause of the discount of 26 June 2026 has not been identified. Intraday observations are the natural next step. They would allow the transient component to be resolved in time. They would also allow the circulation between related instruments to be measured at the resolution at which lead and lag relations are plausible, which is where the results on temporal resolution indicate that it should be sought.

\section*{Competing interests}
A.R.D. is employed by Miralta Finance Bank S.A. The views expressed are those of the authors and do not necessarily reflect those of their institutions. The authors declare that they have no other known competing financial interests or personal relationships that could have appeared to influence the work reported in this paper.

\section*{Funding}
This research did not receive any specific grant from funding agencies in the public, commercial, or not-for-profit sectors.

\section*{Data availability}
The inputs are the public histories of premiums and discounts, shares outstanding, net asset values and fund characteristics published by State Street Global Advisors \citep{StateStreetSPY2026}, in the machine readable form of a public archive pinned to one commit \citep{DaggerokSPDR2026}, and daily closing rates from Bloomberg for the currency gaps. The code that reproduces every estimate, simulation, table and figure of the paper and of its supplementary material, together with the State Street panels, is available from the authors upon request.

\clearpage
\appendix
\emergencystretch=2em
\section{Proofs and complements}\label{app:proofs}

This appendix contains the proofs of the statements of Section~\ref{sec:theory}, in the order in which they appear, and four complements to which the main text refers.

\medskip\noindent\textbf{Proof of Proposition~\ref{prop:scalar}.} By \eqref{eq:projection}, $P=\kappa^2V+s^2$, and $Q=2\kappa V$ by \eqref{eq:kappa}, so that $P/Q=\kappa/2+s^2/Q$. The linear predictor has coefficient $-\kappa$ and mean squared error $Q-\kappa^2V$, which gives the second statement.~\hfill$\square$

\medskip\noindent\textbf{Variance that changes over time.} Stationarity enters Proposition~\ref{prop:scalar} only through the equality of the variances at $t$ and $t+1$. If the mean $m$ is constant but the variance $V_t$ and the mean squared change $Q_t>0$ vary over time, the same expansion gives $2\E[(x_t-m)\mu_t]=V_{t+1}-V_t-Q_t$, and the Cauchy--Schwarz inequality then yields
\[
 \frac{\E[\mu_t^2]}{Q_t}\geq\frac{(Q_t-V_{t+1}+V_t)^2}{4V_tQ_t} ,
\]
which reduces to the bound $\kappa/2$ when the variance is constant. A gap whose variance grows over the period, as when a benchmark drifts away from the price, therefore requires less predictable correction. When the mean itself drifts, the expansion must be made around the path of the mean. The bound then applies to the gap only after an explicit adjustment for that path, with the uncertainty of the local moments taken into account.

\medskip\noindent\textbf{Proof of Theorem~\ref{thm:matrix}.} Conditioning gives $\E[m_tX_t^\top]=\mC$, so $h_t$ is orthogonal to $X_t$ and $\mP=\mC\mV^{-1}\mC^\top+\E[h_th_t^\top]$. The weighted trace of the first term is the squared Frobenius norm of $\mV^{-1/2}\mC\mV^{-1/2}$, whose symmetric part $-\tfrac12\mV^{-1/2}\mQ\mV^{-1/2}$ and antisymmetric part $\mV^{-1/2}\mA\mV^{-1/2}$ are orthogonal in the Frobenius inner product.~\hfill$\square$

\medskip\noindent\textbf{Proof of Corollary~\ref{cor:fraction}.} $\tr(\mV^{-1}\mQ)=2\tr\mK=2d\,\bar\kappa$ and $\tfrac14\|\mV^{-1/2}\mQ\mV^{-1/2}\|_F^2=\sum_i\lambda_i^2=d\,(\bar\kappa^2+v_\lambda)$. Insert both in \eqref{eq:energy}.~\hfill$\square$

\medskip\noindent\textbf{Bound on the circulation term.} The joint covariance matrix of $X_t$ and $X_{t+1}$ is positive semidefinite if and only if $\mQ-\mC\mV^{-1}\mC^\top\succeq0$, which in whitened coordinates reads $\mM\mM^\top\preceq2\mK$ with $\mM=\mV^{-1/2}\mC\mV^{-1/2}=-\mK+\tA$. The trace of this condition gives \eqref{eq:bound}. The first three terms of \eqref{eq:fraction} therefore sum to at most one, and the circulation term cannot exceed $1-\bar\kappa/2-v_\lambda/(2\bar\kappa)$.

\medskip\noindent\textbf{Proof of Theorem~\ref{thm:current}.} Integration by parts gives $\E[\psi X^\top]=-\mI$. Testing $\nabla\cdot(\rho u)=0$ against $x_ix_j$ gives $\mB+\mB^\top=0$, and testing it against $\log\rho$ gives $\E[u^\top \psi]=0$, so that expanding $f=\mD\psi+u$ yields $\E[f^\top\mD^{-1}f]=\tr(\mD\mJ)+\E[u^\top\mD^{-1}u]$. Since $\E[\psi X^\top]=-\mI$, $\E[r_\psi r_\psi^\top]=\mJ-\mV^{-1}$, and since $\E[uX^\top]=\mB$, $\E[r_u r_u^\top]=\E[uu^\top]-\mB\mV^{-1}\mB^\top$. Taking weighted traces gives \eqref{eq:current}, and the last two terms are nonnegative and vanish exactly under the stated conditions. For the linear drift $\mF=(-\mD+\mB)\mV^{-1}$ the Lyapunov equation $\mF\mV+\mV\mF^\top+2\mD=\mB+\mB^\top=0$ holds, and $\mF$ is similar to $\mV^{-1/2}(-\mD+\mB)\mV^{-1/2}$, whose symmetric part is negative definite, so that the process is stable.~\hfill$\square$

\medskip\noindent\textbf{Energy of the drift in continuous time.} In continuous time and at a fixed stationary density the energy of the drift has no upper bound. The example $\mV=\mD=\mI_2$ with $\mB$ equal to $b$ times the generator of rotations shows it, since by \eqref{eq:current} the energy is $2+2b^2$ for every $b$ under the same Gaussian density. By \eqref{eq:bound}, in contrast, the normalized circulation measured at a finite interval cannot exceed $\sum_i\lambda_i(2-\lambda_i)$. Proposition~\ref{prop:resolution} reconciles the two statements through the dependence of the measured circulation on the sampling interval.

\medskip\noindent\textbf{Proof of Proposition~\ref{prop:resolution}.} (a) Since $X_{t+h}-X_t=\int_t^{t+h}f(X_s)\,\dd s+\sqrt{2\mD}(W_{t+h}-W_t)$ and the increment of $W$ is independent of $X_t$, $\E[(X_{t+h}-X_t)X_t^\top]=\int_t^{t+h}\E[f(X_s)X_t^\top]\,\dd s$. The Lipschitz drift has linear growth, the process is continuous in mean square, and the integrand is therefore continuous at $s=t$, so that the limit is $\E[f(X)X^\top]=\mD\E[\psi X^\top]+\E[uX^\top]=-\mD+\mB$ by the proof of Theorem~\ref{thm:current}. The antisymmetric part of $\mGamma(h)-\mV$ is $\mA_h$ and its symmetric part is $-\tfrac12\mQ_h$. (b) Because $\mR$ is antisymmetric, $\mV=(\delta/\gamma)\mI$ solves $\mF\mV+\mV\mF^\top+2\delta\mI=0$, and $\mB=\tfrac12(\mF\mV-\mV\mF^\top)=(\delta\omega/\gamma)\mR$. Since $\mI$ and $\mR$ commute and $e^{\omega h\mR}=\cos(\omega h)\mI+\sin(\omega h)\mR$, $\mGamma(h)=e^{\mF h}\mV=(\delta/\gamma)e^{-\gamma h}[\cos(\omega h)\mI+\sin(\omega h)\mR]$, which gives \eqref{eq:ou-sampled}. The share follows from $\|\mK_h\|_F^2=2(1-e^{-\gamma h}\cos\omega h)^2$ and $\|\tA_h\|_F^2=2e^{-2\gamma h}\sin^2\omega h$.~\hfill$\square$

\medskip\noindent\textbf{Prediction from the history of the measured gap.} Proposition~\ref{prop:noise} has the following complement. In case (c) with $\sigma_n^2>0$, the best linear predictor of $y_{t+1}$ from the history $\{y_s\}_{s\leq t}$ gives weight $(\phi+\theta)(-\theta)^k\neq0$ to $y_{t-k}$ for every $k\geq0$ and has a strictly smaller mean squared error than the best linear predictor from $y_t$ alone, so that the predictable fraction of the changes of $y$ given its history exceeds $\kappa_y/2$. If in addition $(x_t,n_t)$ is Gaussian, this predictor is the conditional mean, which is then not a function of $y_t$ alone, and $y_t$ is not a Markov process.

\medskip\noindent\textbf{Proof of Proposition~\ref{prop:noise} and of its complement.} $\Var(y_t)=V+\sigma_n^2$ and $\E[(y_{t+1}-y_t)^2]=2\kappa V+2\sigma_n^2$, which give (a) by \eqref{eq:kappa} and (b) as the ratio $2\sigma_n^2/(2\kappa_y\Var(y_t))$. For (c), $\Cov(y_{t+k},y_t)=\phi^kV$ for $k\geq1$, and $(1-\phi L)y_t=\eta_t+n_t-\phi n_{t-1}$ has the autocovariances of a first order moving average with first autocovariance $-\phi\sigma_n^2$ and variance $\sigma_\eta^2+(1+\phi^2)\sigma_n^2$, where $\sigma_\eta^2=(1-\phi^2)V>0$. Its invertible representation has $\theta/(1+\theta^2)=-\phi\sigma_n^2/[\sigma_\eta^2+(1+\phi^2)\sigma_n^2]$, which is zero when $\sigma_n^2=0$ and otherwise negative and smaller in absolute value than $\phi/(1+\phi^2)$, so that $-\phi<\theta<0$ because $u\mapsto u/(1+u^2)$ is increasing on $(-1,1)$. For the complement, inverting the moving average gives the projection on the history, $\sum_{k\geq0}(\phi+\theta)(-\theta)^k y_{t-k}$ after centering, whose weights are all different from zero. Because the innovation variance is positive, no lagged value is a linear combination of the others, so this projection is not a multiple of $y_t$ and the projection on $y_t$ alone has a strictly larger error. Conditional means of jointly Gaussian variables are linear projections, and a Gaussian variable that is a function of $y_t$ is a multiple of $y_t$, which excludes the Markov property.~\hfill$\square$

\medskip\noindent\textbf{Proof of Proposition~\ref{prop:imperfect}.} (a) Because $\varepsilon_t$ is white and uncorrelated with $X$, $\mGamma_Y(k)=\mGamma_X(k)$ for $k\geq1$ and $\mV_Y=\mV_X+\mN$, so that $\mC_Y=\mGamma_Y(1)-\mV_Y=\mC_X-\mN$, $\mQ_Y=-(\mC_Y+\mC_Y^\top)=\mQ_X+2\mN$, and $\mA_Y=\mA_X$ because $\mN$ is symmetric. (b) Since $\mV_X^{1/2}$ is symmetric, $\mT\tA_X\mT^\top=\mV_Y^{-1/2}\mA_X\mV_Y^{-1/2}=\tA_Y$, and $\mT\mT^\top=\mV_Y^{-1/2}\mV_X\mV_Y^{-1/2}\preceq\mI$ because $\mV_X\preceq\mV_Y$, and $\|\mT\tA_X\mT^\top\|_F\leq\|\mT\|_2^2\|\tA_X\|_F$. (c) Here $\mV_Y=\mV_X/a$, so $\mK_Y=\tfrac12a\mV_X^{-1/2}(\mQ_X+2\nu\mV_X)\mV_X^{-1/2}=a\mK_X+a\nu\mI$ with $a\nu=1-a$, and $\tA_Y=a\tA_X$. The eigenvalues of $\mK_Y$ are $a\lambda_i+1-a$. (d) Insert (c) in $S_Y=E_A(Y)/[d(\bar\kappa_Y^2+v_{\lambda,Y})+E_A(Y)]$ and divide by $a^2$. The term $(1-a)/a$ decreases in $a$ and $\bar\kappa_X+(1-a)/a>0$, so the denominator decreases in $a$, and $\bar\kappa_Y\geq1-a$ gives the bound. As $a\to0$, $\bar\kappa_Y\to1$ while $v_{\lambda,Y}$ and $E_A(Y)$ vanish, so the fraction of Corollary~\ref{cor:fraction} without residual tends to one half. (e) $\mGamma_Y(k)=\mGamma_X(k)=\mPhi^k\mV_X$ for $k\geq1$, and the stated products reduce to $\mV_X$ and $\mPhi$.~\hfill$\square$

\medskip\noindent\textbf{Proof of Proposition~\ref{prop:horizon}.} (a) $\Cov(y_{t+h},y_t)=\Cov(x_{t+h},x_t)$ for $h\geq1$ and $\Var(y_t)=V/a$, so that $\rho_y(h)=a\rho_x(h)$. As in Proposition~\ref{prop:scalar}, $\E[(y_{t+h}-y_t)^2]=2\Var(y_t)\kappa_y(h)$ and $\Cov(y_{t+h}-y_t,y_t)=-\Var(y_t)\kappa_y(h)$, which give the $R^2$, and the white component contributes $2\sigma_n^2=2(1-a)\Var(y_t)$ to the mean squared change. (b) follows from $\rho_x(h)=\phi^h$ and from $\rho_y(1)=a\phi$.~\hfill$\square$

\emergencystretch=0pt

\clearpage
\phantomsection
\pdfbookmark[0]{Supplementary material}{supplementary}
\begin{center}
{\Large\bfseries Supplementary material}
\end{center}
\suppressfloats[t]
\bigskip

\setcounter{section}{0}
\setcounter{table}{0}
\setcounter{figure}{0}
\setcounter{equation}{0}
\renewcommand{\thesection}{S\arabic{section}}
\renewcommand{\thetable}{S\arabic{table}}
\renewcommand{\thefigure}{S\arabic{figure}}
\renewcommand{\theequation}{S\arabic{equation}}
\renewcommand{\theHsection}{S\arabic{section}}
\renewcommand{\theHtable}{S\arabic{table}}
\renewcommand{\theHfigure}{S\arabic{figure}}
\renewcommand{\theHequation}{S\arabic{equation}}

This supplement reports the results that the main text summarizes. Section~S1 describes the SPDR S\&P 500 ETF Trust and the date of 26 June 2026, Section~S2 the examination of the linear benchmark out of sample, Section~S3 the robustness of the transient component, Section~S4 the bootstrap tests of circulation under first order and higher order null models and their power, Section~S5 the controlled systems at every sample size and dimension, Section~S6 the currency gaps gap by gap, Section~S7 the models with drifting and shifting means, Section~S8 the size and power of the test for a transient component, Section~S9 the calibration of circulation inference, Section~S10 the complete specification of the procedures and experiments, and Section~S11 the values shown in Figs.~3 and~7 of the main text. Propositions, theorems, equations and tables of the main text are cited by their numbers in the main text.

\section{SPY and the date of 26 June 2026}\label{ssec:spy}

\begin{figure}[t]
 \centering
 \includegraphics[width=.80\linewidth]{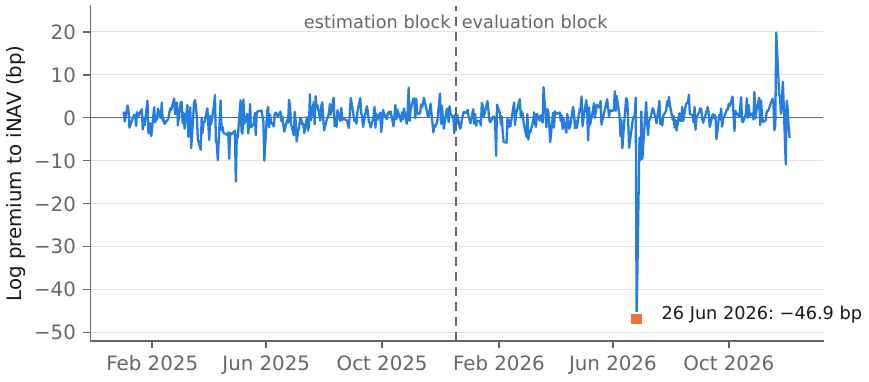}
 \caption{Log premium of the SPY closing midpoint to the indicative net asset value. The dashed line separates the estimation block from the evaluation block. The square marks the largest observation.}\label{sfig:spy}
\end{figure}

\begin{table}[t]
\caption{Correction speed and frozen out of sample forecasts of the SPY log premium. Panel A reports $\widehat\kappa=1-\widehat\phi$ with 95\% stationary bootstrap intervals. Panel B reports the root mean squared error (RMSE) and mean absolute error (MAE) in basis points, $R^2_{\mathrm{OS}}$ of the main text, Eq.~(19) with and without the two forecast rows in which 26 June 2026 is the outcome or the lagged value, the squared error gain over the linear forecast as a share of the mean squared gap change $Q$, and the one sided bootstrap $p$ value of that gain.}\label{stab:spy}
\small\setlength{\tabcolsep}{2pt}\begin{tabular*}{\linewidth}{@{\extracolsep{\fill}}lcccccc@{}}
\toprule
\multicolumn{7}{@{}l}{\textit{Panel A: correction speed per day}}\\
 & $\widehat\kappa$ & 95\% interval & $\widehat\kappa/2$ & & & \\
\midrule
Estimation block & \SPYKappaTrain & [\SPYKappaTrainLo, \SPYKappaTrainHi] & \TOPredRtwo & & & \\
Full sample & \SPYKappaFull & [\SPYKappaFullLo, \SPYKappaFullHi] & \TOHalfKappaFull & & & \\
Full sample without 26 June 2026 & \TOKappaNoOut & -- & \TOHalfKappaNoOut & & & \\
\midrule
\multicolumn{7}{@{}l}{\textit{Panel B: evaluation block, coefficients frozen}}\\
Forecast & RMSE & MAE & $R^2_{\mathrm{OS}}$ (\%) & $R^2_{\mathrm{OS}}$ (\%), & Gain over & $p$ \\
 & & & & without 26 June & linear (\% of $Q$) & \\
\midrule
No change & \SPYRMSERW & \SPYMAERW & 0.0 & 0.0 & -- & -- \\
Immediate parity & \TOParRMSE & \TOParMAE & \TOParRtwo & \TOParRtwoNoOut & \TOParExcess & \TOParP \\
Linear & \TOLinRMSE & \TOLinMAE & \TOLinRtwo & \TOLinRtwoNoOut & -- & -- \\
Autoregression of second order & \TOARtwoRMSE & \TOARtwoMAE & \TOARtwoRtwo & \TOARtwoRtwoNoOut & \TOARtwoExcess & \TOARtwoP \\
\bottomrule
\end{tabular*}
\end{table}

The SPDR S\&P 500 ETF Trust (SPY), the largest fund of the panel, illustrates the quantities involved (Fig.~\ref{sfig:spy}, Table~\ref{stab:spy}). Its estimated correction speed is $\widehat\kappa=\SPYKappaTrain$ per day in the estimation block and \SPYKappaFull\ in the full sample, the augmented Dickey--Fuller statistic of $\TOADF$ rejects a unit root, and both bootstrap intervals include one, so that at one lag the gap cannot be distinguished from white noise around its mean, although the first order rank autocorrelation of \TORankRho, with interval [\TORankLo, \TORankHi], indicates mild persistence in the center of the distribution. The frozen linear forecast removes \TORealRtwo\ of the squared gap changes in the evaluation block, against a predicted value of $\widehat\kappa/2=\TOPredRtwo$, the forecast of immediate parity implied by $\kappa=1$ performs equally well, and the autoregression of second order adds \TOARtwoExcess\% of the mean squared change with a $p$ value of \TOARtwoP, so that this fund lies in the white noise corner of Proposition~1 of the main text and by itself identifies no mechanism of correction.

The largest observation of the SPY series, $\SPYLargestGap$ bp on 26 June 2026, accounts for \TOOutShareParity\ of the squared error of the parity forecast in the evaluation block, and the panel shows that it is not specific to this fund, since on that day \CSEventN\ funds have a gap more than five robust standard deviations away from their median, including \CSEventUSShare\ of the United States equity funds against \CSEventIntShare\ of the international equity funds and \CSEventFIShare\ of the fixed income funds, with a median gap of $\CSEventUSMed$ bp among the former. The observation is contained in the files of the provider, and for SPY the fund page reports a midpoint of \$729.16 and a closing price of \$728.99 on that date \citep{StateStreetSPY2026} against a net asset value of \$732.59, which fell by 0.05\% on the day in line with the S\&P 500 index \citep{Reuters2026}. The discount is therefore a property of the closing prices whose cause we have not identified. The date coincides with the day on which the June 2026 reconstitution of the Russell US indexes took effect \citep{FTSERussell2026}, but the reconstitution day of the previous year, 27 June 2025, shows nothing comparable, with a gap of \CSPrevEventSpy\ bp for SPY and only \CSPrevEventUSShare\ of the United States equity funds beyond five robust standard deviations. For this reason the date is retained in the main results, and every result is also reported with that date treated as a missing observation.

\section{The linear benchmark out of sample}\label{ssec:benchmark}

\begin{figure}[t]
 \centering
 \includegraphics[width=.60\linewidth]{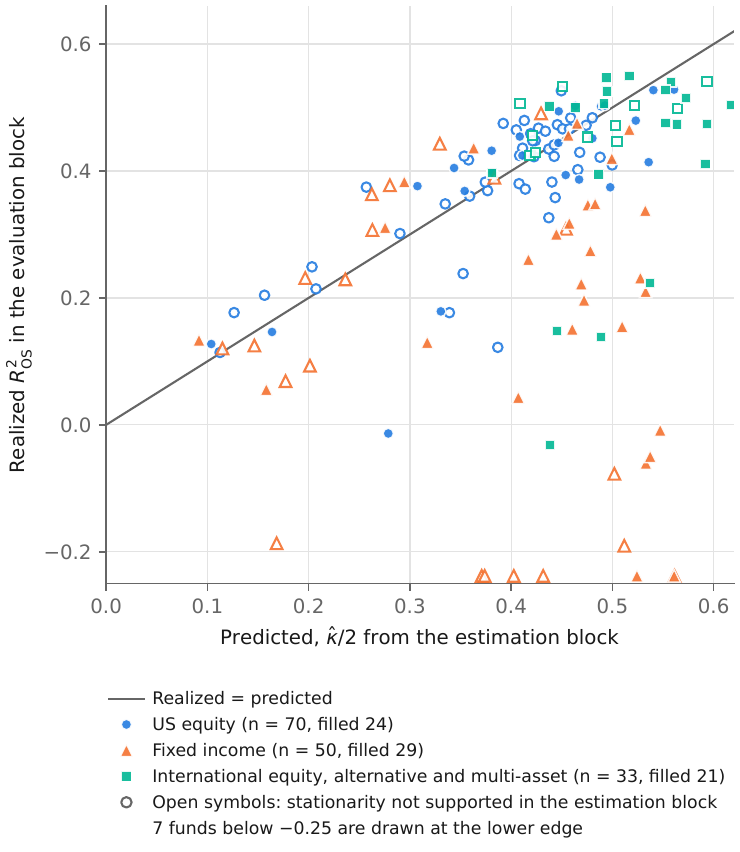}
 \caption{Realized out of sample predictable fraction of gap changes for the frozen linear forecast against the benchmark $\widehat\kappa/2$ predicted from the estimation block (Proposition~1 of the main text), for \CSFunds\ funds. Filled symbols are the \CSExAnteN\ funds compatible with stationarity in the estimation block.}\label{sfig:benchmark}
\end{figure}

\begin{table}[t]
\caption{The linear benchmark out of sample in four universes: all funds, funds compatible with stationarity in the estimation block, and both without the transitions that involve 26 June 2026. Rank correlation and Theil--Sen slope between the predicted fraction $\widehat\kappa/2$ and the realized $R^2_{\mathrm{OS}}$ across funds, with 95\% basic bootstrap intervals in brackets, and median fund level difference between realized and predicted for all funds of the universe, for United States equity funds and for fixed income funds, with 95\% percentile intervals. Synchronized bootstrap with \CSBoot\ replications.}\label{stab:universes}
\setlength{\tabcolsep}{2pt}
\small\setlength{\tabcolsep}{2pt}\begin{tabular*}{\linewidth}{@{\extracolsep{\fill}}lcccccc@{}}
\toprule
Universe & Funds & Rank & Slope & \multicolumn{3}{c}{Median difference, realized minus predicted} \\
 & & correlation & & All & US equity & Fixed income \\
\midrule
All funds & \LBAllN & \LBAllSpearman & \LBAllSlope & \LBAllErr & \LBAllEqUSErr & \LBAllFIErr \\
 & & \LBAllSpearmanBasic & \LBAllSlopeBasic & \LBAllErrCI & \LBAllEqUSErrCI & \LBAllFIErrCI \\
Compatible with stationarity & \LBExN & \LBExSpearman & \LBExSlope & \LBExErr & \LBExEqUSErr & \LBExFIErr \\
 & & \LBExSpearmanBasic & \LBExSlopeBasic & \LBExErrCI & \LBExEqUSErrCI & \LBExFIErrCI \\
All funds, without 26 June & \LBNoEvN & \LBNoEvSpearman & \LBNoEvSlope & \LBNoEvErr & \LBNoEvEqUSErr & \LBNoEvFIErr \\
 & & \LBNoEvSpearmanBasic & \LBNoEvSlopeBasic & \LBNoEvErrCI & \LBNoEvEqUSErrCI & \LBNoEvFIErrCI \\
Compatible, without 26 June & \LBExNoEvN & \LBExNoEvSpearman & \LBExNoEvSlope & \LBExNoEvErr & \LBExNoEvEqUSErr & \LBExNoEvFIErr \\
 & & \LBExNoEvSpearmanBasic & \LBExNoEvSlopeBasic & \LBExNoEvErrCI & \LBExNoEvEqUSErrCI & \LBExNoEvFIErrCI \\
\bottomrule
\end{tabular*}
\end{table}

Proposition~1 of the main text is an identity in population, and its examination out of sample tests whether the second moments of a fund are stable across the two blocks. Across all funds the rank correlation between predicted and realized fractions is \LBAllSpearman, with percentile interval \LBAllSpearmanCI\ and basic interval \LBAllSpearmanBasic, and the Theil--Sen slope is \LBAllSlope, with percentile interval \LBAllSlopeCI\ and basic interval \LBAllSlopeBasic\ (Fig.~\ref{sfig:benchmark}, Table~\ref{stab:universes}). The bootstrap distribution of the slope is centered at \LBAllSlopeBootMed, below the sample value, as expected when the regressor is itself estimated, and a slope of one is excluded by the percentile interval but not by the basic interval, so that the data do not decide whether realized and predicted fractions move one for one. The restriction to the \LBExN\ funds that are compatible with stationarity in the estimation block does not improve the agreement, since the slope becomes \LBExSlope\ with basic interval \LBExSlopeBasic\ and the median difference between realized and predicted fractions is \LBExErr\ against \LBAllErr\ for all funds.

The results differ markedly between groups, since the benchmark is attained for United States equity funds in both universes, with median differences of \LBAllEqUSErr\ and \LBExEqUSErr\ and intervals that include zero, whereas for fixed income funds the realized fraction falls short of the predicted one by \LBAllFIErr\ for all of them and by \LBExFIErr\ for the \CSFIExN\ compatible ones, although the corresponding intervals, \LBAllFIErrCI\ and \LBExFIErrCI, are wide and reach zero. The data therefore indicate a failure of the benchmark for fixed income funds without establishing it at the 95\% level, a screen for stationarity applied in advance does not reduce the shortfall, and the exclusion of 26 June 2026 does not change these conclusions (Table~\ref{stab:universes}). The gain of the autoregression of second order points to dynamics beyond one lag, since the Clark--West test rejects for \CSCWBY\ funds at a false discovery rate of 10\%, of which \CSFIBY\ are fixed income funds, for \CSCWBYExAnte\ funds when the test is confined to the compatible universe, and for \CSCWBYNoEvent\ without 26 June. A classification made after the fact locates the failures, because the \CSShiftedN\ funds whose mean premium moves between blocks by more than one half of a standard deviation of the estimation block have a median difference of \CSShiftedErr, against \CSStableErr\ for the other \CSStableN, but this classification uses the evaluation block and is descriptive only. The conclusion supported by the evidence is that frozen linear forecasts attain $\kappa/2$ for the funds whose gaps are closest to white noise and tend to fall short for fixed income funds, for reasons that become visible afterwards as shifts in the level of the premium and that tests of stationarity on the estimation block do not anticipate.

\begin{table}[t]
\caption{Out of sample evaluation of the state space forecast against the frozen linear forecast at one day, with forecasts and sets frozen at the end of the estimation block: median gain as a share of the mean squared change $Q$ and share of funds with a positive gain, both with 95\% intervals from a synchronized bootstrap of the evaluation dates, share of funds with a Clark--West $p$ value below 5\%, number of Benjamini--Yekutieli rejections at 10\% within the family named in the row or, for subsets of the ex ante set, the number of the ex ante rejections that fall in the subset, and share of funds in which the state space forecast also beats the autoregression of second order. Groups with fewer than five funds in the set are not shown separately.}\label{stab:lx}
\footnotesize\setlength{\tabcolsep}{1.5pt}
\begin{tabular*}{\linewidth}{@{\extracolsep{\fill}}lcccccc@{}}
\toprule
Set & Funds & Gain (\% of $Q$) & Positive (\%) & Clark--West & Rejected, & Beats second \\
 & & [95\% interval] & [95\% interval] & $p<0.05$ (\%) & 10\% FDR & order (\%) \\
\midrule
Ex ante set & \LXExN & \LXExGain\ \LXExGainCI & \LXExPos\ \LXExPosCI & \LXExCW & \LXExBY & \LXExVsARtwo \\
\quad US equity & \LXExEqUSN & \LXExEqUSGain\ \LXExEqUSGainCI & \LXExEqUSPos\ \LXExEqUSPosCI & \LXExEqUSCW & \LXExEqUSBY & \LXExEqUSVsARtwo \\
\quad Fixed income & \LXExFIN & \LXExFIGain\ \LXExFIGainCI & \LXExFIPos\ \LXExFIPosCI & \LXExFICW & \LXExFIBY & \LXExFIVsARtwo \\
\quad Alternative, multi-asset & \LXExAltN & \LXExAltGain\ \LXExAltGainCI & \LXExAltPos\ \LXExAltPosCI & \LXExAltCW & \LXExAltBY & \LXExAltVsARtwo \\
\quad Compatible with stationarity & \LXExStatN & \LXExStatGain\ \LXExStatGainCI & \LXExStatPos\ \LXExStatPosCI & \LXExStatCW & \LXExStatBY & \LXExStatVsARtwo \\
\quad Without 26 June & \LXExNoEvN & \LXExNoEvGain\ \LXExNoEvGainCI & \LXExNoEvPos\ \LXExNoEvPosCI & \LXExNoEvCW & \LXExNoEvBY & \LXExNoEvVsARtwo \\
All other funds & \LXRestN & \LXRestGain\ \LXRestGainCI & \LXRestPos\ \LXRestPosCI & \LXRestCW & \LXRestBY & \LXRestVsARtwo \\
All funds, no selection & \LXEveryN & \LXEveryGain\ \LXEveryGainCI & \LXEveryPos\ \LXEveryPosCI & \LXEveryCW & \LXEveryBY & \LXEveryVsARtwo \\
\bottomrule
\end{tabular*}
\end{table}

Table~\ref{stab:lx} evaluates the \LTExFunds\ funds of the ex ante set, for which neither the choice of the funds nor any parameter uses the evaluation block. The frozen forecast of the state space model improves on the frozen linear forecast in \LXExPos\% of them, with a median gain of \LXExGain\% of the mean squared change and a 95\% interval of \LXExGainCI, the Clark--West test has a $p$ value below 0.05 in \LXExCW\% of the funds and rejects for \LXExBY\ after the control of the false discovery rate, and the state space forecast also improves on the autoregression of second order in \LXExVsARtwo\% of the funds. The gain is concentrated in fixed income funds, with \LXExFIGain\% against \LXExEqUSGain\% for United States equity funds, it amounts to \LXExStatGain\% with interval \LXExStatGainCI\ among the \LXExStatN\ funds of the set that are compatible with stationarity in the estimation block, and it is \LXExNoEvGain\% with \LXExNoEvPos\% of positive gains when the transitions that involve 26 June are removed. By comparison, the median gain is \LXRestGain\% in the \LXRestN\ funds outside the set and \LXEveryGain\% with interval \LXEveryGainCI\ over all \LXEveryN\ funds without any selection. This gain is the improvement of one frozen forecast over another in a finite evaluation block and not an estimate of the population excess $s^2/Q$ of Proposition~1 of the main text, which bounds the improvement of the conditional mean over the linear forecast and which the fitted models imply to be a median \LTExcessModel\ of the mean squared change, a value of the same order as the realized gain. It should be emphasized that the model identifies a component that is white at the daily frequency and that the data do not reveal its nature, because errors in the indicative net asset value, asynchronous sampling of the price and of the basket, deviations that are corrected within the day and other dynamics of short duration that the model omits all produce the same daily signature.

\section{Robustness of the transient component}\label{ssec:robust}

\begin{table}[t]
\caption{Robustness of the transient component for the \RTFunds\ funds of the full sample set. Medians across funds of the share of the mean squared daily change that is transient, of the latent correction speed and of the apparent correction speed. One persistent component: the model of Proposition~3(c) of the main text on the full sample, as in Table~4 of the main text. Two persistent components: two independent first order components and a white component, for the funds whose estimates map into admissible components, with the transient share defined as the share of the white component and of components with coefficients below one half in absolute value, and the latent speed referring to the slower component. Halves and quarters: the model of Proposition~3(c) of the main text estimated in each window with its own mean, with the transient share set to zero where the model is not admissible and the latent speed computed over the admissible funds.}\label{stab:robust}
\setlength{\tabcolsep}{2pt}
\small\setlength{\tabcolsep}{2pt}\begin{tabular*}{\linewidth}{@{\extracolsep{\fill}}lccccc@{}}
\toprule
Specification and window & Observations & Admissible (\%) & Transient share (\%) & Latent speed & Apparent speed \\
\midrule
One persistent component & \SPYN & 100 & \LTAllTransient & \LTAllLatent & \LTAllApparent \\
Two persistent components & \SPYN & \RTAdmPct & \RTDaily & \RTSlow & -- \\
First half & \RTHalfN & \RTHAAdm & \RTHATrans & \RTHALatent & \RTHAApparent \\
Second half & \RTHalfN & \RTHBAdm & \RTHBTrans & \RTHBLatent & \RTHBApparent \\
First quarter & \RTQuarterN & \RTQAAdm & \RTQATrans & \RTQALatent & \RTQAApparent \\
Second quarter & \RTQuarterN & \RTQBAdm & \RTQBTrans & \RTQBLatent & \RTQBApparent \\
Third quarter & \RTQuarterN & \RTQCAdm & \RTQCTrans & \RTQCLatent & \RTQCApparent \\
Fourth quarter & \RTQuarterN & \RTQDAdm & \RTQDTrans & \RTQDLatent & \RTQDApparent \\
\bottomrule
\end{tabular*}
\end{table}

The approximation is examined with the two alternative specifications of Section~S10, whose results for the \RTFunds\ funds of the full sample set are reported in Table~\ref{stab:robust}. The model with two persistent components is preferred by the Bayesian information criterion in \RTBIC\ of these funds, and its estimates map into admissible components in \RTAdm, the others having complex autoregressive roots or a negative implied variance. In the admissible funds the white component accounts for a median \RTWhite\% of the mean squared change and the share that is transient at the daily frequency is \RTDaily\%, against \RTOne\% for the same funds under the specification with one persistent component, it exceeds one half in \RTAboveHalf\% of them, and the slower persistent component corrects at a median \RTSlow\ per day, so that a second persistent component reduces the transient share somewhat without altering the conclusion that it accounts for most of the daily variation. Estimation within windows leads to the same conclusion, since in the two halves of the sample, each with \RTHalfN\ observations and its own mean, the median transient share is \RTHATrans\% and \RTHBTrans\% and the median latent speed is \RTHALatent\ and \RTHBLatent, while in the four quarters, with \RTQuarterN\ observations each, the median transient share lies between \RTQTransLo\% and \RTQTransHi\%, the model is admissible for between \RTQAdmLo\% and \RTQAdmHi\% of the funds, and the median latent speed rises to between \RTQLatentLo\ and \RTQLatentHi. These higher latent speeds are consistent both with the downward bias of autoregressive coefficients estimated from short samples and with a contribution of shifts in the level of the gap to the persistence measured over the full sample, two explanations that the data do not separate, but in every window the latent speed remains far below the apparent speed and the transient component remains the larger part of the daily variation.

\begin{table}[t]
\caption{Uncertainty of the medians of Table~4, Panel~B, of the main text, for the \MBFunds\ funds of the full sample set under three resampling schemes, each with \MBReps\ replications in which the state space model is estimated again for every fund. Innovations: the standardized prediction errors one step ahead of each fitted model are resampled with the same dates for all funds and the series are rebuilt from the fitted model. Gaussian: parametric simulation of each fitted model, independent across funds. Block: synchronized stationary bootstrap of the observed series with an expected block length of \MBBlock\ days. Median of the bootstrap distribution and 95\% percentile and basic intervals of the median latent speed, percentile intervals of the median apparent speed and of the median transient share, and median fund level standard error of the latent speed. The set of funds is held fixed.}\label{stab:bootstrap}
\setlength{\tabcolsep}{2pt}
\small\setlength{\tabcolsep}{2pt}\begin{tabular*}{\linewidth}{@{\extracolsep{\fill}}lcccccc@{}}
\toprule
Scheme & \multicolumn{3}{c}{Median latent speed (estimate \LTAllLatent)} & Median apparent & Transient & Fund level \\
 & Center & Percentile & Basic & speed & share & s.e. \\
\midrule
Innovations (model based) & \MBLatentBootMed & \MBLatentCI & \MBLatentBasic & \MBApparentCI & \MBTransientCI & \MBSEMed \\
Gaussian (parametric) & \MBGaussLatentBootMed & \MBGaussLatentCI & \MBGaussLatentBasic & \MBGaussApparentCI & \MBGaussTransientCI & \MBGaussSEMed \\
Block (observed series) & \MBBlockLatentBootMed & \MBBlockLatentCI & \MBBlockLatentBasic & \MBBlockApparentCI & \MBBlockTransientCI & \MBBlockSEMed \\
\bottomrule
\end{tabular*}
\end{table}

Table~\ref{stab:bootstrap} compares the three resampling schemes of Section~S10 and shows that a block bootstrap of the observed series is biased in this problem, because the junction of blocks interrupts persistence, and its distribution of the median latent speed is centered at \MBBlockLatentBootMed, with a percentile interval that excludes the estimate. The two schemes that resample from the fitted state space model do not have this defect, and the scheme based on the prediction errors with synchronized dates, which preserves the dependence between funds, is taken as the reference. Its percentile interval, \MBLatentCI, contains the estimate, while its center of \MBLatentBootMed\ lies above the estimate and reveals a bias of the maximum likelihood estimator in samples of \SPYN\ observations, whose bootstrap estimate has a median of \MBBiasMed\ across funds, so that the basic interval, which corrects for the bias, is \MBLatentBasic\ and the latent speed is more likely to be overstated than understated by its estimate. Under every scheme and with either interval the median latent speed lies far below the median apparent speed, whose intervals lie entirely above 0.7, the interval for the transient share is \MBTransientCI, and that for the median ratio of apparent to latent speed is \MBRatioCI. Individual funds are measured much less precisely than the medians, since the median bootstrap standard error of a latent speed is \MBSEMed, larger than the estimate itself, because in some replications the transient component is not found and the latent speed is then estimated at the apparent one. This imprecision is concentrated where the apparent speed is close to one and the persistent component carries little of the variance, the median standard error being \MBFastSE\ for the \MBFastN\ funds with an apparent speed of 0.8 or more and \MBSlowSE\ for the other \MBSlowN, and the 95\% bootstrap interval for the difference between apparent and latent speed excludes zero in \MBDiffExcl\ of the funds.

\section{Bootstrap tests of circulation}\label{ssec:circ}

The tests in this section use the antisymmetric energy of the main text as statistic and simulate its distribution under null models without circulation. The first order null is a vector autoregression whose coefficient is built from the symmetric part of the sample lag one matrix only, with its residual vectors resampled jointly. The higher order null is formed, in the eigenbasis of the symmetric part of the whitened lag one matrix, by univariate autoregressions with orders up to five chosen by the Bayesian information criterion, driven by innovations that are uncorrelated across coordinates at all leads and lags and resampled either separately for each coordinate or as decorrelated vectors on common dates. All cross covariances of this model vanish, so that it is reversible at second order, while each coordinate retains its own dynamics. In the synthetic design for power the data are generated by vector autoregressions with identity covariance, a common speed and an antisymmetric coupling, and in the calibrated design each family is given an antisymmetric coupling of known size in addition to its fitted symmetric dynamics and its own residuals.

\begin{table}[t]
\caption{Rejection rates (\%) of the circulation test at the nominal 5\% level, by the share of the linear predictable energy that is due to circulation in the data generating process. Panel A: first order vector autoregressions with identity covariance, common speed $\kappa$ and antisymmetric coupling, the discrete time counterpart of the Ornstein--Uhlenbeck family of Proposition~2 of the main text, with Gaussian innovations, dimension $d$ and $T$ observations. Panel B: for each family of Table~3 of the main text, the fitted model without circulation, with its own residual vectors, perturbed by an antisymmetric coupling scaled to the stated share, with $T=\SPYN$. \PWMC\ simulated samples per cell and \PWBoot\ bootstrap replications per test. The column for a share of zero is the size of the test.}\label{stab:power}
\setlength{\tabcolsep}{2pt}
\small\setlength{\tabcolsep}{2pt}\begin{tabular*}{\linewidth}{@{\extracolsep{\fill}}lcccccc@{}}
\toprule
 & \multicolumn{6}{c}{Share of circulation (\%)} \\
Design & 0 & 0.5 & 1 & 2 & 5 & 10 \\
\midrule
\multicolumn{7}{@{}l}{\textit{Panel A: synthetic}}\\
$d=5$, $\kappa=0.9$, $T=252$ & \PWFiveFastZero & \PWFiveFastHalf & \PWFiveFastOne & \PWFiveFastTwo & \PWFiveFastFive & \PWFiveFastTen \\
$d=5$, $\kappa=0.3$, $T=252$ & \PWFiveSlowZero & \PWFiveSlowHalf & \PWFiveSlowOne & \PWFiveSlowTwo & \PWFiveSlowFive & \PWFiveSlowTen \\
$d=11$, $\kappa=0.9$, $T=252$ & \PWElevenFastZero & \PWElevenFastHalf & \PWElevenFastOne & \PWElevenFastTwo & \PWElevenFastFive & \PWElevenFastTen \\
$d=11$, $\kappa=0.3$, $T=252$ & \PWElevenSlowZero & \PWElevenSlowHalf & \PWElevenSlowOne & \PWElevenSlowTwo & \PWElevenSlowFive & \PWElevenSlowTen \\
$d=5$, $\kappa=0.9$, $T=1008$ & \PWFiveFastLongZero & \PWFiveFastLongHalf & \PWFiveFastLongOne & \PWFiveFastLongTwo & \PWFiveFastLongFive & \PWFiveFastLongTen \\
$d=5$, $\kappa=0.3$, $T=1008$ & \PWFiveSlowLongZero & \PWFiveSlowLongHalf & \PWFiveSlowLongOne & \PWFiveSlowLongTwo & \PWFiveSlowLongFive & \PWFiveSlowLongTen \\
\midrule
\multicolumn{7}{@{}l}{\textit{Panel B: calibrated to the families of Table~3 of the main text}}\\
Select Sector funds & \PWCalSecZero & -- & \PWCalSecOne & \PWCalSecTwo & \PWCalSecFive & \PWCalSecTen \\
US equity, PCs & \PWCalEqUSZero & -- & \PWCalEqUSOne & \PWCalEqUSTwo & \PWCalEqUSFive & \PWCalEqUSTen \\
International equity, PCs & \PWCalEqIntZero & -- & \PWCalEqIntOne & \PWCalEqIntTwo & \PWCalEqIntFive & \PWCalEqIntTen \\
Fixed income, PCs & \PWCalFIZero & -- & \PWCalFIOne & \PWCalFITwo & \PWCalFIFive & \PWCalFITen \\
Alternative, multi-asset, PCs & \PWCalAltZero & -- & \PWCalAltOne & \PWCalAltTwo & \PWCalAltFive & \PWCalAltTen \\
\bottomrule
\end{tabular*}
\end{table}

Table~\ref{stab:power} reports the size and the power of the test in the two designs described above. The size lies between \PWSizeLo\ and \PWSizeHi\ against a nominal 5\%, being close to nominal in the synthetic designs and for the Select Sector funds and far too large for the United States equity components, at \PWCalEqUSZero\%, a distortion that makes the test liberal for that family, so that its power against the selected alternatives overstates what a correctly sized test would achieve. The power depends strongly on the speed of correction, since with fast correction a share of 2\% is detected in about nine samples out of ten with one year of data, whereas with $\kappa=0.3$ a share of 10\% is needed for the same power, and four years of data reduce that share to between 2\% and 5\%. In the designs calibrated to the data a share of 5\% is rejected with probability at least \PWCalFiveMin\ in every family, a share of 2\% with probability between \PWCalTwoMin\ and \PWCalTwoMax, and a share of 1\% with probability between \PWCalOneMin\ and \PWCalOneMax, while the estimated share is biased upward, its mean in the absence of circulation lying between \PWCalNullShareLo\ and \PWCalNullShareHi, which is the range of the estimates in Table~3 of the main text. We found no statistically reliable evidence of circulation in the full samples. The calibrated simulations frequently detected the selected alternatives at shares of 5\% for the funds and 0.5\% for the currency gaps, but size distortions and the sensitivity of power to the structure of the alternatives limit the interpretation of these thresholds, and power against selected alternatives does not provide a confidence bound. Section~S9 reports the size of the direct tests under reversible models fitted to each family, their size adjusted power over several orientations of the coupling and upper confidence bounds obtained by test inversion. Each rate in Table~\ref{stab:power} is a proportion of \PWMC\ samples, with a Monte Carlo standard error of at most 2.9 percentage points, and a rate of 100\% means that every sample rejected, which bounds the power from below at 98.7\% with 95\% confidence and does not establish a power of one.

\begin{table}[t]
\caption{Circulation test with null models that allow for dynamics beyond the first lag. Bootstrap $p$ values of the antisymmetric energy under the first order null of Table~3 of the main text, and under null models formed by univariate autoregressions of order up to five in the eigenbasis of the symmetric part of the whitened lag one matrix, with innovations resampled separately for each coordinate (independent) or as decorrelated vectors on common dates (joint), the latter also for the funds compatible with stationarity in the full sample and without the transitions of 26 June 2026 (\RCBoot\ replications for the funds and \RCFXBoot\ for the currency gaps). Size (\%) of the first order test and of the joint test at the nominal 5\% level when the data are generated by the reversible model of higher order with joint innovations fitted to each family, and power (\%) of the joint test against the calibrated alternative of Table~\ref{stab:power} with a share of circulation of 2\% for the funds and of 0.5\% for the currency gaps. Funds: \RCMC\ simulated samples, currency gaps: \RCFXMC, with \RCPBoot\ bootstrap replications per test. A dash marks families with too few compatible funds.}\label{stab:robustcirc}
\setlength{\tabcolsep}{2pt}
\small\setlength{\tabcolsep}{2pt}\begin{tabular*}{\linewidth}{@{\extracolsep{\fill}}lcccccccc@{}}
\toprule
Family & \multicolumn{5}{c}{$p$ value} & \multicolumn{2}{c}{Size (\%)} & Power \\
 & First & Higher order, & Higher order, & Joint, & Joint, without & First & Joint & (\%) \\
 & order & independent & joint & compatible & 26 June & order & test & \\
\midrule
Select Sector funds & \CRSecP & \RCSecPInd & \RCSecPJoint & \RCStatSecPJoint & \RCSecPJointNoEv & \RCSecSizeOld & \RCSecSizeJoint & \RCSecPowTwo \\
US equity, PCs & \CREqUSP & \RCEqUSPInd & \RCEqUSPJoint & \RCStatEqUSPJoint & \RCEqUSPJointNoEv & \RCEqUSSizeOld & \RCEqUSSizeJoint & \RCEqUSPowTwo \\
International equity, PCs & \CREqIntP & \RCEqIntPInd & \RCEqIntPJoint & \RCStatEqIntPJoint & \RCEqIntPJointNoEv & \RCEqIntSizeOld & \RCEqIntSizeJoint & \RCEqIntPowTwo \\
Fixed income, PCs & \CRFIP & \RCFIPInd & \RCFIPJoint & \RCStatFIPJoint & \RCFIPJointNoEv & \RCFISizeOld & \RCFISizeJoint & \RCFIPowTwo \\
Alternative, multi-asset, PCs & \CRAltP & \RCAltPInd & \RCAltPJoint & \RCStatAltPJoint & \RCAltPJointNoEv & \RCAltSizeOld & \RCAltSizeJoint & \RCAltPowTwo \\
Currency gaps & \FXPMain & \RCFXPInd & \RCFXPJoint & -- & -- & \RCFXSizeOld & \RCFXSizeJoint & \RCFXPowHalf \\
Currency gaps, limited & \FXPClip & \RCFXClipPInd & \RCFXClipPJoint & -- & -- & \RCFXClipSizeOld & \RCFXClipSizeJoint & \RCFXClipPowHalf \\
\bottomrule
\end{tabular*}
\end{table}

This conclusion must be qualified once the null model allows for the dynamics beyond the first lag that the gaps display, since the univariate autoregressions fitted in the eigenbasis select an order above one for \RCOrdersAbove\% of the coordinates of the five families (Table~\ref{stab:robustcirc}). When the data are generated by these reversible models with innovations that share their volatility, the first order test rejects in at most \RCSizeBOldHi\% of the samples and in no more than \RCFISizeOld\% for the fixed income and international equity components, so that it is conservative precisely in the families with the richest dynamics, whereas the test with jointly resampled innovations has a size between \RCSizeBJointLo\% and \RCSizeBJointHi\%, close to nominal except for the United States equity components, and detects a share of circulation of 2\% in at least \RCPowTwoLo\% of the samples. Under this null the antisymmetric energy of the fixed income components exceeds its null distribution, with $p$ values of \RCFIPJoint\ for all funds, \RCStatFIPJoint\ for the funds compatible with stationarity and \RCFIPJointNoEv\ without 26 June, and so does that of the international equity components, with $p$ values of \RCEqIntPJoint\ and \RCEqIntPJointNoEv, although not for the compatible funds, at \RCStatEqIntPJoint, while the remaining families give no indication of circulation. The shares involved are of the order of one percent of the linear predictable energy, \RCFIShare\% and \RCEqIntShare\% respectively, and none of these rejections survives the control of the false discovery rate across the \RCVariants\ tests, so that the evidence for circulation among fund gaps is suggestive for the fixed income funds and absent for the others. A lead and lag structure of this size would be consistent with differences in the staleness of the indicative prices used for different segments of the bond market, but the data do not identify its source. The null with independently resampled innovations rejects more often, with \RCBYIndep\ rejections after the control of the false discovery rate, but when the innovations share their volatility the size of that test reaches \RCSizeBIndHi\%, and its rejections are therefore not regarded as reliable.

\section{Controlled systems}\label{ssec:sim}

Table~\ref{stab:recovery} reports the recovery experiment of the main text at every sample size, and Tables~\ref{stab:attTwo} and~\ref{stab:attTen} report the attenuation experiment in dimensions two and ten, and Section~S11 reports dimension five, which the main text shows in a figure. In dimension ten the Wald test with a Newey--West covariance is oversized with samples of a few hundred observations, and only the estimated shares are reported.

\begin{table}[t]
\caption{Recovery experiment at every sample size $T$. Panel A: rejection rate of the hypothesis of no transient component at the nominal 5\% level. Panel B: median estimated transient share of the mean squared change, set to zero where the state space model is not admissible. Panel C: median estimated latent speed over the samples in which the test rejects. Panel D: root mean squared error of the latent speed. Rates and shares in percent. The population transient shares are \SROneCTrue, \SRTwoCTrue, \SRThreeCTrue, \SRFourCTrue, \SRFiveCTrue, \SRSixCTrue\ and \SRSevenCTrue\ percent and the population speeds of the slowest persistent component are 0.07, 0.03, 0.04, 0.07 and 0.07 for D2 to D6.}\label{stab:recovery}
\small
\begin{tabular*}{\linewidth}{@{\extracolsep{\fill}}lccccc@{}}
\toprule
Process & $T=120$ & $T=241$ & $T=483$ & $T=1000$ & $T=5000$ \\
\midrule
\multicolumn{6}{@{}l}{\textit{Panel A: rejection rate}}\\
D1 First order autoregression & \SROneARej & \SROneBRej & \SROneCRej & \SROneDRej & \SROneERej \\
D2 Persistent plus white & \SRTwoARej & \SRTwoBRej & \SRTwoCRej & \SRTwoDRej & \SRTwoERej \\
D3 Two persistent plus white & \SRThreeARej & \SRThreeBRej & \SRThreeCRej & \SRThreeDRej & \SRThreeERej \\
D4 Markov level plus white & \SRFourARej & \SRFourBRej & \SRFourCRej & \SRFourDRej & \SRFourERej \\
D5 Persistent plus autocorrelated & \SRFiveARej & \SRFiveBRej & \SRFiveCRej & \SRFiveDRej & \SRFiveERej \\
D6 As D2, GARCH $t$ & \SRSixARej & \SRSixBRej & \SRSixCRej & \SRSixDRej & \SRSixERej \\
D7 As D1, GARCH $t$ & \SRSevenARej & \SRSevenBRej & \SRSevenCRej & \SRSevenDRej & \SRSevenERej \\
\midrule
\multicolumn{6}{@{}l}{\textit{Panel B: transient share}}\\
D1 First order autoregression & \SROneAShare & \SROneBShare & \SROneCShare & \SROneDShare & \SROneEShare \\
D2 Persistent plus white & \SRTwoAShare & \SRTwoBShare & \SRTwoCShare & \SRTwoDShare & \SRTwoEShare \\
D3 Two persistent plus white & \SRThreeAShare & \SRThreeBShare & \SRThreeCShare & \SRThreeDShare & \SRThreeEShare \\
D4 Markov level plus white & \SRFourAShare & \SRFourBShare & \SRFourCShare & \SRFourDShare & \SRFourEShare \\
D5 Persistent plus autocorrelated & \SRFiveAShare & \SRFiveBShare & \SRFiveCShare & \SRFiveDShare & \SRFiveEShare \\
D6 As D2, GARCH $t$ & \SRSixAShare & \SRSixBShare & \SRSixCShare & \SRSixDShare & \SRSixEShare \\
D7 As D1, GARCH $t$ & \SRSevenAShare & \SRSevenBShare & \SRSevenCShare & \SRSevenDShare & \SRSevenEShare \\
\midrule
\multicolumn{6}{@{}l}{\textit{Panel C: latent speed}}\\
D2 Persistent plus white & \SRTwoASpeed & \SRTwoBSpeed & \SRTwoCSpeed & \SRTwoDSpeed & \SRTwoESpeed \\
D3 Two persistent plus white & \SRThreeASpeed & \SRThreeBSpeed & \SRThreeCSpeed & \SRThreeDSpeed & \SRThreeESpeed \\
D4 Markov level plus white & \SRFourASpeed & \SRFourBSpeed & \SRFourCSpeed & \SRFourDSpeed & \SRFourESpeed \\
D5 Persistent plus autocorrelated & \SRFiveASpeed & \SRFiveBSpeed & \SRFiveCSpeed & \SRFiveDSpeed & \SRFiveESpeed \\
D6 As D2, GARCH $t$ & \SRSixASpeed & \SRSixBSpeed & \SRSixCSpeed & \SRSixDSpeed & \SRSixESpeed \\
\midrule
\multicolumn{6}{@{}l}{\textit{Panel D: root mean squared error of the latent speed}}\\
D2 Persistent plus white & \SRTwoARMSE & \SRTwoBRMSE & \SRTwoCRMSE & \SRTwoDRMSE & \SRTwoERMSE \\
D3 Two persistent plus white & \SRThreeARMSE & \SRThreeBRMSE & \SRThreeCRMSE & \SRThreeDRMSE & \SRThreeERMSE \\
D4 Markov level plus white & \SRFourARMSE & \SRFourBRMSE & \SRFourCRMSE & \SRFourDRMSE & \SRFourERMSE \\
D5 Persistent plus autocorrelated & \SRFiveARMSE & \SRFiveBRMSE & \SRFiveCRMSE & \SRFiveDRMSE & \SRFiveERMSE \\
D6 As D2, GARCH $t$ & \SRSixARMSE & \SRSixBRMSE & \SRSixCRMSE & \SRSixDRMSE & \SRSixERMSE \\
\bottomrule
\end{tabular*}
\end{table}
\begin{table}[t]
\caption{Attenuation experiment in dimension two, as in Table~\ref{stab:attFive}: population linear predictable fraction and circulation share of the observed system, median estimated share and rejection rate of the Wald test of $\mA=0$ at the nominal 5\% level, in percent.}\label{stab:attTwo}
\small
\begin{tabular*}{\linewidth}{@{\extracolsep{\fill}}cccccccc@{}}
\toprule
Signal & Latent & Fraction & Population & Estimated & Estimated & Rejection & Rejection \\
share $a$ & share & & share & $T=483$ & $T=5000$ & $T=483$ & $T=5000$ \\
\midrule
1 & 0 & \SADTwoHundredZeroFrac & \SADTwoHundredZeroPop & \SADTwoHundredZeroEstS & \SADTwoHundredZeroEstL & \SADTwoHundredZeroRejS & \SADTwoHundredZeroRejL \\
1 & 1 & \SADTwoHundredOneFrac & \SADTwoHundredOnePop & \SADTwoHundredOneEstS & \SADTwoHundredOneEstL & \SADTwoHundredOneRejS & \SADTwoHundredOneRejL \\
1 & 5 & \SADTwoHundredFiveFrac & \SADTwoHundredFivePop & \SADTwoHundredFiveEstS & \SADTwoHundredFiveEstL & \SADTwoHundredFiveRejS & \SADTwoHundredFiveRejL \\
1 & 10 & \SADTwoHundredTenFrac & \SADTwoHundredTenPop & \SADTwoHundredTenEstS & \SADTwoHundredTenEstL & \SADTwoHundredTenRejS & \SADTwoHundredTenRejL \\
1 & 20 & \SADTwoHundredTwentyFrac & \SADTwoHundredTwentyPop & \SADTwoHundredTwentyEstS & \SADTwoHundredTwentyEstL & \SADTwoHundredTwentyRejS & \SADTwoHundredTwentyRejL \\
0.8 & 0 & \SADTwoEightyZeroFrac & \SADTwoEightyZeroPop & \SADTwoEightyZeroEstS & \SADTwoEightyZeroEstL & \SADTwoEightyZeroRejS & \SADTwoEightyZeroRejL \\
0.8 & 1 & \SADTwoEightyOneFrac & \SADTwoEightyOnePop & \SADTwoEightyOneEstS & \SADTwoEightyOneEstL & \SADTwoEightyOneRejS & \SADTwoEightyOneRejL \\
0.8 & 5 & \SADTwoEightyFiveFrac & \SADTwoEightyFivePop & \SADTwoEightyFiveEstS & \SADTwoEightyFiveEstL & \SADTwoEightyFiveRejS & \SADTwoEightyFiveRejL \\
0.8 & 10 & \SADTwoEightyTenFrac & \SADTwoEightyTenPop & \SADTwoEightyTenEstS & \SADTwoEightyTenEstL & \SADTwoEightyTenRejS & \SADTwoEightyTenRejL \\
0.8 & 20 & \SADTwoEightyTwentyFrac & \SADTwoEightyTwentyPop & \SADTwoEightyTwentyEstS & \SADTwoEightyTwentyEstL & \SADTwoEightyTwentyRejS & \SADTwoEightyTwentyRejL \\
0.5 & 0 & \SADTwoFiftyZeroFrac & \SADTwoFiftyZeroPop & \SADTwoFiftyZeroEstS & \SADTwoFiftyZeroEstL & \SADTwoFiftyZeroRejS & \SADTwoFiftyZeroRejL \\
0.5 & 1 & \SADTwoFiftyOneFrac & \SADTwoFiftyOnePop & \SADTwoFiftyOneEstS & \SADTwoFiftyOneEstL & \SADTwoFiftyOneRejS & \SADTwoFiftyOneRejL \\
0.5 & 5 & \SADTwoFiftyFiveFrac & \SADTwoFiftyFivePop & \SADTwoFiftyFiveEstS & \SADTwoFiftyFiveEstL & \SADTwoFiftyFiveRejS & \SADTwoFiftyFiveRejL \\
0.5 & 10 & \SADTwoFiftyTenFrac & \SADTwoFiftyTenPop & \SADTwoFiftyTenEstS & \SADTwoFiftyTenEstL & \SADTwoFiftyTenRejS & \SADTwoFiftyTenRejL \\
0.5 & 20 & \SADTwoFiftyTwentyFrac & \SADTwoFiftyTwentyPop & \SADTwoFiftyTwentyEstS & \SADTwoFiftyTwentyEstL & \SADTwoFiftyTwentyRejS & \SADTwoFiftyTwentyRejL \\
0.2 & 0 & \SADTwoTwentyZeroFrac & \SADTwoTwentyZeroPop & \SADTwoTwentyZeroEstS & \SADTwoTwentyZeroEstL & \SADTwoTwentyZeroRejS & \SADTwoTwentyZeroRejL \\
0.2 & 1 & \SADTwoTwentyOneFrac & \SADTwoTwentyOnePop & \SADTwoTwentyOneEstS & \SADTwoTwentyOneEstL & \SADTwoTwentyOneRejS & \SADTwoTwentyOneRejL \\
0.2 & 5 & \SADTwoTwentyFiveFrac & \SADTwoTwentyFivePop & \SADTwoTwentyFiveEstS & \SADTwoTwentyFiveEstL & \SADTwoTwentyFiveRejS & \SADTwoTwentyFiveRejL \\
0.2 & 10 & \SADTwoTwentyTenFrac & \SADTwoTwentyTenPop & \SADTwoTwentyTenEstS & \SADTwoTwentyTenEstL & \SADTwoTwentyTenRejS & \SADTwoTwentyTenRejL \\
0.2 & 20 & \SADTwoTwentyTwentyFrac & \SADTwoTwentyTwentyPop & \SADTwoTwentyTwentyEstS & \SADTwoTwentyTwentyEstL & \SADTwoTwentyTwentyRejS & \SADTwoTwentyTwentyRejL \\
0.05 & 0 & \SADTwoFiveZeroFrac & \SADTwoFiveZeroPop & \SADTwoFiveZeroEstS & \SADTwoFiveZeroEstL & \SADTwoFiveZeroRejS & \SADTwoFiveZeroRejL \\
0.05 & 1 & \SADTwoFiveOneFrac & \SADTwoFiveOnePop & \SADTwoFiveOneEstS & \SADTwoFiveOneEstL & \SADTwoFiveOneRejS & \SADTwoFiveOneRejL \\
0.05 & 5 & \SADTwoFiveFiveFrac & \SADTwoFiveFivePop & \SADTwoFiveFiveEstS & \SADTwoFiveFiveEstL & \SADTwoFiveFiveRejS & \SADTwoFiveFiveRejL \\
0.05 & 10 & \SADTwoFiveTenFrac & \SADTwoFiveTenPop & \SADTwoFiveTenEstS & \SADTwoFiveTenEstL & \SADTwoFiveTenRejS & \SADTwoFiveTenRejL \\
0.05 & 20 & \SADTwoFiveTwentyFrac & \SADTwoFiveTwentyPop & \SADTwoFiveTwentyEstS & \SADTwoFiveTwentyEstL & \SADTwoFiveTwentyRejS & \SADTwoFiveTwentyRejL \\
\bottomrule
\end{tabular*}
\end{table}
\begin{table}[t]
\caption{Attenuation experiment in dimension ten, as in Table~\ref{stab:attFive}: population linear predictable fraction and circulation share of the observed system and median estimated share, in percent.}\label{stab:attTen}
\small
\begin{tabular*}{\linewidth}{@{\extracolsep{\fill}}cccccc@{}}
\toprule
Signal & Latent & Fraction & Population & Estimated & Estimated \\
share $a$ & share & & share & $T=483$ & $T=5000$ \\
\midrule
1 & 0 & \SADTenHundredZeroFrac & \SADTenHundredZeroPop & \SADTenHundredZeroEstS & \SADTenHundredZeroEstL \\
1 & 1 & \SADTenHundredOneFrac & \SADTenHundredOnePop & \SADTenHundredOneEstS & \SADTenHundredOneEstL \\
1 & 5 & \SADTenHundredFiveFrac & \SADTenHundredFivePop & \SADTenHundredFiveEstS & \SADTenHundredFiveEstL \\
1 & 10 & \SADTenHundredTenFrac & \SADTenHundredTenPop & \SADTenHundredTenEstS & \SADTenHundredTenEstL \\
1 & 20 & \SADTenHundredTwentyFrac & \SADTenHundredTwentyPop & \SADTenHundredTwentyEstS & \SADTenHundredTwentyEstL \\
0.8 & 0 & \SADTenEightyZeroFrac & \SADTenEightyZeroPop & \SADTenEightyZeroEstS & \SADTenEightyZeroEstL \\
0.8 & 1 & \SADTenEightyOneFrac & \SADTenEightyOnePop & \SADTenEightyOneEstS & \SADTenEightyOneEstL \\
0.8 & 5 & \SADTenEightyFiveFrac & \SADTenEightyFivePop & \SADTenEightyFiveEstS & \SADTenEightyFiveEstL \\
0.8 & 10 & \SADTenEightyTenFrac & \SADTenEightyTenPop & \SADTenEightyTenEstS & \SADTenEightyTenEstL \\
0.8 & 20 & \SADTenEightyTwentyFrac & \SADTenEightyTwentyPop & \SADTenEightyTwentyEstS & \SADTenEightyTwentyEstL \\
0.5 & 0 & \SADTenFiftyZeroFrac & \SADTenFiftyZeroPop & \SADTenFiftyZeroEstS & \SADTenFiftyZeroEstL \\
0.5 & 1 & \SADTenFiftyOneFrac & \SADTenFiftyOnePop & \SADTenFiftyOneEstS & \SADTenFiftyOneEstL \\
0.5 & 5 & \SADTenFiftyFiveFrac & \SADTenFiftyFivePop & \SADTenFiftyFiveEstS & \SADTenFiftyFiveEstL \\
0.5 & 10 & \SADTenFiftyTenFrac & \SADTenFiftyTenPop & \SADTenFiftyTenEstS & \SADTenFiftyTenEstL \\
0.5 & 20 & \SADTenFiftyTwentyFrac & \SADTenFiftyTwentyPop & \SADTenFiftyTwentyEstS & \SADTenFiftyTwentyEstL \\
0.2 & 0 & \SADTenTwentyZeroFrac & \SADTenTwentyZeroPop & \SADTenTwentyZeroEstS & \SADTenTwentyZeroEstL \\
0.2 & 1 & \SADTenTwentyOneFrac & \SADTenTwentyOnePop & \SADTenTwentyOneEstS & \SADTenTwentyOneEstL \\
0.2 & 5 & \SADTenTwentyFiveFrac & \SADTenTwentyFivePop & \SADTenTwentyFiveEstS & \SADTenTwentyFiveEstL \\
0.2 & 10 & \SADTenTwentyTenFrac & \SADTenTwentyTenPop & \SADTenTwentyTenEstS & \SADTenTwentyTenEstL \\
0.2 & 20 & \SADTenTwentyTwentyFrac & \SADTenTwentyTwentyPop & \SADTenTwentyTwentyEstS & \SADTenTwentyTwentyEstL \\
0.05 & 0 & \SADTenFiveZeroFrac & \SADTenFiveZeroPop & \SADTenFiveZeroEstS & \SADTenFiveZeroEstL \\
0.05 & 1 & \SADTenFiveOneFrac & \SADTenFiveOnePop & \SADTenFiveOneEstS & \SADTenFiveOneEstL \\
0.05 & 5 & \SADTenFiveFiveFrac & \SADTenFiveFivePop & \SADTenFiveFiveEstS & \SADTenFiveFiveEstL \\
0.05 & 10 & \SADTenFiveTenFrac & \SADTenFiveTenPop & \SADTenFiveTenEstS & \SADTenFiveTenEstL \\
0.05 & 20 & \SADTenFiveTwentyFrac & \SADTenFiveTwentyPop & \SADTenFiveTwentyEstS & \SADTenFiveTwentyEstL \\
\bottomrule
\end{tabular*}
\end{table}

\section{Currency gaps}\label{ssec:fx}

\begin{table}[t]
\caption{Triangular parity gaps of \FXGaps\ currency crosses, daily Bloomberg closes, 2003 to July 2023 (\FXN\ days). Standard deviation and robust scale in basis points, $\widehat\kappa$ with its 95\% interval from a synchronized stationary bootstrap, predicted benchmark $\widehat\kappa/2$ from the first half and realized $R^2_{\mathrm{OS}}$ of the frozen linear forecast in the second half, bootstrap $p$ value of the hypothesis of no transient component (\FXLRReps\ replications, so that 0.001 is the smallest attainable value), estimated signal share $a$ of the variance and transient share of the mean squared daily change. A dash marks gaps without a persistent latent component.}\label{stab:fx}
\setlength{\tabcolsep}{2pt}
\small\setlength{\tabcolsep}{2pt}\begin{tabular*}{\linewidth}{@{\extracolsep{\fill}}lcccccccc@{}}
\toprule
Cross & s.d. & Robust & $\widehat\kappa$ & Predicted & Realized & $p$ & Signal & Transient \\
 & (bp) & scale (bp) & [95\% interval] & (\%) & (\%) & & (\%) & (\%) \\
\midrule
\FXTableRows
\bottomrule
\end{tabular*}
\end{table}

The currency gaps are small, with a median absolute value of \FXMedAbs\ bp, and close to white noise, since their speeds lie between \FXKappaMin\ and \FXKappaMax, with a median of \FXKappaMed\ and interval \FXKappaMedCI\ (Table~\ref{stab:fx}). The benchmark predicted from the first decade has a median of \FXPred\%, the frozen linear forecast realizes \FXReal\% in the second decade, and realized and predicted fractions differ by between \FXErrMin\ and \FXErrMax\ across the \FXGaps\ gaps, so that with blocks of ten years the benchmark of Proposition~1 of the main text is confirmed out of sample in every gap, which the fund panel could not decide. The test for a transient component rejects its absence for \FXLRBY\ of the \FXGaps\ gaps after the control of the false discovery rate, and \FXSet\ of these have an autoregressive coefficient between zero and one. In those gaps the persistent component carries a median \FXSignal\% of the variance and the transient component at least \FXTransientLow\% of the mean squared daily change, so that the method assigns the daily variation of these gaps to the transient component, as their expected origin implies. The persistent part that it finds in addition is small and very slow, with $\widehat\phi\geq0.99$ in \FXPhiEdge\ of the \FXSet\ gaps, at the upper end of the grid, which means that the latent speed is not resolved and that this part may be a slowly drifting level, such as a change in quoting conventions. In agreement with this interpretation the KPSS test rejects stationarity around a level for \FXKPSS\ of the \FXGaps\ gaps, although the augmented Dickey--Fuller test rejects a unit root for all of them, which shows that a long sample does not remove the difficulty of establishing stationarity but makes small departures from it detectable. Out of sample, the frozen forecast of the state space model improves on the linear one by a median \FXOSGain\% of the mean squared change in the \FXExSet\ gaps selected on the first half, and by at most \FXOSGainMax\%, with \FXOSBY\ rejections of the Clark--West test, an excess that is detectable with five thousand observations and negligible in size.

For the \FXGaps\ gaps jointly, one half of the mean speed amounts to \FXHalfSpeed\% of the mean squared change in the metric of the covariance, the dispersion of speeds adds \FXHetero\ percentage points and circulation \FXCirc. The antisymmetric share of the linear predictable energy is \FXShareMain\%, against a mean of \FXNullShareMain\% in data simulated without circulation, with a $p$ value of \FXPMain, and under the null model that allows for higher order dynamics with jointly resampled innovations the $p$ value is \RCFXPJoint, or \RCFXClipPJoint\ when each gap is limited to ten robust standard deviations, the version of the test whose size is close to nominal at \RCFXClipSizeJoint\% because the extreme observations of the full sample raise the size of every test to between \RCFXSizeOld\% and \RCFXSizeInd\% (Table~\ref{stab:robustcirc}), whereas the null with independent innovations yields \RCFXPInd, a value that is not informative because that test rejects in \RCFXSizeInd\% of the samples generated without circulation when the innovations share their volatility. In designs calibrated to these data the test rejects a share of 0.1\% in \FXPowerTenth\% of the samples, a share of 0.2\% in \FXPowerFifth\% and a share of 0.5\% in \FXPowerHalf\%, although its size is \FXPowerZero\% against a nominal 5\% (\FXMC\ samples and \FXPBoot\ bootstrap replications). The subsamples do not agree with each other, because the first half gives a share of \FXShareFirst\% with a $p$ value of \FXPFirst\ and the second half a share of \FXShareSecond\% with a $p$ value of \FXPSecond, while the $p$ value is \FXPClip\ when each gap is limited to ten robust standard deviations around its median and \FXPAll\ when 2001 and 2002 are included. A trace of directional dependence below 1\% of the linear predictable energy thus appears in the first decade and in the years of poor data quality, but neither in the second decade nor when extreme observations are limited, and in view of the size distortion we do not regard it as a detection. What the long sample does provide is a bound for the sample as a whole, since the inversion of the test over the share of circulation, with the orientation of the coupling treated as a nuisance parameter, gives a one sided 95\% upper confidence bound of \CCFXInvUB\% of the linear predictable energy (Section~S9). The frozen pooled $R^2$ in the second half is \FXDiag\% for the predictors that use the level of each gap alone, \FXSym\% for the symmetric predictor and \FXFull\% for the full one. The currency market thus yields the same decomposition as the funds, with a required part close to one half, a daily variation that is almost entirely transient and negligible circulation, and it provides in addition a confirmation of the scalar benchmark out of sample, whereas the ability of the method to attribute a white component of known variance to the transient part is established by the positive control of Section~5.8 of the main text and not by the currency gaps themselves, whose transient component is not known.

\section{Drifting and shifting means}\label{ssec:drift}

\begin{figure}[t]
\centering
\includegraphics[width=.6\linewidth]{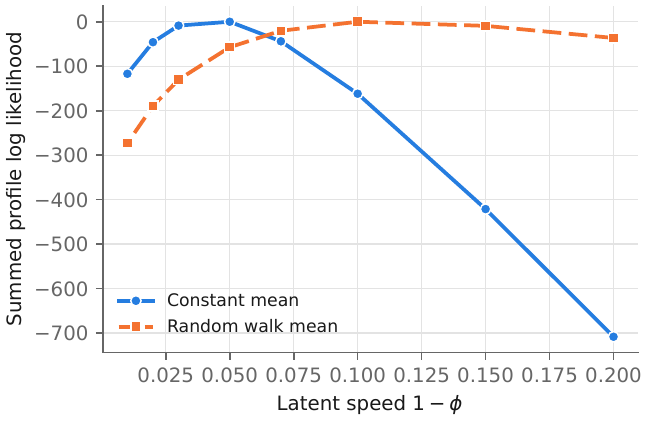}
\caption{Profile log likelihood over the latent speed $1-\phi$, relative to the maximum of each fund and summed over the \DMSetN\ funds of the full sample set, under the constant mean (M0) and the random walk mean (M1), each curve shifted so that its maximum is zero.}\label{sfig:profile}
\end{figure}

Table~\ref{stab:drift} compares the constant mean model of the main text (M0) with a model whose mean follows a random walk (M1) and with a model whose mean shifts once at a date chosen by likelihood between 15\% and 85\% of the sample (M2), and Fig.~\ref{sfig:profile} shows the profile of the likelihood over the latent coefficient, summed over the funds of the full sample set, under M0 and M1. The summed profile peaks at a latent coefficient of \DMSetProfZeroPeak\ under M0 and of \DMSetProfOnePeak\ under M1, and under M1 it varies by at most \DMSetProfOneFlat\ units of log likelihood per fund on average over latent speeds between 0.07 and 0.20. M0 and M1 are estimated by exact maximum likelihood with one diffuse state each, M1 with several starting values and with the best fit among those with a positive autoregressive coefficient used for the implied quantities. The likelihood ratio of M1 against M0 is referred to the equal mixture of chi squared distributions with zero and one degree of freedom, an approximation for a variance on the boundary. M2 is estimated with the concentrated likelihood of the main text on series demeaned within the two segments, and its out of sample forecasts are not computed because its break date uses the whole sample.

\begin{table}[t]
\caption{Constant (M0), random walk (M1) and shifting (M2) means. Panel A: number of funds, likelihood ratio rejections of M0 against M1 at 5\%, funds with a zero estimated variance of the mean innovation, funds for which the unconstrained M1 optimum has a negative autoregressive coefficient, and number of funds for which each model has the smallest Bayesian information criterion. Panel B: medians of the latent speed, the latent half life in days and the transient share of the mean squared daily change (\%). Panel C: median out of sample $R^2$ (\%) of frozen M0 and M1 forecasts estimated on the estimation block at horizons of 1, 5 and 20 days, and share of funds (\%) in which M1 is better at one day.}\label{stab:drift}
\small\setlength{\tabcolsep}{2pt}\begin{tabular*}{\linewidth}{@{\extracolsep{\fill}}lcccccccc@{}}
\toprule
\multicolumn{9}{@{}l}{\textit{Panel A: model comparison}}\\
Set & Funds & LR & Zero & Negative & \multicolumn{3}{c}{Smallest BIC} & \\
 & & rejections & drift & $\phi$ & M0 & M1 & M2 & \\
\midrule
All funds & \DMAllN & \DMAllLRRej & \DMAllDriftZero & \DMAllNegPhi & \DMAllBestConst & \DMAllBestDrift & \DMAllBestBreak & \\
Full sample set & \DMSetN & \DMSetLRRej & \DMSetDriftZero & \DMSetNegPhi & \DMSetBestConst & \DMSetBestDrift & \DMSetBestBreak & \\
Ex ante set & \DMExN & \DMExLRRej & \DMExDriftZero & \DMExNegPhi & \DMExBestConst & \DMExBestDrift & \DMExBestBreak & \\
\midrule
\multicolumn{9}{@{}l}{\textit{Panel B: implied quantities (medians)}}\\
Set & \multicolumn{3}{c}{Latent speed} & \multicolumn{2}{c}{Half life (days)} & \multicolumn{3}{c}{Transient share (\%)} \\
 & M0 & M1 & M2 & M0 & M1 & M0 & M1 & M2 \\
\midrule
All funds & \DMAllZeroSpeed & \DMAllOneSpeed & \DMAllTwoSpeed & \DMAllZeroHalf & \DMAllOneHalf & \DMAllZeroTrans & \DMAllOneTrans & \DMAllTwoTrans \\
Full sample set & \DMSetZeroSpeed & \DMSetOneSpeed & \DMSetTwoSpeed & \DMSetZeroHalf & \DMSetOneHalf & \DMSetZeroTrans & \DMSetOneTrans & \DMSetTwoTrans \\
Ex ante set & \DMExZeroSpeed & \DMExOneSpeed & \DMExTwoSpeed & \DMExZeroHalf & \DMExOneHalf & \DMExZeroTrans & \DMExOneTrans & \DMExTwoTrans \\
\midrule
\multicolumn{9}{@{}l}{\textit{Panel C: out of sample $R^2$ (\%)}}\\
Set & \multicolumn{2}{c}{$h=1$} & \multicolumn{2}{c}{$h=5$} & \multicolumn{2}{c}{$h=20$} & M1 better, & \\
 & M0 & M1 & M0 & M1 & M0 & M1 & $h=1$ (\%) & \\
\midrule
All funds & \DMAllOOSOneZero & \DMAllOOSOneOne & \DMAllOOSFiveZero & \DMAllOOSFiveOne & \DMAllOOSTwentyZero & \DMAllOOSTwentyOne & \DMAllOOSOneBetter & \\
Full sample set & \DMSetOOSOneZero & \DMSetOOSOneOne & \DMSetOOSFiveZero & \DMSetOOSFiveOne & \DMSetOOSTwentyZero & \DMSetOOSTwentyOne & \DMSetOOSOneBetter & \\
Ex ante set & \DMExOOSOneZero & \DMExOOSOneOne & \DMExOOSFiveZero & \DMExOOSFiveOne & \DMExOOSTwentyZero & \DMExOOSTwentyOne & \DMExOOSOneBetter & \\
\bottomrule
\end{tabular*}
\end{table}

\section{Size and power of the test for a transient component}\label{ssec:size}

Table~\ref{stab:size} reports the rejection rates of the test for a transient component in the designs described in Section~S10, with Wilson 95\% intervals for the Monte Carlo error, and Table~\ref{stab:edges} the frequency of estimates at the edges of the parameter space and the median latent speed of the series selected by the test. The first nine rows are null hypotheses, the next three are alternatives covered by the model, and the last two lie outside the model, since they contain no white component.

\begin{table}[t]
\caption{Rejection rates (\%) of the test for a transient component at the nominal 5\% level, with Wilson 95\% intervals, by design and sample size $T$. \SZLRBoot\ null replications per test, 300 samples per cell with $T=241$ and $T=483$, 100 for the nulls and 50 for the other designs with $T=5293$.}\label{stab:size}
\small\setlength{\tabcolsep}{2pt}\begin{tabular*}{\linewidth}{@{\extracolsep{\fill}}lccc@{}}
\toprule
Design & $T=241$ & $T=483$ & $T=5293$ \\
\midrule
AR(1), $\phi=0.02$, Gaussian & \SZNZeroGARej\ \SZNZeroGACI & \SZNZeroGBRej\ \SZNZeroGBCI & \SZNZeroGCRej\ \SZNZeroGCCI \\
AR(1), $\phi=0.02$, $t_5$ & \SZNZeroTARej\ \SZNZeroTACI & \SZNZeroTBRej\ \SZNZeroTBCI & \SZNZeroTCRej\ \SZNZeroTCCI \\
AR(1), $\phi=0.02$, GARCH $t_5$ & \SZNZeroHARej\ \SZNZeroHACI & \SZNZeroHBRej\ \SZNZeroHBCI & \SZNZeroHCRej\ \SZNZeroHCCI \\
AR(1), $\phi=0.5$, Gaussian & \SZNHalfGARej\ \SZNHalfGACI & \SZNHalfGBRej\ \SZNHalfGBCI & \SZNHalfGCRej\ \SZNHalfGCCI \\
AR(1), $\phi=0.5$, $t_5$ & \SZNHalfTARej\ \SZNHalfTACI & \SZNHalfTBRej\ \SZNHalfTBCI & \SZNHalfTCRej\ \SZNHalfTCCI \\
AR(1), $\phi=0.5$, GARCH $t_5$ & \SZNHalfHARej\ \SZNHalfHACI & \SZNHalfHBRej\ \SZNHalfHBCI & \SZNHalfHCRej\ \SZNHalfHCCI \\
AR(1), $\phi=0.95$, Gaussian & \SZNHighGARej\ \SZNHighGACI & \SZNHighGBRej\ \SZNHighGBCI & \SZNHighGCRej\ \SZNHighGCCI \\
AR(1), $\phi=0.95$, $t_5$ & \SZNHighTARej\ \SZNHighTACI & \SZNHighTBRej\ \SZNHighTBCI & \SZNHighTCRej\ \SZNHighTCCI \\
AR(1), $\phi=0.95$, GARCH $t_5$ & \SZNHighHARej\ \SZNHighHACI & \SZNHighHBRej\ \SZNHighHBCI & \SZNHighHCRej\ \SZNHighHCCI \\
\midrule
Persistent plus white, $a=0.05$ & \SZSFiveARej\ \SZSFiveACI & \SZSFiveBRej\ \SZSFiveBCI & \SZSFiveCRej\ \SZSFiveCCI \\
Persistent plus white, $a=0.19$ & \SZSNineteenARej\ \SZSNineteenACI & \SZSNineteenBRej\ \SZSNineteenBCI & \SZSNineteenCRej\ \SZSNineteenCCI \\
Random walk mean plus white & \SZRWARej\ \SZRWACI & \SZRWBRej\ \SZRWBCI & \SZRWCRej\ \SZRWCCI \\
Random walk mean plus AR(1) & \SZRWARARej\ \SZRWARACI & \SZRWARBRej\ \SZRWARBCI & \SZRWARCRej\ \SZRWARCCI \\
Two persistent, no white & \SZTwoARej\ \SZTwoACI & \SZTwoBRej\ \SZTwoBCI & \SZTwoCRej\ \SZTwoCCI \\
\bottomrule
\end{tabular*}
\end{table}

\begin{table}[t]
\caption{Estimates at the edges of the parameter space with $T=483$ (\%): $\widehat\phi\geq0.99$, $\widehat\phi\leq0$ and $\widehat a\leq0.011$, and median latent speed $1-\widehat\phi$ of the series in which the test rejects and $0<\widehat\phi<1$, with $T=483$ and $T=5293$.}\label{stab:edges}
\small\setlength{\tabcolsep}{2pt}\begin{tabular*}{\linewidth}{@{\extracolsep{\fill}}lccccc@{}}
\toprule
Design & $\widehat\phi\geq0.99$ & $\widehat\phi\leq0$ & $\widehat a\leq0.011$ & Speed, $T=483$ & Speed, $T=5293$ \\
\midrule
AR(1), $\phi=0.02$, Gaussian & \SZNZeroGBEdgeHi & \SZNZeroGBEdgeNeg & \SZNZeroGBEdgeA & \SZNZeroGBSpeed & \SZNZeroGCSpeed \\
AR(1), $\phi=0.02$, $t_5$ & \SZNZeroTBEdgeHi & \SZNZeroTBEdgeNeg & \SZNZeroTBEdgeA & \SZNZeroTBSpeed & \SZNZeroTCSpeed \\
AR(1), $\phi=0.02$, GARCH $t_5$ & \SZNZeroHBEdgeHi & \SZNZeroHBEdgeNeg & \SZNZeroHBEdgeA & \SZNZeroHBSpeed & \SZNZeroHCSpeed \\
AR(1), $\phi=0.5$, Gaussian & \SZNHalfGBEdgeHi & \SZNHalfGBEdgeNeg & \SZNHalfGBEdgeA & \SZNHalfGBSpeed & \SZNHalfGCSpeed \\
AR(1), $\phi=0.5$, $t_5$ & \SZNHalfTBEdgeHi & \SZNHalfTBEdgeNeg & \SZNHalfTBEdgeA & \SZNHalfTBSpeed & \SZNHalfTCSpeed \\
AR(1), $\phi=0.5$, GARCH $t_5$ & \SZNHalfHBEdgeHi & \SZNHalfHBEdgeNeg & \SZNHalfHBEdgeA & \SZNHalfHBSpeed & \SZNHalfHCSpeed \\
AR(1), $\phi=0.95$, Gaussian & \SZNHighGBEdgeHi & \SZNHighGBEdgeNeg & \SZNHighGBEdgeA & \SZNHighGBSpeed & \SZNHighGCSpeed \\
AR(1), $\phi=0.95$, $t_5$ & \SZNHighTBEdgeHi & \SZNHighTBEdgeNeg & \SZNHighTBEdgeA & \SZNHighTBSpeed & \SZNHighTCSpeed \\
AR(1), $\phi=0.95$, GARCH $t_5$ & \SZNHighHBEdgeHi & \SZNHighHBEdgeNeg & \SZNHighHBEdgeA & \SZNHighHBSpeed & \SZNHighHCSpeed \\
Persistent plus white, $a=0.05$ & \SZSFiveBEdgeHi & \SZSFiveBEdgeNeg & \SZSFiveBEdgeA & \SZSFiveBSpeed & \SZSFiveCSpeed \\
Persistent plus white, $a=0.19$ & \SZSNineteenBEdgeHi & \SZSNineteenBEdgeNeg & \SZSNineteenBEdgeA & \SZSNineteenBSpeed & \SZSNineteenCSpeed \\
Random walk mean plus white & \SZRWBEdgeHi & \SZRWBEdgeNeg & \SZRWBEdgeA & \SZRWBSpeed & \SZRWCSpeed \\
Random walk mean plus AR(1) & \SZRWARBEdgeHi & \SZRWARBEdgeNeg & \SZRWARBEdgeA & \SZRWARBSpeed & \SZRWARCSpeed \\
Two persistent, no white & \SZTwoBEdgeHi & \SZTwoBEdgeNeg & \SZTwoBEdgeA & \SZTwoBSpeed & \SZTwoCSpeed \\
\bottomrule
\end{tabular*}
\end{table}

\begin{table}[t]
\caption{Rejection rates (\%) with Wilson 95\% intervals of the test with a recursive design wild bootstrap of the null residuals, and of the test with a stationary block bootstrap of the null residuals (expected block length \BLBlock), 199 null replications per test.}\label{stab:wild}
\small\setlength{\tabcolsep}{2pt}\begin{tabular*}{\linewidth}{@{\extracolsep{\fill}}lccc@{}}
\toprule
Design & Wild, $T=483$ & Wild, $T=5293$ & Block, $T=483$ \\
\midrule
AR(1), $\phi=0.02$, Gaussian & \WBNZeroGBRej\ \WBNZeroGBCI & -- & -- \\
AR(1), $\phi=0.02$, GARCH $t_5$ & \WBNZeroHBRej\ \WBNZeroHBCI & \WBNZeroHCRej\ \WBNZeroHCCI & -- \\
AR(1), $\phi=0.5$, Gaussian & \WBNHalfGBRej\ \WBNHalfGBCI & -- & -- \\
AR(1), $\phi=0.5$, GARCH $t_5$ & \WBNHalfHBRej\ \WBNHalfHBCI & \WBNHalfHCRej\ \WBNHalfHCCI & \BLNHalfHBRej\ \BLNHalfHBCI \\
AR(1), $\phi=0.95$, GARCH $t_5$ & \WBNHighHBRej\ \WBNHighHBCI & -- & -- \\
Persistent plus white, $a=0.05$ & \WBSFiveBRej\ \WBSFiveBCI & -- & -- \\
Persistent plus white, $a=0.19$ & \WBSNineteenBRej\ \WBSNineteenBCI & \WBSNineteenCRej\ \WBSNineteenCCI & \BLSNineteenBRej\ \BLSNineteenBCI \\
\bottomrule
\end{tabular*}
\end{table}

The block bootstrap of the residuals keeps not only clustered volatility but also the serial dependence that a transient component leaves in the residuals of a first order autoregression, so that its null distribution absorbs the alternative and the test loses its power, whereas the wild bootstrap removes serial dependence and keeps the path of volatility.

In panels of 153 series with common shocks generated entirely under the null hypothesis, the Benjamini--Yekutieli procedure at 10\% makes no rejection in any of the \SZPanelReps\ panels. In panels with 115 series that carry a transient component, it makes on average \SZPanelMixedRej\ rejections, of which \SZPanelMixedTrueDet\ are correct and \SZPanelMixedFalseFam\ are false, and the average false discovery proportion is \SZPanelMixedFDRFam\% in the rejection family and \SZPanelMixedFDRSub\% in its subset with $0<\widehat\phi<1$, with maxima over the \SZPanelReps\ panels of \SZPanelMixedFDPMaxFam\% and \SZPanelMixedFDPMaxSub\%.

\section{Calibration of circulation inference}\label{ssec:calib}

Table~\ref{stab:nulldiag} checks the first order null model of the bootstrap test of Section~S4. Its coefficient $F_0=I+SV^{-1}$, with $S$ the symmetric part of the lag one matrix, satisfies $F_0V=VF_0^\top$ exactly. Stability requires the whitened speeds to lie in $(0,2)$ and the implied innovation covariance $\Sigma_0=V-F_0VF_0^\top$ to be positive semidefinite, and both hold in every family. The covariance of the resampled residuals does not reproduce $\Sigma_0$ exactly, because the residuals of the symmetric fit retain the antisymmetric part and the higher order dynamics of the data, so that the stationary covariance of the simulated null differs from the sample covariance by the amounts shown, and rescaling the residuals to $\Sigma_0$ removes most of that difference. Table~\ref{stab:calsize} reports the size of the direct tests of the main text under reversible models of higher order fitted to each family, and Table~\ref{stab:calpow} their size adjusted power over \CCOrient\ orientations of the coupling and the upper confidence bounds by test inversion.

\begin{table}[t]
\caption{Diagnostics of the first order null model: smallest and largest whitened speed, spectral radius of $F_0$, smallest eigenvalue of $\Sigma_0$ relative to the average variance, and relative Frobenius distance (\%) between the covariance of the resampled residuals and $\Sigma_0$, and between the covariance of a long simulated null path and $V$, before and after rescaling the residuals to $\Sigma_0$.}\label{stab:nulldiag}
\small\setlength{\tabcolsep}{2pt}\begin{tabular*}{\linewidth}{@{\extracolsep{\fill}}lccccccc@{}}
\toprule
Family & Speed, min & Speed, max & $\rho(F_0)$ & $\lambda_{\min}(\Sigma_0)$ & Residuals vs $\Sigma_0$ & Null vs $V$ & Rescaled \\
\midrule
Select Sector funds & \CCSecLamMin & \CCSecLamMax & \CCSecRho & \CCSecSigMin & \CCSecResErr & \CCSecSimErr & \CCSecSimErrC \\
US equity, PCs & \CCEqUSLamMin & \CCEqUSLamMax & \CCEqUSRho & \CCEqUSSigMin & \CCEqUSResErr & \CCEqUSSimErr & \CCEqUSSimErrC \\
International equity, PCs & \CCEqIntLamMin & \CCEqIntLamMax & \CCEqIntRho & \CCEqIntSigMin & \CCEqIntResErr & \CCEqIntSimErr & \CCEqIntSimErrC \\
Fixed income, PCs & \CCFILamMin & \CCFILamMax & \CCFIRho & \CCFISigMin & \CCFIResErr & \CCFISimErr & \CCFISimErrC \\
Alternative, multi-asset, PCs & \CCAltLamMin & \CCAltLamMax & \CCAltRho & \CCAltSigMin & \CCAltResErr & \CCAltSimErr & \CCAltSimErrC \\
Currency gaps & \CCFXLamMin & \CCFXLamMax & \CCFXRho & \CCFXSigMin & \CCFXResErr & \CCFXSimErr & \CCFXSimErrC \\
\bottomrule
\end{tabular*}
\end{table}

\begin{table}[t]
\caption{Size (\%) of the direct tests of $\mA_h=0$ at the nominal 5\% level under reversible models of higher order fitted to each family, with independently resampled innovations (A) and jointly resampled decorrelated innovations (B), with Wilson 95\% intervals: block bootstrap norm statistic at $h=1$ and $h=5$, and Wald statistic with a Newey--West covariance under design A for families of dimension five. \CCMcSize\ samples per cell (100 for the currency gaps) and \CCBoot\ bootstrap replications per test.}\label{stab:calsize}
\footnotesize\setlength{\tabcolsep}{1.5pt}\begin{tabular*}{\linewidth}{@{\extracolsep{\fill}}lccccc@{}}
\toprule
Family & A, $h=1$ & A, $h=5$ & B, $h=1$ & B, $h=5$ & Wald, A \\
\midrule
Select Sector funds & \CCSecSizeANOne\ \CCSecSizeANOneCI & \CCSecSizeANFive\ \CCSecSizeANFiveCI & \CCSecSizeBNOne\ \CCSecSizeBNOneCI & \CCSecSizeBNFive\ \CCSecSizeBNFiveCI & \CCSecSizeAWald \\
US equity, PCs & \CCEqUSSizeANOne\ \CCEqUSSizeANOneCI & \CCEqUSSizeANFive\ \CCEqUSSizeANFiveCI & \CCEqUSSizeBNOne\ \CCEqUSSizeBNOneCI & \CCEqUSSizeBNFive\ \CCEqUSSizeBNFiveCI & \CCEqUSSizeAWald \\
International equity, PCs & \CCEqIntSizeANOne\ \CCEqIntSizeANOneCI & \CCEqIntSizeANFive\ \CCEqIntSizeANFiveCI & \CCEqIntSizeBNOne\ \CCEqIntSizeBNOneCI & \CCEqIntSizeBNFive\ \CCEqIntSizeBNFiveCI & \CCEqIntSizeAWald \\
Fixed income, PCs & \CCFISizeANOne\ \CCFISizeANOneCI & \CCFISizeANFive\ \CCFISizeANFiveCI & \CCFISizeBNOne\ \CCFISizeBNOneCI & \CCFISizeBNFive\ \CCFISizeBNFiveCI & \CCFISizeAWald \\
Alternative, multi-asset, PCs & \CCAltSizeANOne\ \CCAltSizeANOneCI & \CCAltSizeANFive\ \CCAltSizeANFiveCI & \CCAltSizeBNOne\ \CCAltSizeBNOneCI & \CCAltSizeBNFive\ \CCAltSizeBNFiveCI & \CCAltSizeAWald \\
Currency gaps & \CCFXSizeANOne\ \CCFXSizeANOneCI & \CCFXSizeANFive\ \CCFXSizeANFiveCI & \CCFXSizeBNOne\ \CCFXSizeBNOneCI & \CCFXSizeBNFive\ \CCFXSizeBNFiveCI & \CCFXSizeAWald \\
\bottomrule
\end{tabular*}
\end{table}

\begin{table}[t]
\caption{Size adjusted power (\%) of the norm test at $h=1$, minimum and maximum over \CCOrient\ orientations of the antisymmetric coupling, against first order alternatives with target circulation shares of 0.5, 1, 2 and 5\% for the funds and 0.1, 0.25, 0.5 and 1\% for the currency gaps (\CCMcPow\ samples per orientation, 40 for the currency gaps), observed circulation share (\%), one sided 95\% upper confidence bound by test inversion over the share with the orientation treated as a nuisance parameter (\%), and the percentile bound from the synchronized stationary bootstrap of the main text (\%).}\label{stab:calpow}
\footnotesize\setlength{\tabcolsep}{1.5pt}\begin{tabular*}{\linewidth}{@{\extracolsep{\fill}}lccccccc@{}}
\toprule
Family & Share 1 & Share 2 & Share 3 & Share 4 & Observed & Inversion & Percentile \\
\midrule
Select Sector funds & \CCSecPowAMin--\CCSecPowAMax & \CCSecPowBMin--\CCSecPowBMax & \CCSecPowCMin--\CCSecPowCMax & \CCSecPowDMin--\CCSecPowDMax & \CCSecInvObs & \CCSecInvUB & \CDSecUpper \\
US equity, PCs & \CCEqUSPowAMin--\CCEqUSPowAMax & \CCEqUSPowBMin--\CCEqUSPowBMax & \CCEqUSPowCMin--\CCEqUSPowCMax & \CCEqUSPowDMin--\CCEqUSPowDMax & \CCEqUSInvObs & \CCEqUSInvUB & \CDEqUSUpper \\
International equity, PCs & \CCEqIntPowAMin--\CCEqIntPowAMax & \CCEqIntPowBMin--\CCEqIntPowBMax & \CCEqIntPowCMin--\CCEqIntPowCMax & \CCEqIntPowDMin--\CCEqIntPowDMax & \CCEqIntInvObs & \CCEqIntInvUB & \CDEqIntUpper \\
Fixed income, PCs & \CCFIPowAMin--\CCFIPowAMax & \CCFIPowBMin--\CCFIPowBMax & \CCFIPowCMin--\CCFIPowCMax & \CCFIPowDMin--\CCFIPowDMax & \CCFIInvObs & \CCFIInvUB & \CDFIUpper \\
Alternative, multi-asset, PCs & \CCAltPowAMin--\CCAltPowAMax & \CCAltPowBMin--\CCAltPowBMax & \CCAltPowCMin--\CCAltPowCMax & \CCAltPowDMin--\CCAltPowDMax & \CCAltInvObs & \CCAltInvUB & \CDAltUpper \\
Currency gaps & \CCFXPowAMin--\CCFXPowAMax & \CCFXPowBMin--\CCFXPowBMax & \CCFXPowCMin--\CCFXPowCMax & \CCFXPowDMin--\CCFXPowDMax & \CCFXInvObs & \CCFXInvUB & \CDFXUpper \\
\bottomrule
\end{tabular*}
\end{table}

\section{Design of the procedures and experiments}\label{ssec:design}

This section gives the complete specification of the procedures and experiments that Section~4 of the main text summarizes. Propositions, equations, tables and sections cited without the prefix S are those of the main text.

\subsection{Estimation, selection and inference}

Each sample is divided into an estimation block formed by its first half and an evaluation block formed by its second half, every forecast is fitted on the estimation block and then held fixed, and forecasts are compared with the forecast of no change through
\[
 R^2_{\mathrm{OS}}=1-
 \frac{\sum_t(x_{t+h}-\widehat x_{t+h|t})^2}
 {\sum_t(x_{t+h}-x_t)^2},
\]
where the sums run over the evaluation block and $h$ is the horizon. The state space model of Proposition~3(c) is estimated by Gaussian maximum likelihood, with the likelihood evaluated exactly by the Kalman filter \citep{Hamilton1994,DurbinKoopman2012}, the mean set at the sample mean, the scale concentrated out and the autoregressive coefficient and the signal share $0<a\leq1$ found by a nested grid search. The hypothesis that a series has no transient component corresponds to $a=1$, a point on the boundary of the parameter space, and the likelihood ratio statistic of each series is therefore referred to its distribution under the fitted first order autoregression, obtained by resampling the residuals of that model and estimating both models again in every replication. When a test is applied to every series of a panel, the false discovery rate is controlled at 10\% with the procedure of \citet{BenjaminiYekutieli2001}, which is valid under arbitrary dependence between the series. The estimator searches $\phi$ in $[-\SCPhiMax,\SCPhiMax]$ and $a$ in $[\SCAMin,1]$, with the same range for $\phi$ under the null hypothesis, so that negative autoregressive estimates are admitted in both models. The guarantee of the Benjamini--Yekutieli procedure applies to the family of rejections. A series belongs to the set with a transient component when the hypothesis is rejected and in addition the estimated autoregressive coefficient satisfies $0<\widehat\phi<1$, a restriction that removes rejections in which the latent reading does not apply and for which the procedure gives no separate guarantee, so that the sets are descriptive subsets of the rejection family, and Section~5.1 reports the false discovery proportion of both in simulated panels. The set is determined twice, once with the full sample, which defines the full sample set used for estimates of parameters, and once with the estimation block alone, which defines the ex ante set, the only one on which forecasts are evaluated out of sample. Stationarity is assessed with the augmented Dickey--Fuller test and the KPSS test, and a series is called compatible with stationarity when the first rejects and the second does not, both at 5\%, with the understanding that neither test establishes covariance stationarity. All results for the funds are also reported with 26 June 2026 treated as missing, a date on which the premiums of many United States equity funds moved together without an identified cause (Section~S1).

Two schemes quantify the uncertainty of statistics computed across funds. The first resamples the standardized prediction errors of each fitted model on common dates and rebuilds the series from the fitted model, which preserves the dependence between funds and the persistence of each, and it estimates every model again with the set of funds held fixed. The second repeats the complete procedure, selection included, in every replication. All \CSFunds\ funds are generated again from their fitted models, from the state space model where its estimate is admissible and from the first order autoregression otherwise, with standardized innovations resampled on common dates, every fund is estimated and tested again, the Benjamini--Yekutieli procedure selects a new set, and the medians of the latent speed, the apparent speed and the transient share are computed over that set. The null distribution of each likelihood ratio statistic is simulated once under the autoregression fitted to the observed fund and reused in every replication, which makes the scheme feasible with \FBReps\ replications. Its intervals include the uncertainty of the selection, and the agreement between the selected and the original sets is measured by the Jaccard index.

\subsection{Controlled systems}

The first simulation experiment applies the procedure of Section~S10.1 without change to seven data generating processes with known mechanisms, whose parameters are set near the values estimated for the funds and whose variance is normalized to one. The first is a first order autoregression with coefficient 0.16 and no transient component. The second is a persistent first order component with coefficient 0.93 and variance 0.19 plus white noise with variance 0.81, which is the model of Proposition~3(c) with signal share 0.19. The third adds two persistent components with coefficients 0.97 and 0.70 and variances 0.10 and 0.15 to white noise with variance 0.75. The fourth replaces the persistent component by a level that switches between two values with probability 0.02 per period, scaled to a variance of 0.19, plus white noise. The fifth replaces the white noise of the second process by a first order autoregression with coefficient 0.30. The sixth and the seventh are the second and the first process with innovations that follow a GARCH(1,1) process with Student $t$ shocks with five degrees of freedom. Each process is simulated with 120, 241, 483, 1000 and 5000 observations, with 200 replications, or 100 for the longest samples, and \SRLRBoot\ bootstrap replications for each likelihood ratio test. We report the rejection rate of the hypothesis of no transient component at 5\%, the median and the root mean squared error of the estimated transient share and of the latent speed, and, for the processes with a single persistent component and 483 observations, the coverage of the 95\% interval of the latent speed obtained from the model based bootstrap of Section~S10.1 with \SRCoverBoot\ replications in each of \SRCoverReps\ samples.

The second experiment examines the attenuation of circulation described by Proposition~4. The latent system is a first order vector autoregression with identity covariance, a common correction speed of \SAKappa, which is close to the median latent speed of the funds, and an antisymmetric coupling scaled to a prescribed latent circulation share between zero and 20\%. It is observed with white noise proportional to its covariance and signal shares between 5\% and 100\%, in dimensions 2, 5 and 10 and with 241, 483, 1000 and 5000 observations. For each design we report the population share of circulation of the observed system, the median share estimated from simulated samples, the rejection rate of the direct test of $\mA=0$ described in Section~S10.3, and, in dimension five, the median latent share recovered by the moment estimator of Proposition~4(e).

A third simulation experiment calibrates the test for a transient component on its own. Under its null hypothesis the series is a first order autoregression with coefficient 0.02, 0.5 or 0.95, driven by Gaussian innovations, by Student $t$ innovations with five degrees of freedom or by GARCH(1,1) innovations with such shocks, in samples of 241, 483 and 5293 observations, the last being the length of the currency sample. The alternatives are a persistent component with coefficient 0.93 and signal share 0.05 or 0.19 plus white noise and a random walk mean plus white noise, and two further designs lie outside the model, a random walk mean added to a first order autoregression without white noise and two persistent components with coefficients 0.97 and 0.30 without white noise. Each design is simulated 300 times, or 100 times with 5293 observations and 50 times for the alternatives of that length, each test uses \SZLRBoot\ null replications, and we report the rejection rate at 5\% with a Wilson interval for the Monte Carlo error, the frequency of estimates at the edges of the parameter space and the median latent speed of the series that the test selects. Panels of 153 series of 483 observations with common shocks, generated either entirely under the null hypothesis or with 115 series that carry a transient component, are tested with \SZPanelBoot\ null replications per series as in the application, and in each of \SZPanelReps\ panels per design the false discovery proportion is computed for the Benjamini--Yekutieli rejections and for their subset with $0<\widehat\phi<1$. Because resampling residuals independently does not reproduce conditional heteroskedasticity, the main designs are also tested with a recursive design wild bootstrap under the null, in which every residual of the fitted autoregression keeps its date and receives an independent random sign \citep{GoncalvesKilian2004}, and the funds are tested again with this version.

\subsection{Experiments on observed gaps}

Five experiments use the fund premiums, and the procedures that apply are repeated on the currency gaps. The first examines identification across horizons. For every fund of the ex ante set the parameters of the state space model and the first autocorrelation are estimated on the estimation block alone, the autocorrelations at horizons of 1, 2, 5, 10, 20 and 60 trading days that each description predicts by Proposition~5(b) are computed, and they are compared with the autocorrelations realized in the evaluation block, with intervals for the cross sectional median from a synchronized block bootstrap of the evaluation block.

The second experiment confronts the decomposition with observations that do not enter it. For every fund of the full sample set the Kalman filter of the fitted model separates the gap into a filtered persistent component and a transient remainder, and three tests follow. Creations and redemptions change the number of shares outstanding, and an arbitrageur creates shares when the premium is positive and redeems them when it is negative, but only if the premium is expected to last long enough to cover the costs of the operation \citep{Petajisto2017,BrownDaviesRinggenberg2021}. The change in the logarithm of shares outstanding over the next one and five days, in percent, is therefore regressed on both components, each standardized within the fund, with fund fixed effects, the lagged change as a control and standard errors clustered by date, and a persistent component that reflects deviations worth arbitraging should attract a larger response than a transient one. The net asset value of a fund that holds foreign equities is struck at the close of foreign markets, whereas its price reflects information available at the close in New York, so that the premium of such a fund should move with the return of the domestic market on the same day and this movement should be transient \citep{EngleSarkar2006}. Each component is therefore regressed, fund by fund, on the daily return of the net asset value of SPY. Finally, the standard deviations of the two components, in logarithms, are regressed across funds on the asset class, the logarithm of total net assets and the logarithm of the number of holdings, with heteroskedasticity robust standard errors.

The third experiment compares out of sample forecasts with competitive benchmarks. For every fund the forecast of no change, the mean of the estimation block, the first order autoregression, an autoregression with order up to five chosen by the Bayesian information criterion, an autoregressive moving average model of first order without restrictions, the local level model, which forecasts with an exponentially weighted average, and the state space model of Proposition~3(c) are estimated on the estimation block and held fixed, and forecasts are made from every origin of the evaluation block at horizons of 1, 5 and 20 days. Losses are the squared error, summarized by (19), the absolute error and the Gaussian logarithmic score, with the forecast variance at each horizon estimated from the errors of the same model in the estimation block. The state space model is nested in the unrestricted autoregressive moving average model and is not nested in the autoregression of higher order or in the local level model, and its comparison with each rival uses the cross sectional median of the mean loss differential with a synchronized block bootstrap of the evaluation dates.

The fourth experiment concerns circulation in families of gaps fixed in advance, namely the eleven Select Sector funds and, for each group of funds, the first \CRNPC\ principal components of the standardized gaps, with loadings from the estimation block, and the \FXGaps\ currency gaps. Beyond the terms of (7) and the bootstrap tests under null models with first order and with higher order reversible dynamics described in Section~S4, circulation is tested directly as the hypothesis $\mA_h=0$ at $h=1$ and $h=5$, without a model for the dynamics. The sample moments whose means are the elements of the whitened antisymmetric lagged covariance above the diagonal are averaged over time, and their squared norm, multiplied by the number of observations, is referred to a stationary block bootstrap of the moments centred at their sample mean, while for families of dimension five the Wald statistic with a Newey--West long run covariance is reported as well. The null models are checked directly. The first order null coefficient is symmetric in the metric of the covariance by construction, and we report its spectral radius, the positive semidefiniteness of the implied innovation covariance and the distance between the covariance of the simulated null and the sample covariance, before and after rescaling the resampled residuals to the innovation covariance that the null implies. The size of the direct tests is measured under reversible models of higher order fitted to each family, with independently and with jointly resampled innovations (\CCMcSize\ samples, \CCBoot\ bootstrap replications), and their power is measured against first order alternatives that add an antisymmetric coupling of known population share to the fitted symmetric dynamics, in \CCOrient\ orientations, both at the nominal level and with the critical value adjusted to the size of the same design without coupling. A power calculation does not bound the circulation that the data allow, and the circulation share is therefore accompanied by a one sided 95\% upper confidence bound obtained by test inversion. For each population share on a grid and each orientation of the coupling, the distribution of the estimated share is simulated from the fitted first order model with that share, a share is excluded when the observed estimate lies below the 5\% quantile of that distribution for every orientation, which treats the orientation as a nuisance parameter conservatively, and the bound is the largest share that is not excluded. The symmetric dynamics are held at their estimates, so that the bound is conditional on them, and the percentile bound from a synchronized stationary bootstrap of the observations is reported alongside it. The moment estimator of Proposition~4(e) is applied to each family, with a block bootstrap of its admissibility and of its estimate of the latent share.

The fifth experiment examines the persistence of large displacements, which is the quantity that matters for the risk of a position that bets on convergence. For every fund of the ex ante set the mean of the estimation block, its standard deviation and the 90th percentile of the absolute standardized deviation are taken from the estimation block, and a date of the evaluation block on which the absolute deviation exceeds that threshold defines a large displacement. For each such date and horizon of 1, 5, 10 and 20 days, the deviation that remains is compared with the deviation that each description expects to remain, which for the first order autoregression is $\widehat\rho_1^{\,h}$ times the displacement and for the state space model is $\widehat\phi^{\,h}$ times the filtered persistent component. The summary statistic for a set of funds is the ratio of the sum of products of remaining and initial deviations to the sum of squared initial deviations, which is the fraction of a large displacement that remains after $h$ days, with intervals from resampling funds.

The sixth experiment asks whether the persistent component is a slow correction or a drifting mean. Two competing descriptions of the premium are estimated for every fund, one in which the mean follows a random walk, $y_t=m_t+x_t+n_t$ with $m_{t+1}=m_t+\xi_{t+1}$, $x_t$ a first order autoregression and $n_t$ white, and one in which the mean shifts once at a date chosen by likelihood between 15\% and 85\% of the sample. The constant mean model and the random walk mean model are estimated by exact maximum likelihood with the same diffuse treatment of the mean, so that their likelihoods are comparable, and the variance of the mean innovation lies on the boundary of its space under the constant mean, so that the likelihood ratio is referred to the equal mixture of chi squared distributions with zero and one degree of freedom as an approximation. We report likelihood ratios, the model preferred by the Bayesian information criterion, the latent speed, transient share and half life under each description, profiles of the likelihood over the latent coefficient, and out of sample $R^2$ at horizons of 1, 5 and 20 days for frozen forecasts of the constant mean and random walk mean models estimated on the estimation block. The evaluation block has already been used for the other experiments, so that this comparison is a disclosed sensitivity analysis and not a confirmatory test.

Finally, the positive control adds independent Gaussian white noise with variance equal to one quarter of and to the whole variance of each series to the currency gaps and to the premiums of the funds of the full sample set, in \PCDraws\ draws, estimates the state space model again and compares the estimated increase in transient variance with the variance added.

\section{Values shown in Figures 3 and 7 of the main text}\label{ssec:values}

Table~\ref{stab:attFive} reports the attenuation experiment in dimension five for every latent share, together with the moment estimator of the latent share, and Fig.~3 of the main text shows its rows with a latent share of 20\% and of zero. Table~\ref{stab:convergence} reports the fractions of a large displacement that remain after $h$ days, which Fig.~7 of the main text shows.

\begin{table}[t]
\caption{Attenuation of circulation in controlled systems of dimension five (Proposition~4 of the main text). The latent system is a first order vector autoregression with identity covariance, common speed \SAKappa\ and an antisymmetric coupling that gives the stated latent circulation share, observed with white noise proportional to the latent covariance and signal share $a$. Population linear predictable fraction and circulation share of the observed system, median estimated share in samples of $T$ observations, rejection rate of the Wald test of $\mA=0$ with a Newey--West covariance at the nominal 5\% level, and median latent share recovered by the moment estimator of Proposition~4(e) with $T=5000$, reported where the latent share is positive and $a$ is 0.2 or 0.5. All entries in percent. 200 samples per cell, 100 with $T=5000$. Dimensions 2 and 10 are reported in Section~S5.}\label{stab:attFive}
\setlength{\tabcolsep}{2.5pt}
\begin{tabular*}{\linewidth}{@{\extracolsep{\fill}}ccccccccc@{}}
\toprule
Signal & Latent & \multicolumn{2}{c}{Population, observed} & \multicolumn{2}{c}{Estimated share} & \multicolumn{2}{c}{Rejection rate} & Latent \\
share $a$ & share & Fraction & Share & $T=483$ & $T=5000$ & $T=483$ & $T=5000$ & estimate \\
\midrule
1 & 0 & \SAHundredZeroFrac & \SAHundredZeroPop & \SAHundredZeroEstS & \SAHundredZeroEstL & \SAHundredZeroRejS & \SAHundredZeroRejL & -- \\
1 & 5 & \SAHundredFiveFrac & \SAHundredFivePop & \SAHundredFiveEstS & \SAHundredFiveEstL & \SAHundredFiveRejS & \SAHundredFiveRejL & -- \\
1 & 20 & \SAHundredTwentyFrac & \SAHundredTwentyPop & \SAHundredTwentyEstS & \SAHundredTwentyEstL & \SAHundredTwentyRejS & \SAHundredTwentyRejL & -- \\
0.8 & 0 & \SAEightyZeroFrac & \SAEightyZeroPop & \SAEightyZeroEstS & \SAEightyZeroEstL & \SAEightyZeroRejS & \SAEightyZeroRejL & -- \\
0.8 & 5 & \SAEightyFiveFrac & \SAEightyFivePop & \SAEightyFiveEstS & \SAEightyFiveEstL & \SAEightyFiveRejS & \SAEightyFiveRejL & -- \\
0.8 & 20 & \SAEightyTwentyFrac & \SAEightyTwentyPop & \SAEightyTwentyEstS & \SAEightyTwentyEstL & \SAEightyTwentyRejS & \SAEightyTwentyRejL & -- \\
0.5 & 0 & \SAFiftyZeroFrac & \SAFiftyZeroPop & \SAFiftyZeroEstS & \SAFiftyZeroEstL & \SAFiftyZeroRejS & \SAFiftyZeroRejL & -- \\
0.5 & 5 & \SAFiftyFiveFrac & \SAFiftyFivePop & \SAFiftyFiveEstS & \SAFiftyFiveEstL & \SAFiftyFiveRejS & \SAFiftyFiveRejL & \SAFiftyFiveLatL \\
0.5 & 20 & \SAFiftyTwentyFrac & \SAFiftyTwentyPop & \SAFiftyTwentyEstS & \SAFiftyTwentyEstL & \SAFiftyTwentyRejS & \SAFiftyTwentyRejL & \SAFiftyTwentyLatL \\
0.2 & 0 & \SATwentyZeroFrac & \SATwentyZeroPop & \SATwentyZeroEstS & \SATwentyZeroEstL & \SATwentyZeroRejS & \SATwentyZeroRejL & -- \\
0.2 & 5 & \SATwentyFiveFrac & \SATwentyFivePop & \SATwentyFiveEstS & \SATwentyFiveEstL & \SATwentyFiveRejS & \SATwentyFiveRejL & \SATwentyFiveLatL \\
0.2 & 20 & \SATwentyTwentyFrac & \SATwentyTwentyPop & \SATwentyTwentyEstS & \SATwentyTwentyEstL & \SATwentyTwentyRejS & \SATwentyTwentyRejL & \SATwentyTwentyLatL \\
0.05 & 0 & \SAFiveZeroFrac & \SAFiveZeroPop & \SAFiveZeroEstS & \SAFiveZeroEstL & \SAFiveZeroRejS & \SAFiveZeroRejL & -- \\
0.05 & 20 & \SAFiveTwentyFrac & \SAFiveTwentyPop & \SAFiveTwentyEstS & \SAFiveTwentyEstL & \SAFiveTwentyRejS & \SAFiveTwentyRejL & -- \\
\bottomrule
\end{tabular*}
\end{table}

\begin{table}[t]
\caption{Persistence of large displacements in the evaluation block. A large displacement is a date on which the absolute deviation of the premium from the mean of the estimation block exceeds the 90th percentile of the estimation block. Fraction of the displacement that remains after $h$ days, measured as the ratio of the sum of products of remaining and initial deviations to the sum of squared initial deviations over all large displacements of the set, realized, with 95\% intervals from resampling funds, and expected by the state space model and by the first order autoregression with parameters from the estimation block. The last row of each set measures deviations from the mean of the evaluation block, a diagnostic that uses the evaluation block.}\label{stab:convergence}
\setlength{\tabcolsep}{3pt}
\begin{tabular*}{\linewidth}{@{\extracolsep{\fill}}lcccc@{}}
\toprule
 & $h=1$ & $h=5$ & $h=10$ & $h=20$ \\
\midrule
\multicolumn{5}{@{}l}{\textit{Ex ante set, \CVN\ funds}}\\
Realized & \CVOneReal\ \CVOneRealCI & \CVFiveReal\ \CVFiveRealCI & \CVTenReal\ \CVTenRealCI & \CVTwentyReal\ \CVTwentyRealCI \\
State space model & \CVOneSSM & \CVFiveSSM & \CVTenSSM & \CVTwentySSM \\
First order autoregression & \CVOneAR & \CVFiveAR & \CVTenAR & \CVTwentyAR \\
Realized, evaluation mean & \CVMOneReal & \CVMFiveReal & \CVMTenReal & \CVMTwentyReal \\
\midrule
\multicolumn{5}{@{}l}{\textit{Fixed income funds, \CVFIN\ funds}}\\
Realized & \CVFIOneReal\ \CVFIOneRealCI & \CVFIFiveReal\ \CVFIFiveRealCI & \CVFITenReal\ \CVFITenRealCI & \CVFITwentyReal\ \CVFITwentyRealCI \\
State space model & \CVFIOneSSM & \CVFIFiveSSM & \CVFITenSSM & \CVFITwentySSM \\
First order autoregression & \CVFIOneAR & \CVFIFiveAR & \CVFITenAR & \CVFITwentyAR \\
Realized, evaluation mean & \CVMFIOneReal & \CVMFIFiveReal & \CVMFITenReal & \CVMFITwentyReal \\
\midrule
\multicolumn{5}{@{}l}{\textit{United States equity funds, \CVEqUSN\ funds}}\\
Realized & \CVEqUSOneReal\ \CVEqUSOneRealCI & \CVEqUSFiveReal\ \CVEqUSFiveRealCI & \CVEqUSTenReal\ \CVEqUSTenRealCI & \CVEqUSTwentyReal\ \CVEqUSTwentyRealCI \\
State space model & \CVEqUSOneSSM & \CVEqUSFiveSSM & \CVEqUSTenSSM & \CVEqUSTwentySSM \\
First order autoregression & \CVEqUSOneAR & \CVEqUSFiveAR & \CVEqUSTenAR & \CVEqUSTwentyAR \\
Realized, evaluation mean & \CVMEqUSOneReal & \CVMEqUSFiveReal & \CVMEqUSTenReal & \CVMEqUSTwentyReal \\
\bottomrule
\end{tabular*}
\end{table}

\end{document}